\documentclass{article} 
\usepackage{iclr2027_conference,times}

\usepackage[utf8]{inputenc} 
\usepackage[T1]{fontenc}    
\usepackage{hyperref}       
\usepackage{url}            
\usepackage{booktabs}       
\usepackage{amsfonts}       
\usepackage{nicefrac}       
\usepackage{microtype}      
\usepackage{xcolor}         
\usepackage{graphicx}
\usepackage{svg}
\usepackage{enumitem}
\usepackage{amsmath} 
\usepackage{multicol}
\usepackage{multirow}
\usepackage{caption}
\usepackage{placeins}
\usepackage[capitalise]{cleveref}
\crefname{section}{Appendix}{Appendices}

\title{Which Stimuli to Scan? Small Image-Set Selection for Image-to-fmri Encoder Training}

\vspace{0.1cm}
\author{%
\begin{tabular}{c}
\hspace{-0.45cm}
Navve Wasserman$^1$ \quad Roman Beliy$^1$ \quad Alex Nguyen$^2$  \quad
Kenneth A.~Norman$^2$ \quad Michal Irani$^1$ \\[0.5em]
{\normalfont\small $^1$Weizmann Institute of Science} \ \
{\normalfont\small $^2$Princeton University}
\end{tabular}%
}

\iclrfinalcopy

\begin{document}
\let\cite\citep

\maketitle
\pagestyle{plain}
\thispagestyle{plain}

\begin{abstract}
Functional MRI (fMRI) offers a powerful way to study human visual perception.
Recently, Image-to-fMRI encoders trained on hundreds of participant-specific image--fMRI pairs were shown to accurately predict the participant's fMRI response to new images. 
However, collecting such extensive training data is often infeasible due to high scanning costs and the limited availability of participants.
Achieving higher accuracy with smaller training sets would substantially broaden the applicability of these encoding models, facilitating both large-scale studies of population variability and studies of how visual responses change with experience or intervention. This raises a fundamental question: \textbf{\emph{If we can measure fMRI responses to only a small number of images, which images should we choose to scan?}}
We show that image-sets selected to provide high coverage of the brain-response space of one subject (with many fMRI scans) generalize well to new subjects and significantly improve their image-to-fMRI encoding in the low-data regime (tens of scanned images). We explore image-set selection both in brain-response space and image representation space, and show that both outperform random image sampling, with brain-response-based selection providing particularly strong gains. Moreover, image-sets selected using NSD neural representations transfer well to other fMRI datasets (e.g., LAION-fMRI, 3T Generic Object Decoding dataset). These results provide a step toward more data-efficient stimulus acquisition for fMRI experiments. See our \href{https://navvewas.github.io/which-stimuli-to-scan/}{project page}.
\end{abstract}

\vspace{-0.15cm}

\section{Introduction}
\label{sec:intro}
\vspace{-0.15cm}

Understanding how the human brain represents visual information, and how these representations vary across individuals, is a central goal of visual neuroscience.
Characterizing these differences across large populations can reveal links to perception, behavior, and clinical conditions \citep{charest2014unique, karvelis2018autistic, mennen2019attentional, marek2022reproducible}. Adaptive experiments and neurofeedback create a complementary need to rapidly characterize neural representations as they change over time \citep{lorenz2016automatic, sitaram2017closed, debettencourt2015closed}.

Image-to-fMRI encoding models are a powerful tool for characterizing variation in visual representations across and within individuals, as they can be trained to predict subject-specific fMRI responses to new images with high accuracy~\citep{Kay08,beliy2019voxels,adeli2025transformer}. Recent advances in \emph{cross-subject} encoding further enable knowledge learned from extensively scanned participants to be transferred to a new individual, reducing the required number of participant-specific training pairs to the low hundreds~\citep{wen2018transferring,gu2022personalized,beliy2024wisdom}. However, collecting this amount of training data can still be infeasible in many circumstances due to scan costs and the limited availability of participants, limiting the uptake of these methods.

We therefore ask: given a fixed scanning budget of $N$ images, which images should we select to train an accurate image-to-fMRI encoder for a new participant? We formulate this as a small-set stimulus-selection optimization problem, where the choice of images is optimized rather than randomly sampled. We further hypothesize that, because visual representations share structure across individuals, images selected to broadly cover the neural-response space of previously scanned subjects will also provide informative training sets for new subjects. Importantly, this selection can be performed before collecting any fMRI responses from the new participant.

To test this hypothesis, we build on the multi-subject image-to-fMRI encoder of \citet{beliy2024wisdom}, which supports data-efficient adaptation to new participants. We use the encoder to predict source-subject responses to candidate images and greedily select a subset maximizing facility-location coverage in the predicted neural-response space. We systematically compare selection objectives in brain-response and visual-feature spaces (CLIP and DINOv2), alongside random sampling. Across all eight NSD~\cite{allen2022massive} subjects, Brain-Space Coverage substantially improves encoding performance, particularly in the low-data regime.
Moreover, the usefulness of the selected images transfers beyond the participants and dataset used to define the neural space. Using an NSD-trained encoder to guide image selection also improves prediction for new participants in other fMRI datasets, including LAION-fMRI~\citep{zerbe2026laionfmri} and the 3T GOD dataset~\citep{Horikawa2017GenericDecoding}.

\begin{figure*}[t]
    \centering
    \includegraphics[width=\textwidth]{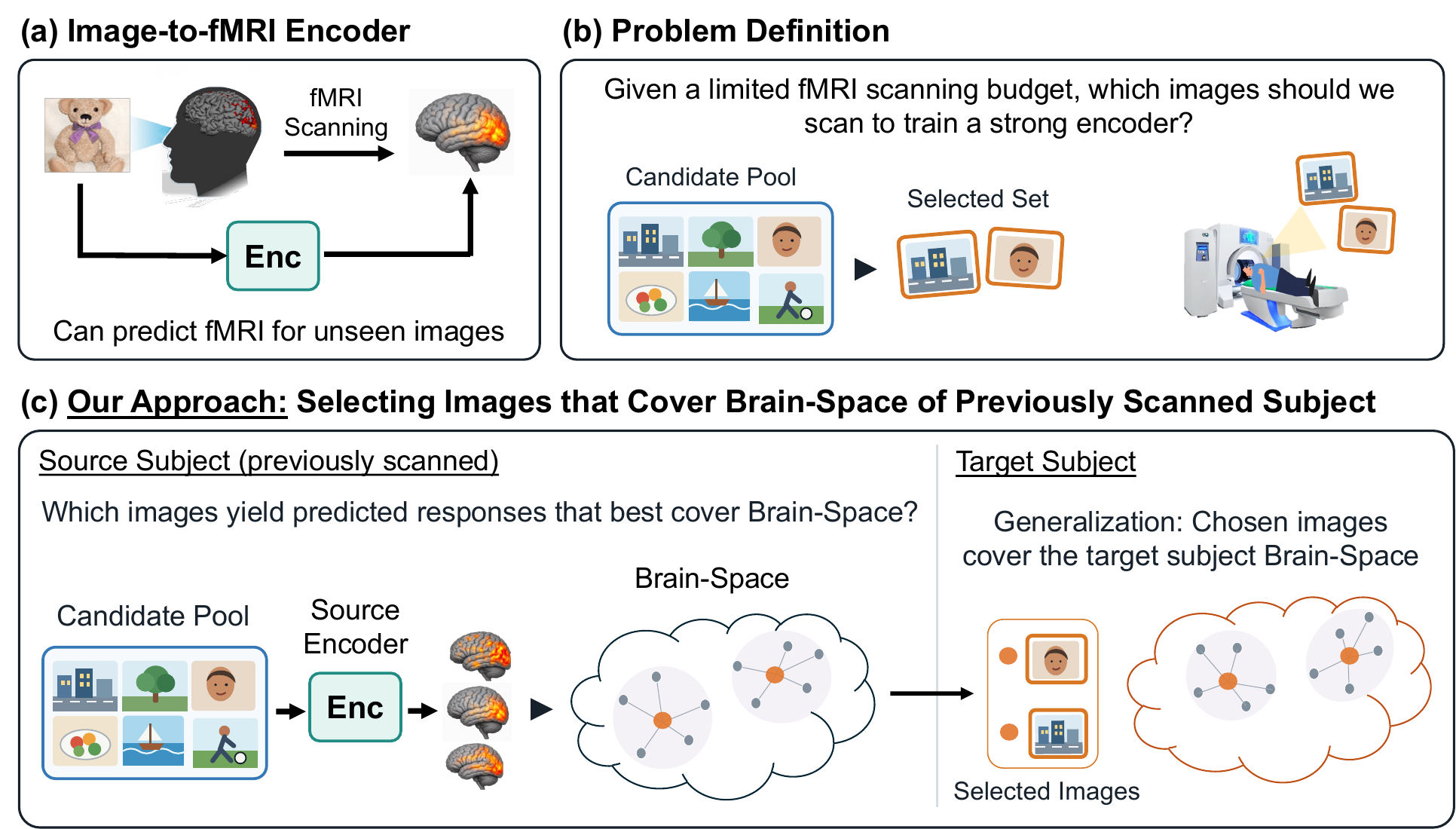}
    \vspace{-0.5cm}
\caption{\textbf{Problem definition and approach.}
\textbf{(a)}~Image-to-fMRI encoders learn from measured image--fMRI pairs
and can predict responses to unseen images.
\textbf{(b)}~Given a scanning budget of $N$ images for a new subject, we ask
which images from a candidate pool should be scanned to train a strong encoder.
\textbf{(c)}~Our approach uses an encoder trained on previously scanned source
subjects to predict responses to candidate images and selects a subset whose
responses broadly cover Brain-Space. This coverage transfers to a new target
subject: the selected images also cover the target subject's Brain-Space,
without using any target-subject fMRI during selection, providing an informative
set for efficient encoder adaptation.}
    \label{fig:overview_figure}
    \vspace{-0.40cm}
\end{figure*}

Our main contributions are as follows. First, we formulate small-set stimulus selection as an optimization problem for efficient image-to-fMRI encoder training. Second, we propose and demonstrate that neural representations from previously scanned subjects can guide stimulus selection for new subjects, even across datasets, acquisition settings, and encoders. Third, we systematically compare representation spaces and selection objectives, showing that neural-response-based selection is particularly effective in the low-data regime: with only a few selected images, we achieve encoding accuracy comparable to random sampling with nearly twice as many samples. Together, our findings establish a new use for existing large-scale fMRI datasets: leveraging previously collected neural data not only for model transfer, but also to guide efficient stimulus acquisition for new studies.

\vspace{-0.15cm}

\section{Related Work}
\label{sec:related}
\vspace{-0.15cm}

\paragraph{Experimental design and stimulus sampling in visual fMRI.}
The choice and design of visual stimuli have long shaped what can be learned from fMRI. Structured stimuli established retinotopic and receptive-field organization in visual cortex \citep{sereno1995borders,dumoulin2008population}, while category contrasts revealed selective regions for high-level visual categories~\citep{malach1995object,kanwisher1997fusiform,epstein1998cortical,downing2001cortical}. In parallel, advances in experimental design and single-trial response estimation improved the information obtainable from limited scan time \citep{dale1999optimal,prince2022glmsingle}. More recently, image datasets such as GOD, NSD, and LAION-fMRI have expanded stimulus diversity to thousands of images, but remain sampled in only a few individuals \citep{Horikawa2017GenericDecoding,allen2022massive,zerbe2026laionfmri}.

\vspace{-0.15cm}
\paragraph{The importance of small training sets in visual fMRI.}
Understanding individual variation in visual processing can reveal links to perception, behavioral traits, and mental health \citep{charest2014unique,karvelis2018autistic,mennen2019attentional}. Reducing the measurements required per participant could enable larger cohorts, supporting population-level studies of these relationships \citep{marek2022reproducible}. A similar need for sample efficiency arises in adaptive experiments and neurofeedback, which use real-time measurements to study or influence changing perceptual and attentional states \citep{lorenz2016automatic,sitaram2017closed,debettencourt2015closed}. In these settings, a participant’s current responses and state must be inferred from short measurement windows and correspondingly few samples, because longer windows would combine observations across potentially distinct states. Also, in neurofeedback studies, reducing the number of stimulus presentations required to fit the encoding model leaves more time for the participant to engage in the learning or intervention phase.


\vspace{-0.15cm}
\paragraph{Image-to-fMRI encoding.}
Image-to-fMRI encoding models predict responses to unseen visual stimuli, enabling the study of brain representations beyond the images measured in a scanner \citep{Kay08,eickenberg2017seeing,adeli2025transformer}. Accurate encoding models also enable \emph{in silico} exploration of visual representations, including stimulus synthesis and representation discovery \citep{neurogen,braindiffusion,wasserman2025brainexplore,golbari2026braintrace}. Although functional organization varies across individuals \citep{feilong2018reliable,wasserman2024functional}, visual representations also share substantial structure across participants \citep{haxby2011common}. Multi-subject encoding methods have consequently used data from multiple individuals to improve subject-specific prediction \citep{wen2018transferring,khosla2020shared,beliy2024wisdom}. Recent approaches show that pretrained encoders can be adapted to new participants using substantially fewer target-specific measurements \citep{gu2022personalized,beliy2024wisdom}. Nevertheless, prediction becomes increasingly challenging as the available target data become very small, making further improvements in this regime particularly valuable.

\vspace{-0.15cm}

\paragraph{Stimulus-set selection.}
Outside neuroscience, representative subset selection has been widely studied through core-set, clustering-based, and submodular approaches \citep{sener2017active,hacohen2022active,schreiber2020apricot}.
Other approaches explicitly consider the model being trained, selecting examples based on their expected contribution to validation performance, as in GLISTER \citep{killamsetty2021glister}, or through uncertainty-based active learning \citep{beluch2018power}, often using ensemble-based uncertainty estimates \citep{lakshminarayanan2017simple}.
In neuroscience, model-aware experimental design has also been explored for selecting stimuli that best distinguish competing models of brain function \citep{golan2026making}.
\citet{roth2025sample} focus on constructing broadly representative stimulus sets that capture visual-semantic diversity in CLIP image space and support generalizable inferences, comparing several sampling strategies. In this dataset-scale setting, they find that the diversity of the underlying stimulus pool is substantially more important for generalization than the particular sampling strategy. The LAION-fMRI dataset \citep{zerbe2026laionfmri} follows this broad-coverage perspective, selecting natural images by optimizing effective dimensionality in CLIP space.
In contrast, our focus is the small-set regime, where we select stimuli to cover neural-response space rather than image space, aiming for efficient encoder adaptation.


\begin{figure*}[t]
    \centering
    \includegraphics[width=\textwidth]{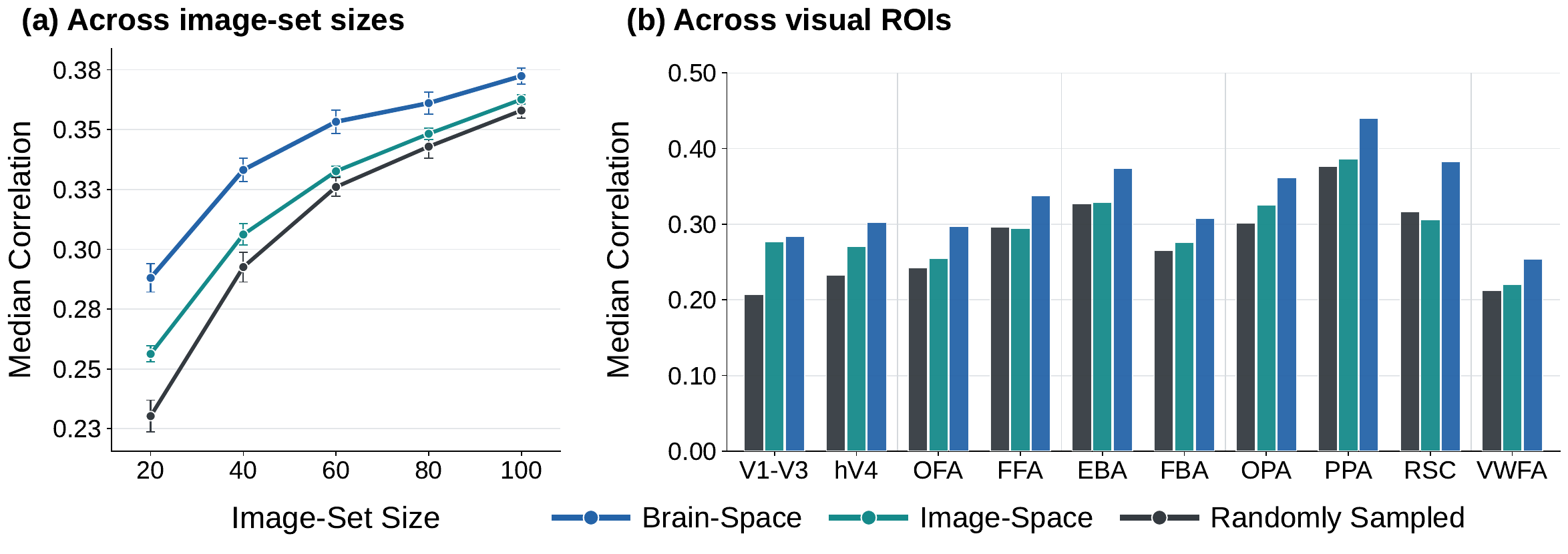}
    \vspace{-0.45cm}
    \caption{\textbf{Stimulus selection across image-set sizes and visual ROIs on NSD.} Image-Space uses $k$-means in CLIP full-token space, and Brain-Space uses linear-NCSNR-weighted coverage.
    (a) Median voxelwise Pearson correlation on the fixed test set, averaged equally across eight participants and nine candidate pools. Error bars show descriptive $\pm 2$ Cousineau--Morey-corrected standard errors across participants.
    (b) At $N=20$, the same Brain-Space selected image sets are evaluated within visual ROIs; bars show the participant-averaged median voxelwise correlations.}
    \label{fig:nsd_overview}
    \vspace{-0.25cm}
\end{figure*}

\vspace{-0.15cm}

\section{Methods}
\label{sec:Methods}
\vspace{-0.15cm}

Our framework selects which $N$ images to scan for a new participant, without using any target-subject fMRI during selection. Our primary method uses an encoder trained on previously scanned subjects to predict their responses to candidate images, then greedily selects $N$ images to maximize facility-location coverage of the predicted brain-response space. We also compare alternative representation spaces and selection objectives. After selection, the corresponding target responses are used for transfer learning, adapting an encoder trained only on other participants, and performance is evaluated on unseen images.


\subsection{Problem setup and target-participant adaptation}
\label{sec:problem_setup}
\vspace{-0.15cm}

Given a candidate image pool \(\mathcal{C}\) and a measurement budget \(N\), we aim to select a subset \(S\subseteq\mathcal{C}\), with \(|S|=N\), that supports training an accurate image-to-fMRI model for a new target subject. 
While the method can operate on any candidate image pool, our experiments
use candidate images that already have measured fMRI responses for the target
subject, allowing alternative selected sets to be evaluated
without new scanning. These target responses are not used for
encoder pretraining or image selection; selection uses only features from pretrained visual models or fMRI predictions from encoders trained on other subjects. 
Once \(S\) is chosen, we use the selected image--fMRI pairs \(\{(x,\mathrm{fMRI}(x)) \mid  x \in S \}\) to adapt the multi-subject encoder of \citet{beliy2024wisdom}, pretrained only on other subjects. Here, \(\mathrm{fMRI}(x)\) denotes the target subject's measured fMRI response to image \(x\). All selection methods use the same transfer-learning procedure and are evaluated on a fixed test set disjoint from the candidate pool. Encoder and training details are provided in Appendix~\ref{app:encoder_transfer}.

\vspace{-0.1cm}
\subsection{Image Selection Representation Spaces}
\label{sec:method_representations}
\vspace{-0.15cm}

For stimulus-set selection, we compare two types of representations.
\textbf{(i) Visual representations.}
We extract features for each candidate image using pretrained CLIP \citep{radford2021learning} and DINOv2 \citep{oquab2023dinov2} image encoders. To construct the image's representation, we use either CLS representations, which summarize each image with a single token, or full patch-token representations, which retain features from individual image patches.
\textbf{(ii) Brain representations.}
Since target-subject fMRI is unavailable during selection, we use a multi-subject image-to-fMRI encoder to predict  each candidate image's fMRI responses for other individuals, termed \emph{source subjects}. The target subject is excluded from both encoder pretraining and the source subjects. We standardize the predictions, weight them by source-voxel reliability using normalized noise-ceiling signal-to-noise ratio (NCSNR; see Appendix~\ref{app:ablation_ncsnr}), and concatenate them across source subjects to construct a brain representation for each image. This approach tests whether shared functional structure allows image sets selected in source-subject fMRI space to generalize to the target subject. Details of both visual-feature and predicted-fMRI representations are provided in Appendix~\ref{app:representations}.

\vspace{-0.1cm}

\subsection{Stimulus-set selection objectives}
\label{sec:selection}
\vspace{-0.15cm}

Let \(\mathcal{C}\) denote the candidate image pool. Given an image
representation, we compare several criteria for selecting a subset
\(S\subseteq\mathcal{C}\) of size \(N\). These objectives capture
complementary notions of a useful stimulus set: representing the full
candidate population, spanning diverse directions of variation, or
identifying representative clusters. We apply the same objectives in
both visual and brain spaces whenever applicable, allowing us to
separate the effect of the representation from that of the selection
rule. Uniform random sampling serves as a representation-independent
baseline.

\vspace{-0.15cm}
\paragraph{Greedy facility-location coverage.}
Our primary method greedily selects images to represent the entire candidate pool: at each step, it adds the image that most improves how well all candidate images are represented by their most similar selected image \citep{schreiber2020apricot}.
Intuitively, each candidate image
is considered well covered if it is similar to at least one selected
image, and the objective favors sets that provide high coverage across
the pool. Let \(s(x_i,x_j)\) denote the nonnegative cosine
similarity between the representations of two candidate images. For a selected set \(S\), we define the facility-location score \(F(S)=\sum_{x_i\in\mathcal{C}}\max_{x_j\in S}s(x_i,x_j)\).
This measures how well every candidate image is represented by its
most similar selected image. We maximize this
facility-location objective greedily, adding at each step the image
that yields the largest increase in \(F(S)\), until \(N\) images are
selected. This favors broad population coverage while avoiding
redundant additions in already well-covered regions of the
representation space.

\vspace{-0.15cm}
\paragraph{Alternative selection objectives.}
Following recent work on stimulus-set design in visual fMRI
\citep{roth2025sample}, we additionally evaluate k-means,
k-center/Core-Set, and effective-dimensionality (ED) maximization as
complementary selection criteria. K-means selects representative images
from clusters in the representation space, while k-center emphasizes
diversity by iteratively expanding coverage toward poorly represented
regions. ED instead favors sets whose variation is distributed across a
larger number of representation dimensions. Together, these provide
clustering-, diversity-, and dimensionality-based alternatives to our
population-coverage objective. Exact implementation details are provided
in Appendix~\ref{app:selection_objectives}.

\begin{table*}[t]
\centering
\small
\setlength{\tabcolsep}{9.5pt}
\renewcommand{\arraystretch}{1.12}
\caption{\textbf{Full-brain NSD stimulus-selection results.}
Comparison of how the representation space and selection objective affect
downstream encoding performance across image budgets. We compare Random
Sampling with selection in two representation spaces: (i) Image-Space and
(ii) Brain-Space. Within each space, we compare three selection objectives:
Effective-Dimensionality (ED), $k$-means, and Coverage. We report median
voxelwise Pearson correlation for different image-set sizes, averaged across
nine candidate pools within each participant and across eight
NSD participants.}
\label{tab:nsd_objective_robustness}
\vspace{-0.1cm}

\begin{tabular}{
@{}
c
@{\hspace{22pt}}
l
@{\hspace{22pt}}
ccccc
@{}
}
\toprule

\multirow[c]{2}{*}{%
    \begin{tabular}[c]{@{}c@{}}
    \textbf{Representation}\\[-1pt]
    \textbf{Space}
    \end{tabular}}
&
\multicolumn{1}{l@{\hspace{22pt}}|@{\hspace{22pt}}}{%
    \multirow[c]{2}{*}{%
        \begin{tabular}[c]{@{}l@{}}
        \textbf{Selection}\\[-1pt]
        \textbf{Objective}
        \end{tabular}}}
& \multicolumn{5}{c}{\textbf{Image-Set Size}} \\

\cmidrule(lr){3-7}

&
&
$20$ & $40$ & $60$ & $80$ & $100$ \\

\midrule

-- & \multicolumn{1}{l@{\hspace{22pt}}|@{\hspace{22pt}}}{Random}
& 0.230 & 0.293 & 0.326 & 0.343 & 0.358 \\

\addlinespace[8pt]

\multirow{3}{*}{\shortstack[c]{\textbf{\emph{Image-Space}}\\(CLIP Full)}}
& \multicolumn{1}{l@{\hspace{22pt}}|@{\hspace{22pt}}}{ED}
& 0.215 & 0.271 & 0.307 & 0.326 & 0.343 \\

& \multicolumn{1}{l@{\hspace{22pt}}|@{\hspace{22pt}}}{$k$-means}
& 0.256 & 0.306 & 0.333 & 0.348 & 0.363 \\

& \multicolumn{1}{l@{\hspace{22pt}}|@{\hspace{22pt}}}{Coverage}
& 0.247 & 0.307 & 0.333 & 0.345 & 0.361 \\

\addlinespace[8pt]

\multirow{3}{*}{\shortstack[c]{\textbf{\emph{Brain-Space}}\\(fMRI)}}
& \multicolumn{1}{l@{\hspace{22pt}}|@{\hspace{22pt}}}{ED}
& 0.177 & 0.217 & 0.250 & 0.277 & 0.297 \\

& \multicolumn{1}{l@{\hspace{22pt}}|@{\hspace{22pt}}}{$k$-means}
& 0.278 & 0.323 & 0.346 & 0.353 & 0.369 \\

& \multicolumn{1}{l@{\hspace{22pt}}|@{\hspace{22pt}}}{Coverage}
& \textbf{0.288} & \textbf{0.333} & \textbf{0.353} & \textbf{0.361} & \textbf{0.372} \\

\bottomrule
\end{tabular}
\vspace{-0.15cm}
\end{table*}

\vspace{-0.15cm}

\section{Experiments}
\label{sec:Experiments}

\subsection{Experimental setup}
\label{sec:experimental_setup}

\paragraph{Datasets.}
We use three image-fMRI datasets: NSD (8 subjects) \citep{allen2022massive}, LAION-fMRI (5 subjects) \citep{zerbe2026laionfmri}, and the 3T GOD dataset (5 subjects) \citep{Horikawa2017GenericDecoding}. Dataset and preprocessing details are provided in Appendix~\ref{app:datasets}.

\vspace{-0.2cm}
\paragraph{Experimental protocol and compared methods.}
In the within-NSD setting, each subject serves in turn as the target
subject for image selection and encoder adaptation. The encoder is pretrained
on the other seven subjects, and Brain-Space representations are constructed
from predicted responses for non-target NSD source subjects. In the
cross-dataset setting, LAION-fMRI and GOD subjects serve as targets, while
encoder pretraining and source-subject information come from NSD. In both
settings, measured target-subject responses are withheld during image
selection and used only afterward to adapt the encoder using the selected
image--fMRI pairs. Our main method, \emph{Brain-Space}, applies
linear-NCSNR-weighted coverage in predicted fMRI space. We compare it with
Random Sampling and \(k\)-means selection in CLIP full patch-token space
(\emph{Image-Space}), alongside the alternative representations and
objectives described in Section~\ref{sec:selection}. All methods use the same
adaptation procedure (Appendix~\ref{app:encoder_transfer}).

\newpage
\paragraph{Image budgets, candidate pools, and evaluation.}
We use budgets of \(N\in\{20,40,60,80,100\}\) distinct training images,
with fMRI responses averaged over available presentations of each image
(Appendix~\ref{app:datasets}). To assess robustness to the candidate pool
while retaining a large set of images to choose from, we evaluate nine pools
per subject, each containing 80\% of the training images and shared across
methods. Performance is the median voxelwise Pearson correlation on a fixed
test set, averaged across pools within each subject and then equally across
subjects. For LAION-fMRI, we report the official in-distribution (ID) and
out-of-distribution (OOD) test sets separately. Supplementary evaluations
include MSE (Appendix \ref{app:additional_mse}).

\begin{figure*}[t]
    \centering
    \includegraphics[width=\textwidth]{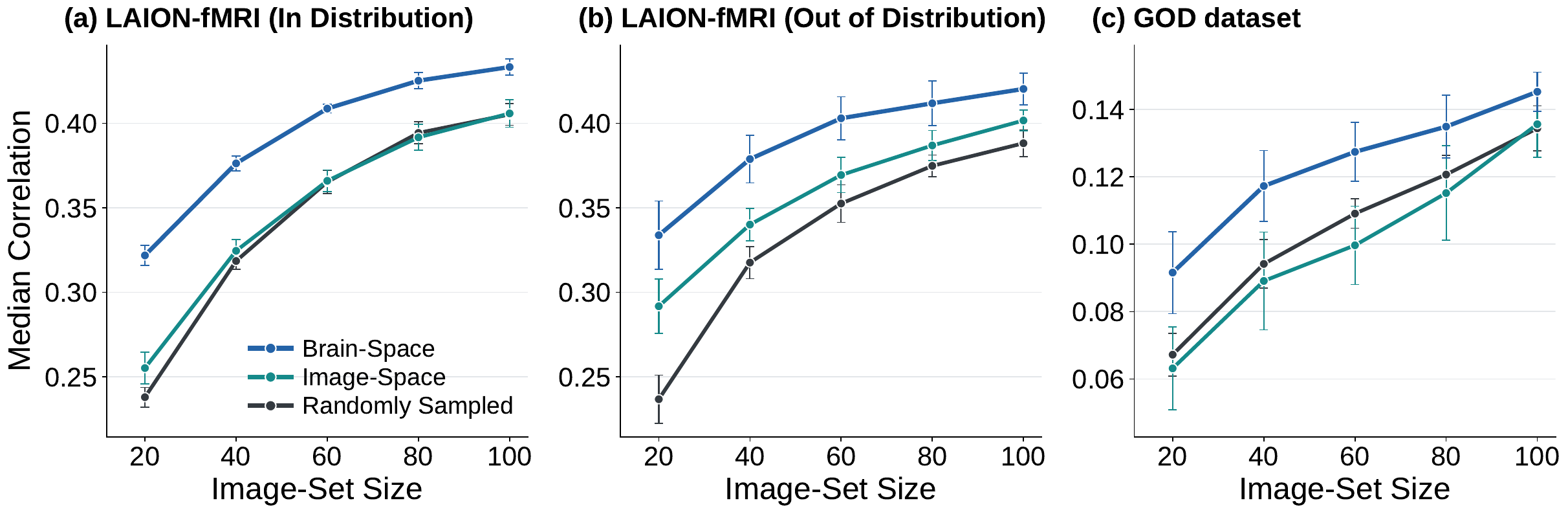}
    \vspace{-0.4cm}
    \caption{\textbf{NSD-derived Brain-Space selection generalizes across datasets.}
    Median voxelwise Pearson correlation across image-set sizes for
    transfer to LAION-fMRI, evaluated on both the (a) ID and (b) OOD
    test sets, and to the (c) GOD dataset.
    In all experiments, Brain-Space stimulus sets are selected using responses
    predicted by an encoder trained on NSD, testing whether NSD-derived predicted
    neural representations can guide stimulus selection in new datasets.
    Results are averaged over nine candidate pools within each participant
    and then equally across participants; error bars show descriptive
    $\pm2$ Cousineau--Morey-corrected standard errors.}
    \label{fig:external_dataset_generalization}
    \vspace{-0.2cm}
\end{figure*}


\subsection{Selecting which stimuli to scan improves encoding performance}
\label{sec:nsd_results}

\paragraph{Optimized image sets outperform random sampling.}
We first examine whether selecting the training images improves
encoding for a new NSD subject under a fixed image budget.
Figure~\ref{fig:nsd_overview}.a shows that both Image-Space and
Brain-Space selection achieve higher average performance than Random
sampling at every evaluated budget. At $N=20$, participant-averaged
median correlation increases from $0.230$ with Random sampling to
$0.256$ with Image-Space selection and $0.288$ with Brain-Space
selection, corresponding to relative improvements of approximately
$11\%$ and $25\%$, respectively. The gains are largest at the smallest
budgets, demonstrating the value of choosing informative training
images when target-subject measurements are scarce.
We further show that these improvements extend to downstream image retrieval from measured fMRI responses, with Brain-Space selection achieving higher Top-5 identification accuracy than both baselines (Appendix~\ref{app:image_identification}).

\paragraph{Brain-Space selection outperforms Image-Space selection.}
Brain-Space selection achieves higher average performance than the
Image-Space baseline throughout the evaluated budget range
(Table~\ref{tab:nsd_objective_robustness}). For example, Brain-Space selection
with $N=40$ reaches a correlation of $0.333$, approximately matching
Image-Space performance with $N=60$, despite using one-third fewer
training images. The advantage also holds when the selection
objective is controlled: both $k$-means and coverage achieve higher average
performance in Brain-Space than in the corresponding CLIP
representations. The primary Brain-Space method improves over both
baselines for all eight subjects at every budget
(Appendix~\ref{app:additional_nsd_subjects}), with paired subject-level
tests remaining significant after multiple-comparison correction
($p_{\mathrm{maxT}}=0.008$ for each comparison and budget;
Table~\ref{tab:appendix_nsd_primary_statistics_pearson}). 
A supplementary MSE analysis also shows lower prediction
error than both baselines across the evaluated budgets, indicating
that the improvement is not specific to Pearson correlation
(Appendix~\ref{app:additional_mse}).

\paragraph{The selection objective matters.}
A neural-response representation alone does not ensure effective
stimulus selection. Within Brain-Space, coverage achieves the highest
average performance among the evaluated objectives
at every budget (Table~\ref{tab:nsd_objective_robustness}). At $N=20$,
average correlation is $0.288$ for coverage, compared with $0.278$ for
$k$-means and $0.177$ for effective-dimensionality (ED) selection
(see Appendix~\ref{app:ablation_representation_objective} for an extended comparison). We additionally evaluate model-aware alternatives, including
GLISTER-style gradient alignment and uncertainty-based selection,
leveraging models trained on previously scanned subjects
(Appendices~\ref{app:gradient_selection} and
\ref{app:uncertainty_selection}).


\vspace{-0.15cm}
\paragraph{Encoding improvements extend across visual regions.}
Figure~\ref{fig:nsd_overview}.b evaluates the same selected
image sets within visual ROIs at $N=20$. Brain-Space selection
improves performance across all displayed ROIs, but its advantage
over Image-Space varies across regions. In early visual cortex
(V1--V3), Image-Space and Brain-Space selection perform similarly,
both substantially outperforming Random sampling. In contrast,
Image-Space selection provides only modest or negligible gains
over Random in face-selective (OFA and FFA) and body-selective
(EBA and FBA) regions, whereas Brain-Space yields substantially
larger improvements. Brain-Space also benefits scene-selective
regions (OPA, PPA, and RSC), with particularly pronounced gains
over Image-Space in PPA and RSC. Additional ROI-level results at
$N=60$ and $N=100$ are provided in
Appendix~\ref{app:additional_roi_results}
(Figure~\ref{fig:appendix_nsd_roi_breakdown_n060_n100}).
We further investigate ROI-specific stimulus selection, optimizing coverage within each region's predicted response space. This provides substantial additional improvements in early visual cortex, while benefits in higher-level regions are less consistent (Appendix~\ref{app:roi_specific_selection}).

\vspace{-0.1cm}
\subsection{Generalization across datasets and encoders}
\label{sec:generalization}

\vspace{-0.1cm}
\paragraph{NSD-derived selection transfers to LAION-fMRI.}
We test whether neural representations learned from NSD can guide stimulus
selection for new subjects in LAION-fMRI. Candidate images are drawn from
those presented in the LAION-fMRI training split and represented using
responses predicted for NSD source subjects, without using measured
LAION-fMRI responses during selection. The selected target-subject
image--fMRI pairs are then used for encoder transfer learning.
Brain-Space selection achieves higher average performance than Random
sampling and Image-Space selection on both the in-distribution (ID) and
out-of-distribution (OOD) test sets at every evaluated budget
(Figure~\ref{fig:external_dataset_generalization}.a,b). At $N=20$, the
relative improvements over Random are approximately $35\%$ on ID and
$41\%$ on OOD. Improvements over Random hold for every subject
(Appendix~\ref{app:additional_laion_subjects}).

\vspace{-0.15cm}
\paragraph{The benefit extends to GOD under different acquisition conditions.}
We further evaluate NSD-derived selection on the 3T GOD dataset, testing
transfer across acquisition settings and to object categories absent from
the target training set. Brain-Space selection achieves the highest average
performance at every evaluated budget
(Figure~\ref{fig:external_dataset_generalization}.c). At $N=20$, average
performance improves by approximately $37\%$ over Random sampling and
$46\%$ over Image-Space selection. In contrast, Image-Space selection does
not consistently outperform Random across budgets. The average-performance
improvement of Brain-Space over Random holds for all five subjects
(Appendix~\ref{app:additional_god_subjects}).

\begin{table*}[t]
\centering

\begin{minipage}[t]{0.48\textwidth}
\centering
\captionof{table}{
\textbf{Generalization across selection encoders.}
Brain-Space image sets are constructed from responses predicted by either
the Universal Encoder or the trained encoder of
\citet{adeli2025transformer} (Brain-Space*). The selection objective and downstream Universal
Encoder adaptation and evaluation remain fixed.
}
\label{tab:selection_encoder_generalization}

\vspace{-0.1cm}
\setlength{\tabcolsep}{2.7pt}
\begin{tabular}{lccccc}
\toprule
\textbf{Selection method}
& \textbf{20} & \textbf{40} & \textbf{60} & \textbf{80} & \textbf{100} \\
\midrule
Random
& .232 & .294 & .327 & .346 & .361 \\

Image-Space
& .259 & .310 & .335 & .351 & .364 \\

Brain-Space
& .288 & .333 & .353 & .361 & .372 \\

Brain-Space*
& .282 & .326 & .349 & .357 & .369 \\
\bottomrule
\end{tabular}
\end{minipage}
\hfill
\begin{minipage}[t]{0.48\textwidth}
\centering
\captionof{table}{
\textbf{Generalization to an independent downstream encoder.}
We use the Random, Image-Space, and Brain-Space image sets from the main
NSD experiment, with Brain-Space selection based on the Universal Encoder.
The selected sets are then used to train another encoder
of \citet{adeli2025transformer}, which does not have an efficient
cross-subject transfer procedure.
}
\label{tab:downstream_encoder_generalization}

\vspace{-0.1cm}
\setlength{\tabcolsep}{2.5pt}
\begin{tabular}{lccccc}
\toprule
\textbf{Selection method}
& \textbf{20} & \textbf{40} & \textbf{60} & \textbf{80} & \textbf{100} \\
\midrule
Random
& .130 & .154 & .164 & .175 & .184 \\

Image-Space
& .142 & .166 & .172 & .183 & .187 \\

Brain-Space
& \textbf{.177} & \textbf{.192} & \textbf{.196} & \textbf{.201} & \textbf{.207} \\
\bottomrule
\end{tabular}
\end{minipage}
\vspace{-0.1cm}
\end{table*}

\vspace{-0.15cm}
\paragraph{Brain-Space selection generalizes across selection encoders.}
To test whether the benefit depends on the encoder used to construct Brain-Space, we replace the Universal Encoder with the transformer-based encoders of \citet{adeli2025transformer}, which differ in architecture and are trained independently for each subject, keeping the selection objective and downstream adaptation fixed. The resulting selection closely tracks that of the Universal Encoder ($0.282$ vs.\ $0.288$ at $N=20$) and outperforms Random sampling and Image-Space selection at every budget (Table~\ref{tab:selection_encoder_generalization}; Appendix~\ref{app:encoder_statistics}). Thus, the benefit of Brain-Space
selection is not specific to a particular selection encoder.

\vspace{-0.15cm}
\paragraph{Selected images also benefit a different downstream encoder.}
We next test whether the advantage also persists when changing the
encoder trained on the selected images. We use the same NSD image sets to train the
subject-specific fMRI encoder of \citet{adeli2025transformer}.
Brain-Space selection remains based on the Universal Encoder,
while the downstream encoder is trained from scratch on each
selected set, as it does not have an efficient cross-subject
transfer procedure. Table~\ref{tab:downstream_encoder_generalization}
shows that Brain-Space selection retains its advantage over
Random sampling and Image-Space selection at every evaluated
budget.

\subsection{Stimulus selection and repeated presentations}
\label{sec:repeated_presentations}

Our main LAION-fMRI experiments average four presentations for each training
image, so an image budget of $N$ corresponds to $4N$ measured training
presentations. This raises two practical questions: whether the benefit of
stimulus selection persists when adaptation uses only a single response per
image, and, for a fixed presentation budget, whether it is preferable to
measure more distinct images or obtain more reliable responses by repeating
fewer images.

\vspace{-0.15cm}
\paragraph{The selection advantage persists with single presentations.}
We repeat LAION-fMRI adaptation using a single presentation per selected image instead of the average of four, keeping the candidate pools, selected image sets, and test responses unchanged. Brain-Space selection outperforms Random and Image-Space selection at every evaluated budget on both test splits (Table~\ref{tab:laion_single_presentation}), with a larger advantage than under four-presentation training, consistent with selection being most valuable when the training signal is limited.

\vspace{-0.15cm}
\paragraph{More images versus repeated measurements at a fixed budget.}
We next compare two ways of allocating an 80-presentation training budget:
20 images presented four times and averaged, or 80 images presented once.
Within each selection method, using 80 distinct images yields higher average
performance on both test splits
(Table~\ref{tab:laion_fixed_presentation_budget}). For Brain-Space,
ID performance increases from $0.3189$ to $0.3395$, while OOD performance
is nearly unchanged ($0.3295$ vs.\ $0.3311$). At this budget, measuring
more distinct images thus matches or exceeds the benefit of repetition.


\begin{table*}[t]
\centering
\small
\renewcommand{\arraystretch}{1.12}

\begin{minipage}[t]{0.52\textwidth}
\vspace{0pt}
\centering
\setlength{\tabcolsep}{5pt}

\caption{\textbf{Brain-Space selection remains effective with a single presentation per image.}
We repeat LAION-fMRI adaptation using one measured response per selected
training image. Brain-Space selection retains its advantage over Random and
Image-Space selection across image-set sizes on both test sets. Results report
median Pearson correlation averaged across 3 candidate pools and five participants.}
\label{tab:laion_single_presentation}
\vspace{-0.15cm}

\begin{tabular}{@{}cc*{5}{c}@{}}
\toprule
\multirow{2}{*}{\textbf{Test}}
& \multirow{2}{*}{\textbf{Method}}
& \multicolumn{5}{c}{\textbf{Image-Set Size}} \\
\cmidrule(lr){3-7}
& & $20$ & $40$ & $60$ & $80$ & $100$ \\
\midrule

\multirow{3}{*}{ID}
& Random
& .152 & .217 & .258 & .285 & .300 \\
& Image-Space
& .152 & .210 & .257 & .285 & .305 \\
& Brain-Space
& \textbf{.229} & \textbf{.282} & \textbf{.322}
& \textbf{.340} & \textbf{.350} \\

\addlinespace[6pt]

\multirow{3}{*}{OOD}
& Random
& .143 & .220 & .251 & .270 & .288 \\
& Image-Space
& .192 & .221 & .263 & .297 & .310 \\
& Brain-Space
& \textbf{.259} & \textbf{.291} & \textbf{.326}
& \textbf{.331} & \textbf{.340} \\

\bottomrule
\end{tabular}
\end{minipage}
\hfill%
\begin{minipage}[t]{0.43\textwidth}
\vspace{0pt}
\centering
\setlength{\tabcolsep}{6pt}

\caption{\textbf{More distinct images versus repeated measurements.}
We compare two ways of allocating 80 LAION-fMRI training presentations:
20 images presented four times and averaged ($20\times4$), or 80 images
presented once ($80\times1$). Across methods, using more distinct
images provides similar or higher encoding performance.}
\label{tab:laion_fixed_presentation_budget}
\vspace{-0.15cm}

\begin{tabular}{@{}cccc@{}}
\toprule
\multirow{2}{*}{\textbf{Test}}
& \multirow{2}{*}{\textbf{Method}}
& \multicolumn{2}{c}{\textbf{80 presentations}} \\
\cmidrule(lr){3-4}
& & $20\times4$ & $80\times1$ \\
\midrule

\multirow{3}{*}{ID}
& Random      & .247 & .285 \\
& Image-Space & .243 & .285 \\
& Brain-Space & \textbf{.319} & \textbf{.340} \\

\addlinespace[6pt]

\multirow{3}{*}{OOD}
& Random      & .235 & .270 \\
& Image-Space & .285 & .297 \\
& Brain-Space & \textbf{.330} & \textbf{.331} \\

\bottomrule
\end{tabular}
\end{minipage}

\vspace{-0.2cm}
\end{table*}

\vspace{-0.15cm}

\section{Ablations \& Analysis}
\label{sec:ablations}
\vspace{-0.15cm}

We next briefly highlight the main additional analyses, with details
provided in the corresponding appendix sections.
\textbf{Representation and selection-objective controls}
(Appendix~\ref{app:ablation_representation_objective}) further support the
importance of both the representation and the selection objective.
\textbf{Scaling to larger image budgets}
(Appendix~\ref{app:ablation_high_budget}) extends the main analysis beyond
$N=100$, up to $N=1000$, showing that the advantage of Brain-Space selection
is strongest in the low-budget regime and gradually decreases as more
target-subject data become available.
\textbf{Visual-representation controls}
(Appendices~\ref{app:ablation_visual_objective}
and~\ref{app:ablation_encoder_visual_features}) compare CLIP and DINOv2,
as well as visual representations extracted from the fMRI encoder.
CLIP and DINOv2 perform similarly overall, while features adapted for
response prediction do not consistently improve stimulus selection over
standard pretrained visual representations and remain less effective than
Brain-Space selection.
\textbf{Source-voxel reliability weighting}
(Appendix~\ref{app:ablation_ncsnr}).
\textbf{Measured versus predicted source responses}
(Appendix~\ref{app:measured_vs_predicted}) shows that using measured rather
than predicted source responses for Brain-Space Coverage improves performance,
but limits selection to images with existing fMRI measurements.
\textbf{Response-pattern normalization}
(Appendix~\ref{app:normalization}) demonstrates the importance of unit
normalization, which improves coverage-based selection.
\textbf{Analysis of cross-subject transfer}
(Appendix~\ref{app:ablation_transfer}).
\textbf{Sensitivity to the source-subject set}
(Appendix~\ref{app:ablation_sources}) shows that constructing Brain-Space
from a single source subject already achieves performance close to using
multiple sources.
\textbf{Robustness to candidate-pool choice}
(Appendix~\ref{app:ablation_pool_robustness}) is assessed using
worst-observed performance across nine candidate pools. Brain-Space selection
shows larger gains over Random and Image-Space selection under this summary statistic
than in average performance across the evaluated NSD budgets.
\textbf{Candidate-pool size}
(Appendix~\ref{app:candidate_pool_size}) shows that further expanding
an already substantial candidate pool provides only modest,
non-monotonic improvements in encoding performance.

\vspace{-0.15cm}
\paragraph{Brain-Space selections are consistent across candidate pools.}
In Appendix~\ref{app:selection_consistency}, we examine how Brain-Space selections change across candidate pools. In NSD, the first four images selected from two pools are identical, and many subsequent selections differ in identity but share content, such as outdoor scenes with people, bathroom interiors, and tennis players (Figure~\ref{fig:appendix_selected_images_brain_space}); similar patterns occur in LAION-fMRI and GOD. Quantitatively, exact-image recurrence across nine pools is higher for Brain-Space than for Image-Space and Random selection at every dataset and budget. At $N=20$, $31.7$--$44.4\%$ of Brain-Space selections belong to images chosen in at least five of nine pools, compared with $7.8$--$13.3\%$ for Image-Space.

\vspace{-0.15cm}
\paragraph{Analysis of selected sets across visual and brain spaces.}
In Appendices~\ref{app:selection_geometry_quantitative}
and~\ref{app:selection_geometry}, we investigate how well the same selected
sets cover the candidate population in three spaces: Image-Space,
Brain-Space, and Target Brain-Space, and complement this with t-SNE
visualizations showing where the selected images lie in these representations.
Here, Brain-Space is constructed from predicted responses of the previously
scanned source participants, while Target Brain-Space is defined by the
measured responses of the target participant.
The visualizations suggest that Brain-Space and Image-Space often select
different images from similar regions of Image-Space, while Brain-Space selection
covers regions in Brain-Space that are sparsely covered by Image-Space selection. Quantitatively, stronger Image-Space coverage does not
necessarily translate into stronger coverage of brain responses. Brain-Space
selection best covers the Target
Brain-Space among the methods. This suggests that selecting images to represent the source participants'
Brain-Space also selects images that better represent the range of responses
observed in the new participant.
\vspace{-0.15cm}

\section{Discussion}
\label{sec:Conclusion}
\vspace{-0.15cm}

Rapidly characterizing an individual's visual representations from only a
few image--fMRI pairs is practically important. Image-to-fMRI encoders extend
what can be learned from fMRI measurements by predicting participant-specific
responses to unscanned images, while cross-subject transfer further reduces
the amount of data required to fine-tune a pre-trained model on a new participant. This makes the choice of
the few images that are actually scanned an important part of the problem.
Our work treats this as an experimental-design problem, optimizing the small
image set specifically to support efficient encoder transfer.

The improvement over Random sampling establishes the value of optimized stimulus selection, but the additional advantage over Image-Space is also significant. We hypothesize that this gap reflects an imperfect correspondence between visual and neural representations. Although deep networks capture aspects of visual brain representations, as assessed by benchmarks such as Brain-Score~\citep{schrimpf2018brain,schrimpf2020integrative}, this correspondence remains incomplete \citep{xu2021limits}. Similarities in image-feature space may therefore differ from those in Brain-Space, so a set covering image space well does not necessarily provide good coverage of brain responses. 
Indeed, selecting images to maximize Image-Space coverage yields the lowest coverage of the target participant's measured responses among the methods compared in this analysis (Appendix~\ref{app:selection_geometry_quantitative}).
The ROI results provide a complementary pattern: at $N=20$, Image-Space and Brain-Space selection perform similarly in early visual cortex (V1--V3), while Brain-Space provides larger gains in higher-level visual areas, including face- and body-selective regions and especially the scene-selective PPA and RSC (Figure~\ref{fig:nsd_overview}.b). One possible interpretation is that mapping images into Brain-Space
emphasizes distinctions underweighted by generic visual similarities that may be particularly relevant to higher-level visual responses, making the selected sets more representative of neural responses.

Our primary goal was to investigate whether neural representations learned from previously scanned subjects can guide stimulus selection for new participants. We use established selection objectives across image and brain-response spaces, allowing us to isolate the contribution of the representation used for selection. Importantly, coverage is not necessarily optimal for encoder training: images eliciting similar neural responses may still provide complementary learning signals if their visual features differ. More generally, optimal selection may depend on the visual feature space, neural responses, and the encoding model itself. We therefore also evaluated model-aware alternatives, including GLISTER-style gradient alignment \citep{killamsetty2021glister} and uncertainty-based active learning \citep{beluch2018power,lakshminarayanan2017simple}. Interestingly, iterative source-subject uncertainty selection outperformed online target-subject uncertainty selection, although both remained below Brain-Space Coverage on average (Appendix~\ref{app:uncertainty_selection}). GLISTER-style selection, also leveraging source-subject information, achieved comparable performance to Brain-Space Coverage (Appendix~\ref{app:gradient_selection}). 
We believe a promising direction for future work is to further explore and combine different stimulus-selection objectives using representation spaces learned from previously collected neural data.


Across methods, the largest gains appear in the low-data regime, where the choice of each
measured image has the greatest influence on the information available for
adaptation. One possible explanation is that, as the budget grows, even
random sampling increasingly captures the diversity of the candidate pool,
leaving less room for optimized selection to improve performance.
Extended discussion and limitations are provided in
Appendix~\ref{app:extended_discussion}. Overall, our results support the hypothesis that images covering the neural-response space of previously scanned subjects also form informative training sets for a new individual, allowing selection before collecting any target-subject fMRI. This principle holds consistently across individuals and generalizes across datasets and encoders, showing that shared neural structure can guide not only multi-subject encoder transfer, but also the choice of which images to scan.

\section*{Acknowledgments}
The research of NW, RB, and MI was funded by the European Union (ERC grant No. 101142115). KAN and AN were supported by the Princeton University Dean for Research Innovation Fund for New Industrial Collaborations and by Sophont.


\bibliography{iclr2027_conference}
\bibliographystyle{iclr2027_conference}

\newpage
\appendix
\begin{center}
    {\LARGE \bfseries Appendix}
\end{center}
\renewcommand{\thefigure}{S\arabic{figure}}  
\renewcommand{\thetable}{T\arabic{table}}    

\setcounter{figure}{0} 
\setcounter{table}{0}

\section{Ablations and Robustness Analyses}
\label{app:ablations}

\subsection{Representation and selection-objective contributions}
\label{app:ablation_representation_objective}

To disentangle the contribution of the representation from that of the
selection objective, we evaluate the same selection rules across visual and
brain spaces. Table~\ref{tab:appendix_nsd_objective_three_pool} reports this
matched comparison for all eight NSD subjects, using three candidate pools
and \(N\in\{20,40,60,80,100\}\).
The results show a clear interaction between representation and objective.
Within image space, \(k\)-means is generally the strongest selection rule,
particularly with CLIP full-token features. In brain space, both \(k\)-means
and coverage substantially outperform ED and \(k\)-center, with coverage
achieving the highest performance at every evaluated budget. Thus, the
advantage of our main method does not follow simply from performing selection
in brain space: the choice of selection objective is also important, with
population coverage providing the strongest combination.

\begin{table*}[h]
\centering
\small
\setlength{\tabcolsep}{5pt}
\renewcommand{\arraystretch}{1.08}
\caption{\textbf{Representation-by-objective comparison on NSD.}
Median voxelwise Pearson correlation on the fixed test set for all eight NSD
subjects (higher is better). We apply the same selection objectives across
CLIP CLS, CLIP full-token, and Brain-Space representations, with \(k\)-center
included as an additional diversity baseline. Each cell first averages the
same three matched candidate pools within each subject and then averages
subjects equally. This matched comparison isolates the contributions of the
representation and selection objective to downstream encoding performance.}
\label{tab:appendix_nsd_objective_three_pool}
\vspace{-0.15cm}
\begin{tabular*}{\textwidth}{@{\extracolsep{\fill}}ll|*{5}{c}@{}}
\toprule
\textbf{Representation} & \textbf{Selection} & \textbf{$N=20$} & \textbf{$N=40$} & \textbf{$N=60$} & \textbf{$N=80$} & \textbf{$N=100$} \\
\midrule
- & Randomly & .232 & .294 & .327 & .346 & .361 \\
\addlinespace[3pt]
\multirow{4}{*}{\shortstack[c]{Image-Space\\(CLIP CLS)}} & ED & .231 & .290 & .325 & .341 & .354 \\
 & k-means & .247 & .303 & .334 & .347 & .360 \\
 & k-center & .226 & .282 & .317 & .333 & .349 \\
 & Coverage & .234 & .296 & .332 & .346 & .361 \\
\addlinespace[3pt]
\multirow{4}{*}{\shortstack[c]{Image-Space\\(CLIP Full)}} & ED & .215 & .270 & .309 & .326 & .343 \\
 & k-means & .259 & .310 & .335 & .351 & .364 \\
 & k-center & .224 & .271 & .300 & .315 & .330 \\
 & Coverage & .252 & .306 & .333 & .345 & .361 \\
\addlinespace[3pt]
\multirow{4}{*}{\shortstack[c]{Brain-Space\\(fMRI)}} & ED & .179 & .218 & .252 & .279 & .301 \\
 & k-means & .281 & .322 & .347 & .353 & .368 \\
 & k-center & .198 & .245 & .279 & .304 & .325 \\
 & Coverage & .288 & .333 & .353 & .361 & .372 \\
\bottomrule
\end{tabular*}
\end{table*}

\clearpage
\subsection{Scaling to larger image budgets}
\label{app:ablation_high_budget}

Our main experiments focus on the low-data regime \(N\leq100\), where
stimulus selection has the largest effect. As expected, the advantage of
Brain-Space selection decreases as more target-subject data become
available. We nevertheless find that the benefit persists beyond the
smallest image-set sizes.
As shown in Table~\ref{tab:appendix_high_budget}, at \(N=100\),
Brain-Space selection still improves average performance over Random by
\(0.014\) on NSD, \(0.028\) on LAION-fMRI ID, and \(0.032\) on
LAION-fMRI OOD. On LAION-fMRI, smaller but consistent gains also remain
at \(N=200\)--\(300\).

The worst-observed results show a similar, and in some cases larger,
advantage. This is particularly relevant for prospective stimulus
selection, where the quality of the available candidate pool is not known
in advance. At \(N=100\), Brain-Space selection improves worst-observed
performance by \(6.1\%\) on NSD, \(9.6\%\) on LAION-fMRI ID, and
\(17.6\%\) on LAION-fMRI OOD relative to Random sampling. At \(N=200\),
the corresponding relative improvements are \(2.4\%\), \(3.2\%\), and
\(6.5\%\), respectively, and at \(N=300\) they are \(1.6\%\), \(2.2\%\),
and \(3.1\%\). Thus, the benefit is strongest in the low-data regime and
gradually diminishes as the training budget increases.

\begin{table*}[h]
\centering
\small
\setlength{\tabcolsep}{3pt}
\renewcommand{\arraystretch}{1.08}
\caption{\textbf{Scaling to larger image budgets.}
Median voxelwise Pearson correlation on the NSD and LAION-fMRI ID and OOD
fixed test sets. Each cell reports average / worst-observed
performance across candidate pools, first summarized within each participant
and then averaged across participants. Brain-Space uses
linear-NCSNR-weighted coverage in responses predicted by the Universal
Encoder.}
\label{tab:appendix_high_budget}
\vspace{-0.15cm}
\begin{tabular*}{\textwidth}{@{\extracolsep{\fill}}clcccccc@{}}
\toprule
\textbf{Dataset} & \textbf{Method} & \textbf{$N=20$} & \textbf{$N=100$} & \textbf{$N=200$} & \textbf{$N=300$} & \textbf{$N=500$} & \textbf{$N=1000$} \\
\midrule
\multirow{2}{*}{NSD} & Random & .230 / .193 & .358 / .344 & .378 / .370 & .388 / .380 & .402 / .395 & .423 / .419 \\
 & Brain-Space & \textbf{.288} / \textbf{.273} & \textbf{.372} / \textbf{.365} & \textbf{.384} / \textbf{.379} & \textbf{.391} / \textbf{.386} & \textbf{.404} / \textbf{.399} & \textbf{.423} / \textbf{.420} \\
\addlinespace[3pt]
\multirow{2}{*}{\shortstack[c]{LAION-fMRI\\(ID)}} & Random & .238 / .188 & .405 / .386 & .449 / .439 & .462 / .453 & .478 / .471 & \textbf{.495} / .490 \\
 & Brain-Space & \textbf{.322} / \textbf{.292} & \textbf{.433} / \textbf{.423} & \textbf{.460} / \textbf{.453} & \textbf{.469} / \textbf{.463} & \textbf{.481} / \textbf{.476} & .494 / \textbf{.490} \\
\addlinespace[3pt]
\multirow{2}{*}{\shortstack[c]{LAION-fMRI\\(OOD)}} & Random & .237 / .160 & .388 / .341 & .425 / .397 & .439 / .420 & .455 / .442 & .476 / .464 \\
 & Brain-Space & \textbf{.334} / \textbf{.300} & \textbf{.420} / \textbf{.401} & \textbf{.437} / \textbf{.423} & \textbf{.449} / \textbf{.433} & \textbf{.463} / \textbf{.452} & \textbf{.478} / \textbf{.468} \\
\bottomrule
\end{tabular*}
\end{table*}

\subsubsection{Comparison with Full-Data Encoding Performance}
\label{app:full_data_comparison}

To quantify the cost of reducing the scanning budget, we compare encoding performance using small selected image sets with a reference model trained on the full available training data. For NSD, the full training set contains approximately 8,300--9,000 images per subject, while LAION-fMRI contains approximately 4,660 images per subject. We evaluate the corresponding models on the same fixed test splits used in the main experiments.

Table~\ref{tab:full_data_comparison} combines our existing results at $N=20$, $100$, and $1,000$ with the full-data reference. On NSD, Brain-Space Coverage achieves a median voxelwise Pearson correlation of $0.288$ using only 20 images, compared with $0.4658$ using the full dataset. Performance increases to $0.372$ with 100 images and $0.423$ with 1,000 images. Similar trends are observed on LAION-fMRI, for both in-distribution and out-of-distribution evaluation.

These results show that reducing the acquisition budget incurs a degradation in absolute encoding accuracy, particularly at very small budgets. However, optimized stimulus selection enables useful predictive performance with far fewer measurements. The required scanning budget ultimately depends on the accuracy needed for the intended downstream application.

\begin{table}[h]
\centering
\caption{Encoding performance compared with full-data training. Median voxelwise Pearson correlation on the fixed NSD and LAION-fMRI test sets. Small-set results use Brain-Space Coverage and average across candidate pools and participants; full-data results use all available training images.}
\label{tab:full_data_comparison}
\begin{tabular}{lcccc}
\toprule
Dataset & $N=20$ & $N=100$ & $N=1000$ & Full data \\
\midrule
NSD & 0.288 & 0.372 & 0.423 & 0.4658 \\
LAION-fMRI (ID) & 0.322 & 0.433 & 0.494 & 0.5134 \\
LAION-fMRI (OOD) & 0.334 & 0.420 & 0.478 & 0.5055 \\
\bottomrule
\end{tabular}
\end{table}

\clearpage
\subsection{Visual representation and selection objective}
\label{app:ablation_visual_objective}

We first examined how the choice of representation and selection objective
affects downstream encoding performance. Table~\ref{tab:appendix_representation_validation_test}
compares CLIP and DINOv2 representations, using both CLS and full-token
features, together with coverage, \(k\)-means, and effective-dimensionality
(ED) selection. This development analysis uses NSD Subjects 1--2, three
matched candidate pools, and \(N\in\{20,60,100\}\). For each pool, selection
is evaluated on the unused 20\% complement of the training images; the
corresponding fixed-test results are shown only as a descriptive check.

CLIP and DINOv2 perform similarly overall, while full-token representations
are generally more effective than CLS features in the smallest-data regime.
Brain-Space coverage also performs strongly in this initial comparison.
Within CLIP Full, however, coverage and \(k\)-means are very close on
Subjects 1--2 and their relative performance varies across budgets.
We therefore expanded the held-out comparison used to select the final
Image-Space objective to all eight NSD subjects.

As shown in Table~\ref{tab:appendix_clip_objective_all_subject_validation},
\(k\)-means outperforms coverage at every evaluated budget
\(N\in\{20,40,60,80,100\}\) on the unused-complement validation sets.
Averaging budgets, candidate pools, and subjects equally gives a selection
score of \(0.3312\) for \(k\)-means and \(0.3243\) for coverage. We therefore
use CLIP full-token \(k\)-means as the primary Image-Space baseline in the
main experiments. The expanded method-selection analysis also considered
the other CLIP representation/objective variants; the table highlights the
two closest full-token alternatives that determined the final choice.

\begin{table}[ht]
\centering
\small
\setlength{\tabcolsep}{5pt}
\caption{\textbf{Expanded held-out validation for the CLIP selection objective.}
Because CLIP full-token coverage and \(k\)-means were close in the initial
Subjects 1--2 development comparison, we extended their validation to all
eight NSD subjects. Values are median voxelwise Pearson correlations on each
pool's unused 20\% complement, averaged equally across subjects and three
matched candidate pools. \(k\)-means is higher at every evaluated budget;
averaging equally across budgets gives selection scores of \(0.3312\) for
\(k\)-means and \(0.3243\) for coverage.}
\vspace{-0.2cm}
\label{tab:appendix_clip_objective_all_subject_validation}
\begin{tabular}{@{}lccccc@{}}
\toprule
\textbf{Selection} &
\textbf{$N=20$} &
\textbf{$N=40$} &
\textbf{$N=60$} &
\textbf{$N=80$} &
\textbf{$N=100$} \\
\midrule
Coverage & .2553 & .3099 & .3367 & .3514 & .3684 \\
$k$-means & \textbf{.2636} & \textbf{.3167} & \textbf{.3433} & \textbf{.3593} & \textbf{.3731} \\
\bottomrule
\end{tabular}
\end{table}

\vspace{-0.05cm}
\begin{table*}[h]
\centering
\small
\setlength{\tabcolsep}{4.5pt}
\renewcommand{\arraystretch}{1.06}
\caption{\textbf{Matched representation and objective development ablation.}
Median voxelwise Pearson correlation for NSD Subjects 1--2, averaged over
three matched candidate pools (higher is better). For each pool, the unused
20\% complement of the training images forms the validation set; fixed-test
results are shown only as a descriptive check. We compare CLIP and DINOv2
CLS and full-token representations across coverage, \(k\)-means, and
effective-dimensionality (ED) selection, together with Brain-Space
representations predicted by the Universal Encoder.}
\label{tab:appendix_representation_validation_test}
\vspace{-0.2cm}
\begin{tabular*}{\textwidth}{@{\extracolsep{\fill}}llcccccc@{}}
\toprule
& & \multicolumn{3}{c}{\textbf{Unused-complement validation}} & \multicolumn{3}{c}{\textbf{Fixed test}} \\
\cmidrule(lr){3-5}\cmidrule(lr){6-8}
\textbf{Objective} & \textbf{Representation} & \textbf{$N=20$} & \textbf{$N=60$} & \textbf{$N=100$} & \textbf{$N=20$} & \textbf{$N=60$} & \textbf{$N=100$} \\
\midrule
Random & Randomly Sampled & .2790 & .4102 & .4585 & .2813 & .4085 & .4545 \\
\addlinespace[3pt]
\multirow{5}{*}{Coverage} & CLIP CLS & .2867 & .4228 & .4602 & .2917 & .4217 & .4591 \\
 & DINOv2 CLS & .2802 & .4199 & .4589 & .2816 & .4198 & .4549 \\
 & CLIP Full & .3123 & .4311 & .4608 & .3168 & .4331 & .4601 \\
 & DINOv2 Full & .3199 & .4306 & .4609 & .3201 & .4298 & .4588 \\
 & Brain-Space & .3452 & .4403 & .4658 & .3472 & .4368 & .4607 \\
\addlinespace[3pt]
\multirow{5}{*}{k-means} & CLIP CLS & .3101 & .4167 & .4591 & .3125 & .4149 & .4564 \\
 & DINOv2 CLS & .2786 & .4141 & .4520 & .2845 & .3923 & .4248 \\
 & CLIP Full & .3095 & .4296 & .4602 & .3139 & .4284 & .4574 \\
 & DINOv2 Full & .3098 & .4214 & .4640 & .3136 & .3992 & .4319 \\
 & Brain-Space & .3312 & .4324 & .4653 & .3284 & .4292 & .4575 \\
\addlinespace[3pt]
\multirow{5}{*}{ED} & CLIP CLS & .2694 & .4094 & .4555 & .2672 & .4048 & .4475 \\
 & DINOv2 CLS & .2708 & .4077 & .4569 & .2803 & .3869 & .4263 \\
 & CLIP Full & .2609 & .3885 & .4413 & .2646 & .3838 & .4345 \\
 & DINOv2 Full & .2522 & .3875 & .4357 & .2496 & .3803 & .4281 \\
 & Brain-Space & .2056 & .3066 & .3889 & .2026 & .3030 & .3846 \\
\bottomrule
\end{tabular*}
\end{table*}

\clearpage
\subsection{Stimulus selection using the fMRI encoder's visual representations}
\label{app:ablation_encoder_visual_features}

The Universal Encoder uses a DINOv2-based visual backbone, raising
the question of whether its learned visual representations provide
better features for stimulus selection than ordinary pretrained
visual features. We therefore compare frozen CLIP and DINOv2
representations with visual features extracted from different stages
of the Universal Encoder, while keeping downstream adaptation fixed.

\paragraph{Representations and evaluation.}
We compare CLIP full patch-token features with four DINOv2
representations: (i) frozen final patch tokens; (ii) final patch
tokens incorporating the encoder's learned low-rank adaptation
(LoRA) residuals; (iii) multilevel projected features immediately
before voxel attention, with LoRA enabled; and (iv) the same
projected features with LoRA disabled. The projected representations
combine features from layers 1, 6, 12, 18, and 24 after learned
layer-specific normalization and projection. Importantly, disabling
LoRA removes the backbone adaptation but retains the fMRI-trained
normalization and projection layers, so this condition is distinct
from ordinary frozen DINOv2.

Each representation is evaluated with Coverage and $k$-means using
NSD Subjects 1 and 2, three matched candidate pools, and
$N\in\{20,60,100\}$. All selected sets use the same Universal-Encoder
adaptation procedure, training only the target voxel embeddings.
Performance is evaluated on the fixed test set, averaging pools
within each subject and then weighting subjects equally.

\paragraph{Frozen visual features remain competitive.}
Table~\ref{tab:appendix_encoder_visual_features} shows that
encoder-derived visual features do not consistently improve
stimulus selection over the frozen representations. With Coverage
at $N=20$, frozen DINOv2 achieves $0.3201$, close to the strongest
encoder-derived condition at $0.3209$. Frozen CLIP achieves the
highest performance at $N=60$ and nearly matches the best result
at $N=100$. The effect of adaptation nevertheless depends on the
selection objective: several encoder-derived representations
improve over frozen DINOv2 with $k$-means at the larger budgets.
Thus, adaptation can help particular representation--objective
combinations, but does not yield a consistent advantage over the
competitive frozen-feature conditions. These findings suggest
that visual features learned for response prediction do not
automatically provide better similarities for choosing training
images, supporting the use of standard pretrained features as
Image-Space controls.

\begin{table*}[h]
\centering
\small
\setlength{\tabcolsep}{8pt}
\renewcommand{\arraystretch}{1.12}
\caption{\textbf{Image-Space selection using pretrained and encoder-derived
visual representations.}
Median voxelwise Pearson correlation on the fixed NSD test set for Subjects
1--2, averaged over three matched candidate pools within each subject and
then equally across subjects. Each representation is evaluated using Coverage
and $k$-means. CLIP Full and DINOv2 Full denote the standard pretrained
representations. DINOv2 Full (adapted) includes the visual-backbone adaptation
learned within the Universal Encoder. Both DINOv2 Projected variants use the
encoder's learned multilevel normalization and projection layers; they differ
only in whether the adapted or base DINOv2 backbone is used. Bold marks the
highest value at each image-set size.}
\label{tab:appendix_encoder_visual_features}

\begin{tabular}{@{}llccc@{}}
\toprule
\textbf{Visual Representation}
& \textbf{Selection Objective}
& \multicolumn{3}{c}{\textbf{Image-Set Size}} \\
\cmidrule(lr){3-5}
& & $20$ & $60$ & $100$ \\
\midrule

\multirow{2}{*}{CLIP Full}
& Coverage
& 0.3168 & 0.4331 & 0.4601 \\
& $k$-means
& 0.3139 & 0.4284 & 0.4574 \\

\addlinespace[6pt]

\multirow{2}{*}{DINOv2 Full}
& Coverage
& 0.3201 & 0.4298 & 0.4588 \\
& $k$-means
& 0.3136 & 0.3992 & 0.4319 \\

\addlinespace[6pt]

\multirow{2}{*}{DINOv2 Full (adapted)}
& Coverage
& 0.2954 & 0.4216 & 0.4547 \\
& $k$-means
& 0.3059 & 0.4213 & 0.4572 \\

\addlinespace[6pt]

\multirow{2}{*}{DINOv2 Projected (adapted backbone)}
& Coverage
& 0.3089 & 0.4236 & 0.4593 \\
& $k$-means
& 0.2768 & 0.4160 & 0.4531 \\

\addlinespace[6pt]

\multirow{2}{*}{DINOv2 Projected (base backbone)}
& Coverage
& 0.3209 & 0.4259 & 0.4603 \\
& $k$-means
& 0.3117 & 0.4175 & 0.4522 \\

\bottomrule
\end{tabular}
\end{table*}

\clearpage
\subsection{Source-voxel reliability weighting}
\label{app:ablation_ncsnr}

We next test whether accounting for source-voxel reliability improves
Brain-Space selection. We compare coverage using the standardized predicted
responses directly with coverage after weighting each source voxel by its
normalized NCSNR. This development experiment uses NSD Subjects 1--2, three
matched candidate pools, and \(N\in\{20,60,100\}\). The unused
20\% complement of each candidate pool is used for validation, while
fixed-test performance is reported only as a descriptive check.
As shown in Table~\ref{tab:appendix_ncsnr}, linear NCSNR weighting improves
validation performance at \(N=20\) and \(N=60\), while the two variants are
nearly identical at \(N=100\). Under the predeclared selection criterion,
which averages performance equally across validation budgets, linear NCSNR
achieves \(0.4171\) compared with \(0.4126\) without weighting. We therefore
use linear NCSNR weighting for Brain-Space selection in the main experiments.

\begin{table*}[h]
\centering
\small
\setlength{\tabcolsep}{4.5pt}
\renewcommand{\arraystretch}{1.08}
\caption{\textbf{Source-voxel reliability weighting.}
Median voxelwise Pearson correlation for NSD Subjects 1--2 comparing
unweighted and linear-NCSNR-weighted Brain-Space coverage (higher is better).
Values are averaged over three matched candidate pools. For each pool, the
unused 20\% complement forms the validation set used to select the weighting
scheme; fixed-test results are shown only as a descriptive check.}
\label{tab:appendix_ncsnr}
\vspace{-0.15cm}
\begin{tabular*}{\textwidth}{@{\extracolsep{\fill}}lcccccc@{}}
\toprule
& \multicolumn{3}{c}{\textbf{Unused-complement validation}} & \multicolumn{3}{c}{\textbf{Fixed test}} \\
\cmidrule(lr){2-4}\cmidrule(lr){5-7}
\textbf{Method} & \textbf{$N=20$} & \textbf{$N=60$} & \textbf{$N=100$} & \textbf{$N=20$} & \textbf{$N=60$} & \textbf{$N=100$} \\
\midrule
Random & .2790 & .4102 & .4585 & .2813 & .4085 & .4545 \\
Brain-Space Coverage (unweighted)
 & .3352 & .4359 & \textbf{.4668} & .3327 & .4320 & \textbf{.4634} \\
Brain-Space Coverage (linear NCSNR) & \textbf{.3452} & \textbf{.4403} & .4658 & \textbf{.3472} & \textbf{.4368} & .4607 \\
\bottomrule
\end{tabular*}
\end{table*}

\clearpage
\subsection{Measured vs. Predicted Source Responses for Stimulus Selection}
\label{app:measured_vs_predicted}

We examine the effect of source-encoder prediction errors on Brain-Space Coverage by comparing stimulus selection using predicted versus measured source-subject fMRI responses. Since measured source responses are generally unavailable for the target subject's candidate images, we construct a separate controlled experiment using the 1,000 shared NSD images, for which measured responses are available across subjects.

We evaluate NSD Subjects 1--2 as held-out targets, using three matched candidate pools of 800 shared images each and budgets $N\in\{20,60,100\}$. For target S1, the source subjects are S2, S5, and S7; for target S2, they are S1, S5, and S7. The target subject is excluded from the selection encoder, and measured target responses are never used during selection. Under the original encoder-training protocol, shared images were excluded from source-encoder training.

Both selection conditions use identical preprocessing: voxelwise standardization within each candidate pool, linear NCSNR weighting, concatenation of the three source-subject response spaces, and L2 normalization. Standardization statistics are estimated separately for measured and predicted responses. The same greedy facility-location objective with nonnegative cosine similarity is then applied to both representations.

For downstream evaluation, we construct a separate fixed test set of 1,000 nonshared images per target subject, sampled from their original training images and disjoint from the shared candidate universe. For each selected set, we adapt the Universal Encoder using the measured target responses, following the standard 100-epoch transfer-learning procedure (Appendix~\ref{app:encoder_transfer}). Only freshly initialized target voxel embeddings are optimized, with all pretrained parameters frozen. The optimizer, training settings, and initializations are matched across selection methods. Performance is measured by median voxelwise Pearson correlation on the fixed nonshared test set, averaged across three candidate pools within each subject and then equally across subjects.

As shown in Table~\ref{tab:measured_vs_predicted}, measured-response selection outperforms predicted-response selection at every budget. The advantage is largest at $N=20$ ($0.3435$ versus $0.3107$) and decreases as the budget increases. This indicates that source-encoder prediction errors can limit stimulus-selection effectiveness, particularly in the low-data regime. However, predicted responses enable selection from arbitrary image collections without requiring source-subject measurements for those images. Because this experiment uses a different candidate universe and test split, its absolute scores are not directly comparable to the main NSD results.

\begin{table}[h]
\centering
\caption{Measured versus predicted source-response selection on NSD Subjects 1--2. Median voxelwise Pearson correlation on a separate fixed test set of 1,000 nonshared target images. Results are averaged across three matched candidate pools and then equally across subjects.}
\label{tab:measured_vs_predicted}
\begin{tabular}{lccc}
\toprule
Selection Method & $N=20$ & $N=60$ & $N=100$ \\
\midrule
Random Sampling & 0.2850 & 0.4115 & 0.4556 \\
Brain-Space (predicted sources) & 0.3107 & 0.4187 & 0.4524 \\
Brain-Space (measured sources) & \textbf{0.3435} & \textbf{0.4401} & \textbf{0.4618} \\
\bottomrule
\end{tabular}
\end{table}

\clearpage
\subsection{Effect of Unit Normalization on Stimulus Selection}
\label{app:normalization}

Our Brain-Space Coverage method uses cosine similarity, emphasizing the direction of predicted fMRI response patterns rather than their magnitude. To examine whether unit normalization benefits stimulus selection, we compare squared-Euclidean coverage with and without unit normalization, alongside our original clipped-cosine coverage objective.

We follow the standard ablation protocol on NSD Subjects 1--2, using three matched candidate pools and budgets $N\in\{20,60,100\}$. All methods use identical voxel standardization, NCSNR weighting, and downstream adaptation, with 100 training epochs and a fixed seed. Unit normalization is applied only to the representations used for selection. Performance is measured by median voxelwise Pearson correlation on the fixed test set, averaged across pools and then equally across subjects.

Unit normalization improves Euclidean coverage at every budget, with the largest gain at $N=20$ (0.3452 versus 0.2803). Our original cosine-based coverage performs slightly better at all budgets. These results support the use of unit-normalized response patterns for stimulus selection in the evaluated setting, although they do not establish that normalization is universally preferable.

\begin{table}[h]
\centering
\caption{Effect of unit normalization on Brain-Space stimulus selection. Median voxelwise Pearson correlation on NSD Subjects 1--2, averaged across three matched candidate pools.}
\label{tab:normalization}
\begin{tabular}{lccc}
\toprule
Selection Method & $N=20$ & $N=60$ & $N=100$ \\
\midrule
Euclidean Coverage (unnormalized) & 0.2803 & 0.4048 & 0.4516 \\
Euclidean Coverage (unit-normalized) & 0.3452 & 0.4315 & 0.4592 \\
\textbf{Brain-Space Coverage (cosine)} & \textbf{0.3471} & \textbf{0.4368} & \textbf{0.4607} \\
\bottomrule
\end{tabular}
\end{table}


\subsection{Importance of cross-subject model transfer}
\label{app:ablation_transfer}

Our main framework combines cross-subject model transfer with optimized
stimulus selection. To separate these contributions, we compare the standard
transfer setting with target-only training. The target-only model retains the
same pretrained visual backbone, but all fMRI-specific parameters are
reinitialized and learned only from the selected target-subject data. For this
comparison, both target-only and cross-subject models are first trained on
matched randomly selected image sets; we then additionally report
Brain-Space selection with cross-subject transfer.
As shown in Table~\ref{tab:appendix_transfer_importance}, cross-subject
transfer provides a large improvement throughout the low-data regime. At
\(N=20\), median voxelwise correlation increases from \(0.121\) with
target-only training to \(0.232\) with cross-subject transfer. Brain-Space
selection further increases performance to \(0.288\). The same pattern
persists across budgets, showing that optimized stimulus selection provides
an additional benefit on top of the substantial gain from cross-subject
transfer.

\begin{table}[h]
\centering
\small
\setlength{\tabcolsep}{4.5pt}
\renewcommand{\arraystretch}{1.08}
\caption{\textbf{Importance of cross-subject model transfer.}
Median voxelwise Pearson correlation on the NSD fixed test set for all eight
subjects (higher is better). Values are averaged over three matched candidate
pools within each subject and then across subjects equally. Target-only
training retains the pretrained visual backbone but reinitializes all
fMRI-specific parameters, which are learned only from the selected target
data. The Random image sets are matched between target-only and cross-subject
training. Brain-Space Coverage shows the additional gain obtained by
optimizing the selected images.}
\label{tab:appendix_transfer_importance}
\vspace{-0.15cm}
\begin{tabular}{@{}lccccc@{}}
\toprule
\textbf{Training and selection} &
\textbf{$N=20$} &
\textbf{$N=40$} &
\textbf{$N=60$} &
\textbf{$N=80$} &
\textbf{$N=100$} \\
\midrule
Target-only training + Random & .121 & .153 & .169 & .183 & .192 \\
Cross-subject transfer + Random & .232 & .294 & .327 & .346 & .361 \\
Cross-subject transfer + fMRI Coverage & \textbf{.288} & \textbf{.333} & \textbf{.353} & \textbf{.361} & \textbf{.372} \\
\bottomrule
\end{tabular}
\end{table}

\clearpage
\subsection{Sensitivity to the source-subject set}
\label{app:ablation_sources}

Our main Brain-Space representation concatenates predicted responses from
multiple source subjects. We therefore examine how sensitive stimulus
selection is to the particular source-subject set by constructing the brain
representation from each source individually, or from all four sources
together. We use NSD targets S3, S4, S6, and S8 and source subjects
S1, S2, S5, and S7, so that every evaluated source is distinct from every
target. The comparison uses three matched candidate pools and
\(N\in\{20,40,60,80,100\}\).
As shown in Table~\ref{tab:appendix_source_sensitivity}, representations
constructed from a single source subject already achieve performance close
to the four-source representation across budgets. Combining all four sources
provides only a modest additional benefit overall. This suggests that the
selection signal is not strongly dependent on pooling many source subjects.

\paragraph{Consistency of selected images across source subjects.}
We further examine whether different reference subjects select the same images. Using four held-out NSD targets (S3, S4, S6, and S8) and four individual sources (S1, S2, S5, and S7), we measure the average pairwise overlap between selected image sets across three matched candidate pools. Exact-image overlap is relatively low, increasing from 8.6\% at $N=20$ to 15.1\% at $N=100$, but substantially exceeds the expected overlap of independently sampled random sets (0.3--1.5\%). Thus, although the identity of selected images depends on the reference subject, the downstream encoding results in Table~\ref{tab:appendix_source_sensitivity} demonstrate that different selections can provide similarly informative training sets. Combining multiple sources generally achieves the strongest performance.

\begin{table*}[h]
\centering
\small
\setlength{\tabcolsep}{3.5pt}
\renewcommand{\arraystretch}{1.06}
\caption{\textbf{Sensitivity to the source-subject set.}
Median voxelwise Pearson correlation for NSD targets S3, S4, S6, and S8
using Brain-Space coverage constructed from each source subject separately
or from all four sources together. Values first average three matched
candidate pools within each target and then weight targets equally. The
unused 20\% complements provide the primary source-composition comparison;
fixed-test results are shown as a descriptive check.}
\label{tab:appendix_source_sensitivity}
\vspace{-0.15cm}
\begin{tabular*}{\textwidth}{@{\extracolsep{\fill}}l*{10}{c}@{}}
\toprule
& \multicolumn{5}{c}{\textbf{Unused-complement validation}} & \multicolumn{5}{c}{\textbf{Fixed test}} \\
\cmidrule(lr){2-6}\cmidrule(lr){7-11}
\textbf{Source set} & \textbf{20} & \textbf{40} & \textbf{60} & \textbf{80} & \textbf{100} & \textbf{20} & \textbf{40} & \textbf{60} & \textbf{80} & \textbf{100} \\
\midrule
Source S1 & .2435 & .2877 & .3082 & .3133 & .3265 & .2280 & .2668 & .2875 & .2924 & .3046 \\
Source S2 & .2541 & .2910 & .3101 & .3114 & .3237 & .2385 & .2718 & .2899 & .2917 & .3032 \\
Source S5 & .2346 & .2794 & .2984 & .3050 & .3185 & .2207 & .2616 & .2782 & .2848 & .2985 \\
Source S7 & .2403 & .2828 & .3054 & .3108 & .3232 & .2235 & .2647 & .2850 & .2905 & .3030 \\
Sources S1+S2+S5+S7 & .2541 & .2916 & .3094 & .3141 & .3251 & .2387 & .2748 & .2900 & .2958 & .3056 \\
\bottomrule
\end{tabular*}
\end{table*}

\subsection{Robustness to candidate-pool choice}
\label{app:ablation_pool_robustness}

Encoding performance varies across candidate pools, and the
best-performing pool is not known in advance. We therefore examine
whether selection remains effective under less favorable pool
choices. We report worst-observed performance by taking the
minimum score across nine matched candidate pools within each
subject, then averaging these minima equally across subjects.
This summarizes the evaluated pools rather than providing a
performance guarantee for unseen pools.

On NSD, Brain-Space selection provides larger gains over Random
sampling and Image-Space selection in worst-observed performance
than in average performance at every evaluated budget.
Participant-level results are provided in
Table~\ref{tab:appendix_nsd_subject_worst}.
Corresponding results for LAION-fMRI and GOD are provided in
Appendices~\ref{app:additional_laion_subjects}
and~\ref{app:additional_god_subjects}.

\clearpage
\subsection{Effect of Candidate-Pool Size}
\label{app:candidate_pool_size}

We examine whether increasing the number of candidate images improves Brain-Space stimulus selection. We vary the selectable candidate pool from 12.5\% to 100\% of the original pool while holding the scanning budget fixed at $N \in \{20,60,100\}$. Candidate subsets are nested, and the coverage objective uses a fixed reference population, allowing us to isolate the effect of the number of selectable images.

We evaluate all eight NSD subjects and five LAION-fMRI subjects, using three matched candidate pools per subject. Selection uses the standard NCSNR-weighted Brain-Space Coverage method, followed by the same target-subject adaptation procedure as in the main experiments. Performance is measured by median voxelwise Pearson correlation on the fixed test sets, averaged across pools within each subject and then equally across subjects. For LAION-fMRI, we report performance on the OOD test set.
Increasing the candidate-pool size generally provides modest improvements, with the largest differences appearing at $N=20$. The gains are smaller at larger budgets and do not consistently increase with pool size.

These experiments vary candidate availability within existing stimulus distributions. NSD uses COCO images, whereas LAION-fMRI contains a more diverse but smaller image collection. Evaluating substantially larger and more diverse candidate pools, including the potential tradeoff between richer stimulus options and increased source-encoder prediction error, remains an important direction for future work.

\begin{table}[h]
\centering
\caption{Effect of candidate-pool size on NSD (8 subjects). Median voxelwise Pearson correlation across three matched candidate pools per subject.}
\label{tab:pool_size_nsd}
\begin{tabular}{lccc}
\toprule
Available Candidates & $N=20$ & $N=60$ & $N=100$ \\
\midrule
12.5\% & 0.2835 & 0.3425 & 0.3627 \\
25\%   & 0.2916 & 0.3477 & 0.3642 \\
50\%   & 0.2875 & 0.3450 & 0.3643 \\
100\%  & \textbf{0.2931} & \textbf{0.3497} & \textbf{0.3656} \\
\bottomrule
\end{tabular}
\end{table}

\begin{table}[h]
\centering
\caption{Effect of candidate-pool size on LAION-fMRI OOD (5 subjects). Median voxelwise Pearson correlation across three matched candidate pools per subject.}
\label{tab:pool_size_laion}
\begin{tabular}{lccc}
\toprule
Available Candidates & $N=20$ & $N=60$ & $N=100$ \\
\midrule
12.5\% & 0.3135 & 0.3959 & \textbf{0.4178} \\
25\%   & 0.3176 & \textbf{0.3997} & 0.4165 \\
50\%   & \textbf{0.3311} & 0.3960 & 0.4152 \\
100\%  & 0.3295 & 0.3976 & 0.4161 \\
\bottomrule
\end{tabular}
\end{table}

\clearpage

\subsection{Consistency of selected images across candidate pools}
\label{app:selection_consistency}

\begin{figure*}[p]
    \centering
    \includegraphics[
        width=\textwidth,
        height=0.82\textheight,
        keepaspectratio
    ]{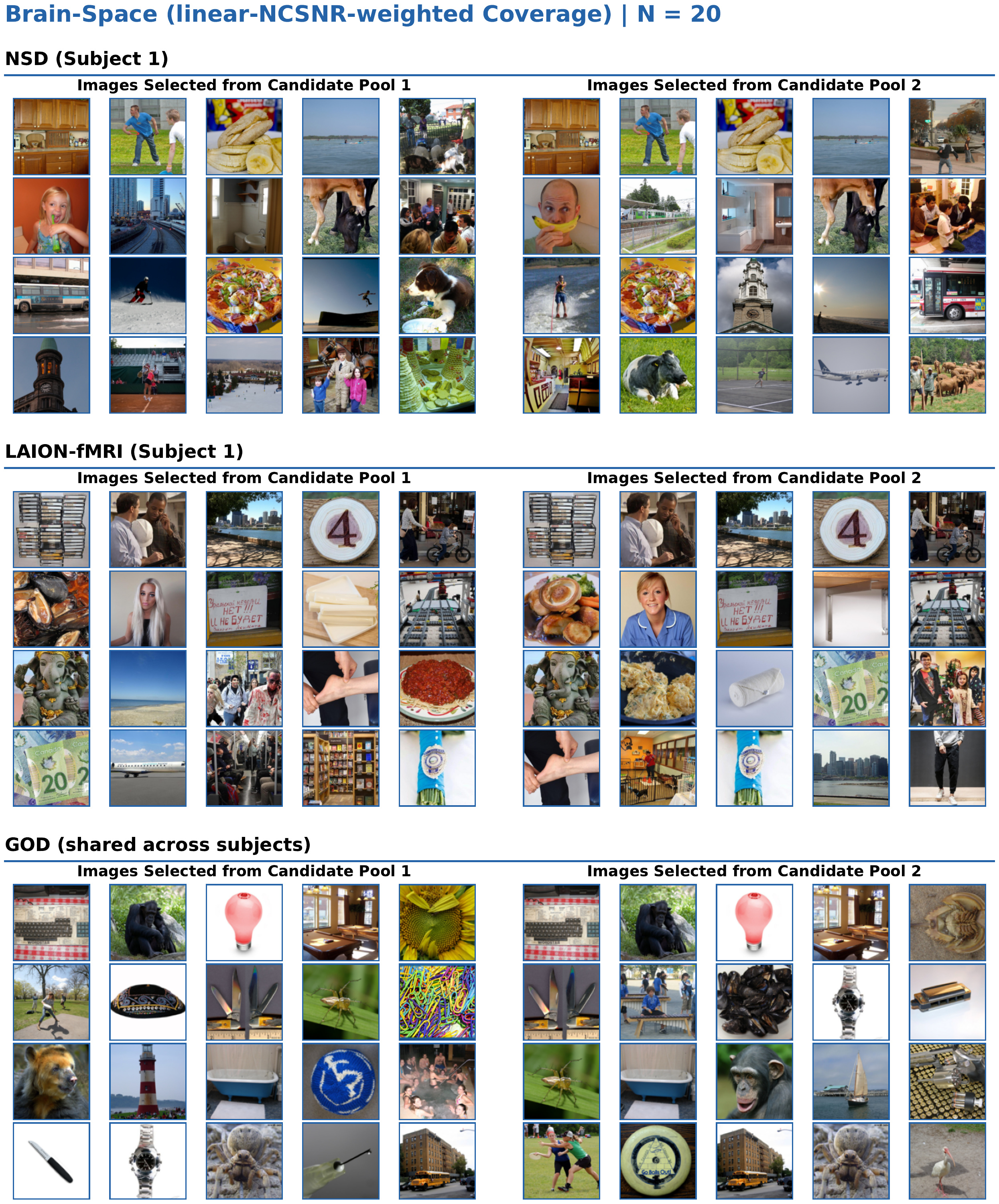}
    \caption{\textbf{Brain-Space selections preserve recurring images
    and visual content across candidate pools.}
    Each dataset block shows $N=20$ images selected from Candidate
    Pool 1 (left) and Candidate Pool 2 (right), arranged in $4\times5$
    grids. Results are shown for NSD Subject 1, LAION-fMRI Subject 1,
    and the GOD selection shared across subjects.
    In addition to exact repetitions, distinct selected images
    often share content or composition, as illustrated by the
    NSD clock towers and tennis scenes. We first visualize how Brain-Space stimulus selection changes when the
available candidate pool changes. Each candidate pool contains 80\% of
the available training images, so pools overlap substantially while
differing in which images are available for selection.}
    \label{fig:appendix_selected_images_brain_space}
\end{figure*}

We first visualize how Brain-Space stimulus selection changes when the
available candidate pool changes. Each candidate pool contains 80\% of
the available training images, so pools overlap substantially while
differing in which images are available for selection.
Figure~\ref{fig:appendix_selected_images_brain_space} shows independently
selected $N=20$ image sets from two such candidate pools for NSD,
LAION-fMRI, and GOD. Despite these differences, many exact images recur
across pools, and several non-identical selections also exhibit similar
semantic content or visual composition.

\paragraph{Visual correspondences extend beyond exact image matches.}
Brain-Space selection preserves both exact images and broader semantic
or compositional structure across candidate pools. In NSD, for example,
the first four selected images are identical across the two pools. The
next several selections are not identical, but remain closely related
semantically: an outdoor scene with people, a face with an object held
near the face, an outdoor road-like scene, a bathroom image, and an
indoor scene containing multiple people. Elsewhere in the two sets,
although the ordering is no longer aligned, similar content appears
again, including bus images, towers, sky-dominated scenes, animal-focused
images, and tennis players. Similar patterns of both exact recurrence
and semantically related selections can also be seen in the LAION-fMRI
and GOD datasets.

\paragraph{Occurrence-weighted cross-pool consistency.}
We quantify exact-image recurrence across all nine matched candidate
pools. For a given budget $N$, let $c_i(N)$ denote the number of pools
in which image $i$ is selected. We call an image consistent if it
is selected in at least five of the nine pools and define
\begin{equation}
\mathrm{Consistency}(N)
=
\frac{\sum_i c_i(N)\,\mathbf{1}[c_i(N)\geq5]}{9N}
\times 100.
\label{eq:selection_consistency}
\end{equation}
The numerator counts every selection occurrence belonging to a
consistent image: an image selected in seven pools contributes
seven, not one. The denominator counts all $9N$ selection occurrences
rather than the number of distinct selected images.

\paragraph{Brain-Space selection is more consistent across pools.}
Table~\ref{tab:appendix_selection_consistency} shows higher
consistency for Brain-Space than for Image-Space or Random selection
at every evaluated dataset and budget. At $N=20$, Brain-Space
consistency is $35.6\%$ on NSD, $44.4\%$ on LAION-fMRI, and
$31.7\%$ on GOD, compared with $13.3\%$, $7.8\%$, and $11.1\%$
for Image-Space, respectively. The advantage persists at larger
budgets, whereas Random selection has near-zero consistency under
this majority-of-pools criterion. Thus, Brain-Space repeatedly
identifies a recurring subset of stimuli despite changes in
candidate-pool composition, complementing the robustness observed
in downstream encoding performance.

\begin{table*}[h]
\centering
\caption{\textbf{Cross-pool consistency of selected images.}
Percentage of selection occurrences belonging to images selected
in at least five of nine candidate pools
(Equation~\ref{eq:selection_consistency}).
Every occurrence of a qualifying image contributes to the numerator;
the denominator is $9N$. The measure uses exact image identities,
not semantic similarity. Bold marks the highest consistency within
each dataset and image budget.}
\label{tab:appendix_selection_consistency}
\setlength{\tabcolsep}{6pt}
\renewcommand{\arraystretch}{1.08}
\begin{tabular*}{\textwidth}{@{\extracolsep{\fill}}llccccc@{}}
\toprule
\textbf{Dataset} & \textbf{Method}
& \textbf{$N=20$} & \textbf{$N=40$} & \textbf{$N=60$}
& \textbf{$N=80$} & \textbf{$N=100$} \\
\midrule

\multirow{3}{*}{NSD}
& Random      & 0.0  & 0.0  & 0.0  & 0.0  & 0.0 \\
& Image-Space & 13.3 & 18.3 & 15.7 & 9.7  & 12.1 \\
& Brain-Space
& \textbf{35.6} & \textbf{35.3} & \textbf{33.7}
& \textbf{35.7} & \textbf{38.7} \\

\addlinespace[3pt]
\multirow{3}{*}{LAION-fMRI}
& Random      & 0.0 & 0.0 & 0.0 & 0.0 & 0.0 \\
& Image-Space & 7.8 & 3.9 & 3.5 & 1.0 & 1.9 \\
& Brain-Space
& \textbf{44.4} & \textbf{40.6} & \textbf{45.6}
& \textbf{50.4} & \textbf{49.4} \\

\addlinespace[3pt]
\multirow{3}{*}{GOD}
& Random      & 0.0  & 0.0 & 0.0 & 0.0 & 0.6 \\
& Image-Space & 11.1 & 3.9 & 2.2 & 3.3 & 3.2 \\
& Brain-Space
& \textbf{31.7} & \textbf{42.2} & \textbf{42.4}
& \textbf{44.4} & \textbf{44.9} \\

\bottomrule
\end{tabular*}
\end{table*}

\clearpage
\subsection{Cross-space evaluation of selected image sets}
\label{app:selection_geometry_quantitative}

We examine what makes the selected images representative, and whether
coverage optimized in predicted source responses carries over to
measured target responses. We compare Random sampling, Image-Space
$k$-means, Image-Space Coverage, and Brain-Space Coverage at $N=20$
and $N=60$. Each selected set is held fixed and evaluated in three
representations: CLIP full-token space, predicted source Brain-Space,
and measured target Brain-Space. Results are averaged across three
matched candidate pools within each of the eight NSD subjects,
followed by equal-subject averaging. Measured target responses are
used only for this post hoc analysis, never for selection.

Tables~\ref{tab:nsd_selection_geometry_n20}
and~\ref{tab:nsd_selection_geometry_n60} report four complementary
geometric summaries. Coverage measures the average nonnegative cosine
similarity between each candidate image and its most similar selected
image. Induced-cluster distortion summarizes the compactness of the
candidate groups represented by the selected images, while worst-case
distance measures how far the least well-represented candidate lies
from its nearest selected image. Effective dimensionality (ED)
describes how broadly the selected-set variation is distributed
across dimensions. Population-based scores use the complete candidate
pool, whereas ED characterizes the selected set itself. Comparisons
are made within each evaluation space, rather than between the
absolute scores of different representations.

\paragraph{Visual-space coverage does not ensure neural-response coverage.}
Image-Space Coverage achieves the highest CLIP coverage at both
budgets, slightly exceeding Image-Space $k$-means. However, this
ordering does not carry over to neural-response space. At $N=20$,
Image-Space Coverage reaches a CLIP coverage score of $0.469$,
compared with $0.465$ for $k$-means, but its measured target-response
coverage is lower: $0.292$ versus $0.303$. It also falls below
Random sampling in both predicted and measured response coverage
at both budgets. Thus, improving how well a set represents the
candidate population in CLIP space does not necessarily improve
how well it represents the corresponding neural responses.
The comparison between Image-Space and Brain-Space Coverage
holds the selection objective fixed, highlighting the importance
of the representation in which coverage is optimized.

\paragraph{The coverage advantage transfers to measured target responses.}
Brain-Space Coverage achieves the highest coverage in predicted
source space, as expected from its objective. More importantly,
its advantage extends to the target participant's measured responses.
At $N=20$, measured-response coverage reaches $0.335$, compared
with $0.303$ for both Image-Space $k$-means and Random sampling.
At $N=60$, the corresponding scores are $0.381$, $0.364$, and
$0.359$. Brain-Space Coverage also yields the lowest measured-space
distortion and worst-case distance at both budgets. These results
support the central premise of cross-subject selection: images
chosen to represent source-subject response patterns also form
a more representative set in the target participant's measured
response space, without using those measurements during selection.

\paragraph{Better neural coverage does not require higher dimensionality.}
Brain-Space Coverage has the lowest ED among the compared methods
in both predicted and measured neural spaces at both budgets,
despite achieving the highest coverage. In CLIP space, however,
its ED remains close to that of Random sampling. The selected
images therefore need not maximize neural-response dimensionality
to represent the candidate population effectively.
This distinction suggests that the benefit is associated with
representative response patterns rather than simply spreading
selected-set variation across more dimensions. The metrics also
capture different aspects of representativeness: at $N=60$,
Random sampling has a slightly lower worst-case distance in
predicted Brain-Space, even though Brain-Space Coverage provides
higher average coverage. The latter therefore improves population
representation without necessarily optimizing every geometric
criterion.

\begin{table*}[h]
\centering
\small
\setlength{\tabcolsep}{8pt}
\caption{\textbf{Cross-space evaluation of selected image sets at $N=20$.}
The same selected NSD image sets are evaluated in CLIP full-token
space, predicted source Brain-Space, and measured target Brain-Space.
Population-based scores use the complete candidate pool; effective
dimensionality (ED) describes the selected set.
Results average three matched pools within each subject and then
weight the eight subjects equally. Target responses are used only
for post hoc evaluation. Arrows indicate the optimization direction
of each metric, and bold marks the best value within each evaluation
space. Scores should be compared between methods within a space,
not across spaces.}
\label{tab:nsd_selection_geometry_n20}
\begin{tabular}{@{}llcccc@{}}
\toprule
Evaluation space & Selection method & Coverage $\uparrow$ & Distortion $\downarrow$ & Worst $\downarrow$ & ED $\uparrow$ \\
\midrule
\multirow{4}{*}{CLIP Full}
& Random & .430 & .608 & 1.346 & \textbf{18.84} \\
& Image-Space $k$-means & .465 & .606 & 1.302 & 18.57 \\
& Image-Space Coverage & \textbf{.469} & \textbf{.603} & \textbf{1.299} & 18.48 \\
& Brain-Space Coverage & .434 & .607 & 1.345 & 18.79 \\
\addlinespace[3pt]
\multirow{4}{*}{Predicted Brain-Space}
& Random & .532 & .605 & 1.799 & 7.02 \\
& Image-Space $k$-means & .523 & .607 & 1.820 & 7.21 \\
& Image-Space Coverage & .456 & .628 & 2.201 & \textbf{7.46} \\
& Brain-Space Coverage & \textbf{.619} & \textbf{.559} & \textbf{1.714} & 5.23 \\
\addlinespace[3pt]
\multirow{4}{*}{Measured Brain-Space}
& Random & .303 & .806 & 1.887 & \textbf{12.42} \\
& Image-Space $k$-means & .303 & .803 & 1.910 & 12.21 \\
& Image-Space Coverage & .292 & .810 & 1.989 & 12.01 \\
& Brain-Space Coverage & \textbf{.335} & \textbf{.795} & \textbf{1.872} & 10.36 \\
\bottomrule
\end{tabular}
\end{table*}

\begin{table*}[h]
\centering
\small
\setlength{\tabcolsep}{8pt}
\caption{\textbf{Cross-space evaluation of selected image sets at $N=60$.}
Evaluation follows the protocol of
Table~\ref{tab:nsd_selection_geometry_n20}, using the complete
candidate population for coverage, induced-cluster distortion,
and worst-case distance, and the selected images for ED.
Results average three matched pools within each subject and then
weight the eight subjects equally. Measured target responses are
used only for post hoc evaluation. Brain-Space Coverage retains
the highest predicted- and measured-response coverage despite
having lower neural-response ED. Bold marks the best value
for each metric within an evaluation space.}
\label{tab:nsd_selection_geometry_n60}
\begin{tabular}{@{}llcccc@{}}
\toprule
Evaluation space & Selection method & Coverage $\uparrow$ & Distortion $\downarrow$ & Worst $\downarrow$ & ED $\uparrow$ \\
\midrule
\multirow{4}{*}{CLIP Full}
& Random & .443 & .600 & 1.337 & \textbf{57.86} \\
& Image-Space $k$-means & .470 & .599 & 1.301 & 57.25 \\
& Image-Space Coverage & \textbf{.474} & \textbf{.594} & \textbf{1.294} & 56.06 \\
& Brain-Space Coverage & .452 & .601 & 1.324 & 57.55 \\
\addlinespace[3pt]
\multirow{4}{*}{Predicted Brain-Space}
& Random & .612 & .521 & \textbf{1.576} & \textbf{9.42} \\
& Image-Space $k$-means & .613 & .522 & 1.579 & 9.25 \\
& Image-Space Coverage & .580 & .536 & 1.822 & 9.16 \\
& Brain-Space Coverage & \textbf{.675} & \textbf{.485} & 1.581 & 6.66 \\
\addlinespace[3pt]
\multirow{4}{*}{Measured Brain-Space}
& Random & .359 & .760 & 1.797 & 22.01 \\
& Image-Space $k$-means & .364 & .760 & 1.803 & 20.73 \\
& Image-Space Coverage & .350 & .764 & 1.849 & \textbf{22.45} \\
& Brain-Space Coverage & \textbf{.381} & \textbf{.753} & \textbf{1.790} & 18.04 \\
\bottomrule
\end{tabular}
\end{table*}

\clearpage
\subsection{Visualizing selection across visual and neural representations}
\label{app:selection_geometry}

\begin{figure*}[p]
    \centering
    \includegraphics[
        width=\textwidth,
        height=0.82\textheight,
        keepaspectratio
    ]{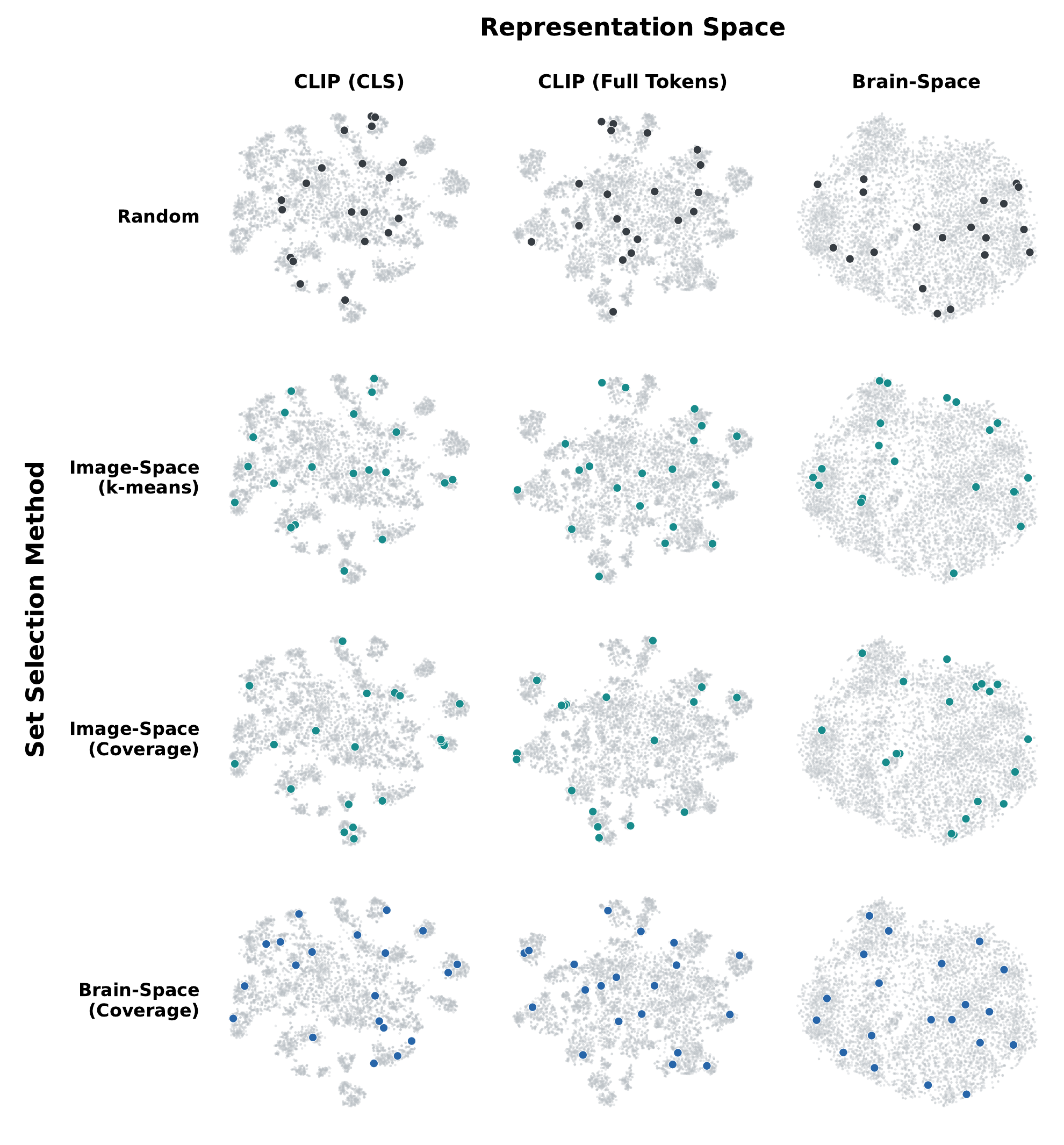}
    \caption{\textbf{Selected images occupy different neighborhoods
    across visual and neural representations at $N=20$.}
    Rows show Random sampling, Image-Space $k$-means, Image-Space
    Coverage, and Brain-Space Coverage for NSD Subject~1, Pool~1.
    Columns show independently computed PCA-50/t-SNE projections
    of CLIP CLS, CLIP full-token, and predicted Brain-Space
    representations. Gray points denote all candidate images;
    highlighted points denote the selected set.
    Coordinates are fixed across methods within each column.
    Image-Space selection uses full-token features; CLS is an
    additional visualization only. The maps illustrate
    representation-dependent selection patterns, not quantitative
    distances or coverage in the original spaces.}
    \label{fig:selection_geometry_s01_p1_n020}
\end{figure*}

\begin{figure*}[p]
    \centering
    \includegraphics[
        width=\textwidth,
        height=0.82\textheight,
        keepaspectratio
    ]{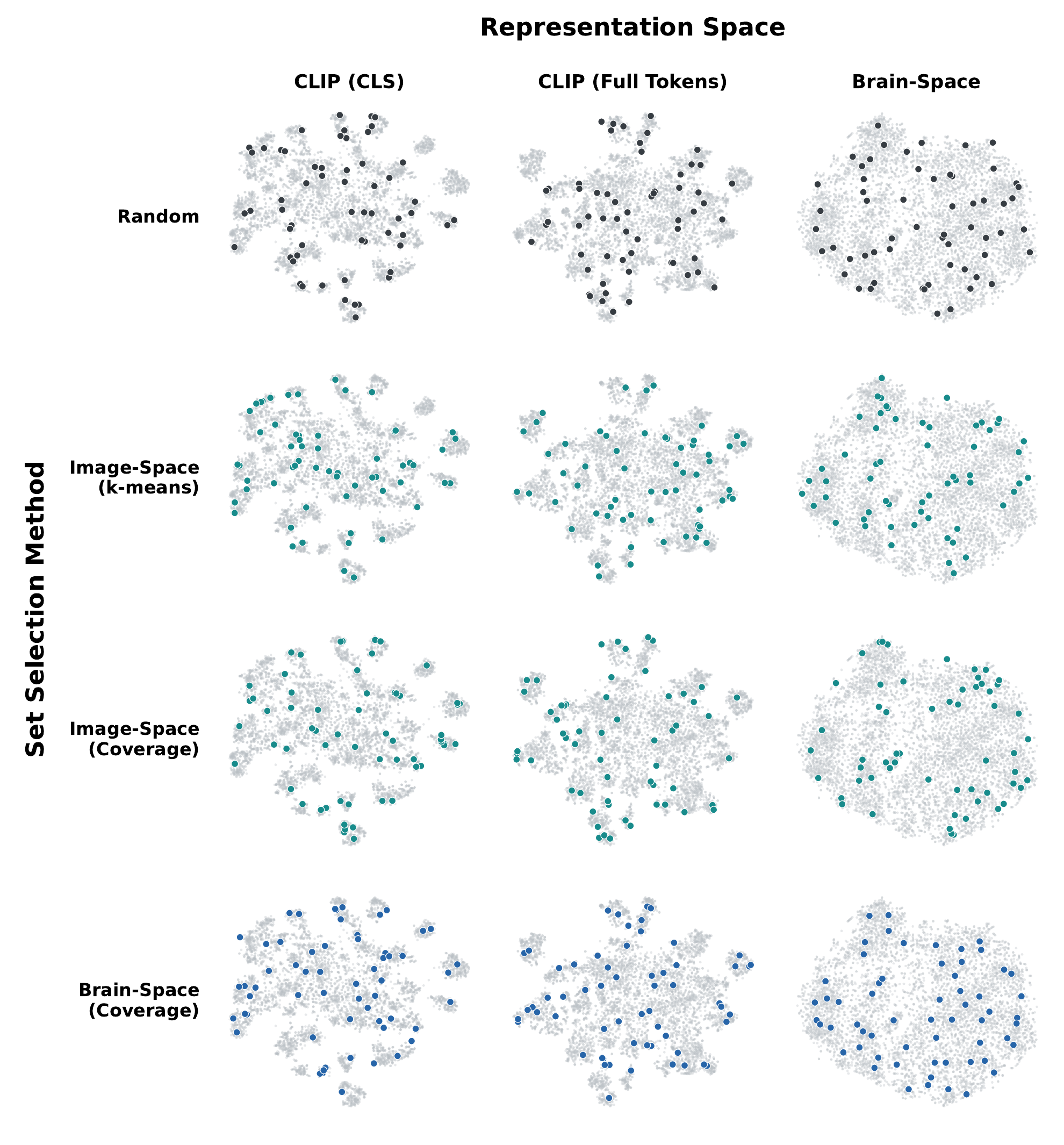}
    \caption{\textbf{Selection geometry at the larger budget of $N=60$.}
    The same candidate images and representation maps as in
    Figure~\ref{fig:selection_geometry_s01_p1_n020} are shown,
    now highlighting the sets selected at $N=60$.
    More neighborhoods contain selected images under all methods,
    although their locations remain representation-dependent.
    Gray points denote the candidate population and highlighted
    points denote selected images. Both Image-Space methods select
    in CLIP full-token space, while the CLS column is an additional
    view. Quantitative comparisons use the original representations,
    not the t-SNE coordinates.}
    \label{fig:appendix_selection_geometry_s01_p1_n060}
\end{figure*}

We visualize where the different methods select images from the same
candidate population. Figures~\ref{fig:selection_geometry_s01_p1_n020}
and~\ref{fig:appendix_selection_geometry_s01_p1_n060} show NSD
Subject~1, Pool~1, at $N=20$ and $N=60$, respectively.
Columns show t-SNE projections of CLIP CLS, CLIP full-token,
and predicted Brain-Space representations. Gray points denote
all candidate images, and highlighted points denote selected images.
Each column uses the same coordinates across methods and budgets.
Both Image-Space methods select using CLIP full-token features;
the CLS column provides an additional visual view.

\paragraph{Brain-Space selects different images from many of the same visual neighborhoods.}
In the CLIP projections, Image-Space $k$-means and Brain-Space
Coverage both select images across many distinct regions of the
candidate population. Their selections often occupy similar
neighborhoods, particularly along the right-hand side of the
CLIP maps. However, the two methods share no exact selected images
in the displayed subject and pool at either budget. The apparent
overlap therefore reflects different images from nearby visual
neighborhoods, not identical selections. Other locations contain
Brain-Space selections without a nearby $k$-means representative.
Thus, Brain-Space selection retains broad visual variety while
changing both which neighborhoods are represented and which images
represent them.

\paragraph{The neural map reveals what visual-space selection leaves out.}
The rightmost column makes the distinction clearer. At $N=20$,
several central and lower-left portions of the neural map contain
Brain-Space selections but no Image-Space selections. Meanwhile,
some images chosen by the Image-Space methods lie close together
in the neural projection, leaving other portions sparsely represented.
Brain-Space Coverage distributes its selections more broadly
through these locations. The important difference is therefore
not simply whether the images appear varied in CLIP space:
images representing different visual neighborhoods need not
provide the same breadth of neural-response patterns.
This interpretation is supported by the quantitative analysis,
where Brain-Space Coverage achieves higher coverage in both
predicted source responses and measured target responses
(Appendix~\ref{app:selection_geometry_quantitative}).

\paragraph{The selection objective also changes the visible pattern.}
Even within CLIP space, $k$-means and coverage produce noticeably
different selections. At $N=20$, Image-Space Coverage places several
images close together in the projections, particularly in the
bottom cluster, whereas $k$-means distributes its representatives
across more visibly separated locations. These projected groupings
do not imply worse CLIP coverage: Image-Space Coverage actually
achieves the highest coverage in the original CLIP representation.
This example illustrates why the maps are useful for seeing
differences between selected sets, but cannot replace the
high-dimensional quantitative comparisons.

\paragraph{Larger budgets make the differences less pronounced.}
At $N=60$, more parts of each map contain selected images under
every method, including Random sampling. Brain-Space still selects
a different set of representatives, but the contrast is less
pronounced than at $N=20$. This agrees with the quantitative
analysis, where its neural-coverage advantage over Random and
Image-Space $k$-means becomes smaller. Together, the analyses
suggest that Brain-Space selection is especially useful when
a small set must represent the candidate population: it preserves
many of the visual neighborhoods represented by Image-Space
selection while prioritizing a different, more representative
combination of neural-response patterns.

\clearpage
\section{Model-Aware Stimulus Selection}
\label{app:model_aware_selection}

\subsection{Gradient-Based Stimulus Selection (GLISTER-style)}
\label{app:gradient_selection}

We evaluate a model-aware alternative to representational coverage,
inspired by GLISTER-style gradient alignment. The pretrained encoder
remains frozen, and only newly initialized source voxel embeddings
are optimized. For each target subject, source subjects are drawn
from $\{1,2,5,7\}$, excluding the target. This gives three sources
for targets S1/S2/S5/S7 and four for S3/S4/S6/S8. Each source uses
one initialization, with seed 0.

Both candidate supervision and reference-loss supervision use
responses predicted by the target-excluded pretrained encoder.
The reference set is the entire corresponding candidate pool,
including already acquired images; it is not a separate held-out
validation set. No measured source or target responses enter
selection, and the target test images are excluded.

For source $s$, we compute the candidate squared-error gradient
$g_{x,s}$ and the reference-loss gradient $g_{\mathrm{ref},s}$ with
respect to its voxel embeddings. Candidate losses sum over source
voxels, while reference losses additionally average over all images
in the candidate pool. Scores are the arithmetic mean of raw signed
gradient inner products across the available sources:
\begin{equation}
\operatorname{score}(x)=
\frac{1}{|\mathcal{S}|}
\sum_{s\in\mathcal{S}} g_{x,s}^{\top}g_{\mathrm{ref},s}.
\end{equation}

At each acquisition round, we uniformly sample 1,024 remaining
candidates without replacement, score them, and select the five
highest-scoring images. The first batch is selected at initialization.
Before subsequent acquisitions, source embeddings are trained on
all previously acquired images and their teacher-predicted responses
for 20 epochs using Adam with AMSGrad, learning rate $10^{-3}$,
and batch size 32. Source fitting uses squared-error loss without
augmentation or dropout. Embeddings and optimizer states are retained
across rounds. Both reference gradients and candidate alignment
scores are recomputed at the updated embeddings. No additional source
fit is performed after the final acquisition.

We evaluate all eight NSD target subjects using three matched 80\%
candidate pools and nested budgets $N\in\{20,60,100\}$. Each selected
set receives a separate 100-epoch target adaptation using all selected
measured responses, optimizing only the target voxel embeddings.
Performance is median voxelwise Pearson correlation on the fixed,
subject-valid test set, averaged over pools and then equally over
subjects. Final fits use seed 0; identical initialization tensors
to historical baseline fits were not enforced across GPU types.

As shown in Table~\ref{tab:gradient_selection}, mean Pearson
correlations are 0.2908, 0.3554, and 0.3761 for gradient alignment,
compared with 0.2881, 0.3533, and 0.3716 for Brain-Space Coverage.
The observed differences are small (0.0020--0.0044), showing similar
average performance in this comparison.

\begin{table}[h]
\centering
\caption{Comparison with GLISTER-style gradient-based selection across all eight NSD subjects. Median voxelwise Pearson correlation, averaged across three matched candidate pools per subject and then equally across subjects.}
\label{tab:gradient_selection}
\begin{tabular}{lccc}
\toprule
Selection Method & $N=20$ & $N=60$ & $N=100$ \\
\midrule
Random Sampling & 0.2324 & 0.3270 & 0.3611 \\
Image-Space (CLIP k-means) & 0.2594 & 0.3347 & 0.3638 \\
Brain-Space Coverage (Ours) & 0.2881 & 0.3533 & 0.3716 \\
GLISTER-style Gradient Alignment & \textbf{0.2908} & \textbf{0.3554} & \textbf{0.3761} \\
\bottomrule
\end{tabular}
\end{table}

\clearpage
\subsection{Uncertainty-Based Stimulus Selection and Active Learning}
\label{app:uncertainty_selection}

We evaluate uncertainty-based stimulus selection, including online active learning. Uncertainty is estimated from an ensemble of ten independently initialized Universal Encoders, with all pretrained parameters frozen and only voxel embeddings trained, as in the standard transfer-learning procedure (Appendix~\ref{app:encoder_transfer}). For each candidate image $x$, we compute the variance of predicted responses across ensemble members for each voxel and average across voxels:
\begin{equation}
u(x) = \frac{1}{V}\sum_{v=1}^{V}
\frac{1}{10}\sum_{m=1}^{10}
\left[f_{m,v}(x)-\bar{f}_v(x)\right]^2,
\end{equation}
where $f_{m,v}(x)$ is the prediction of ensemble member $m$ for voxel $v$, and $\bar{f}_v(x)$ is the ensemble mean. Images with higher uncertainty are prioritized for selection.

We compare three approaches. \emph{Source Fixed Uncertainty} trains ten models per source subject on ten calibration images, selected using a fixed random permutation of the candidate pool. The same calibration images are used for all three sources. Uncertainty is computed once using teacher-predicted source responses, and the highest-scoring images are selected. Calibration images are neither required nor excluded from the final selection and do not consume the target scanning budget.
\emph{Source Iterative Uncertainty} begins with five randomly selected images and adds five images per round. At each round, ten models are trained for each of three source subjects using the selected images and responses predicted by the same target-excluding leave-one-out Universal Encoder, evaluated with each source's original voxel embeddings. Sources are S2, S5, and S7 for target S1, and S1, S5, and S7 for target S2. Each source's uncertainty scores are min--max normalized across the full candidate pool and averaged equally across sources. The five highest-scoring remaining images are then selected. The same source-score normalization is used for Source Fixed Uncertainty.
\emph{Target Iterative Uncertainty} follows the same acquisition schedule but trains its ensemble using measured responses to the images already acquired from the target subject. This provides an online active-learning baseline in which stimulus selection is updated using target-specific information.

For both iterative methods, models are refitted from the same ten cached independent initializations at each round, using all images selected so far. Training uses 100 epochs of Adam with AMSGrad, learning rate $10^{-3}$, batch size 32, and half-MSE loss, with dropout and weight decay disabled. The final epoch is used for uncertainty estimation. Trained embeddings and optimizer states are not retained between rounds. All 7,200 candidate images are scored at each round, with previously selected images excluded when choosing the next five. The initial five random images count toward the acquisition budget.
We follow the standard ablation protocol on NSD Subjects 1--2, using three matched candidate pools and budgets $N\in\{20,60,100\}$. Each selected set is evaluated through a separate, fresh 100-epoch target adaptation of the Universal Encoder, optimizing only target voxel embeddings. Performance is measured by median voxelwise Pearson correlation on the fixed test set, averaged across pools within each subject and then equally across subjects.

As shown in Table~\ref{tab:uncertainty_selection}, Brain-Space Coverage achieves the highest average performance at all budgets. Source Iterative Uncertainty outperforms both Source Fixed and Target Iterative Uncertainty, suggesting that aggregating uncertainty across multiple source subjects may provide a more stable selection signal, although the methods also differ in their supervision. Importantly, Brain-Space Coverage performs selection entirely before target scanning, whereas online active learning requires repeated model fitting and uncertainty estimation during acquisition.

\begin{table}[h]
\centering
\caption{Comparison with uncertainty-based stimulus selection on NSD Subjects 1--2. Median voxelwise Pearson correlation, averaged across three candidate pools and then equally across subjects. }
\label{tab:uncertainty_selection}
\begin{tabular}{lccc}
\toprule
Selection Method & $N=20$ & $N=60$ & $N=100$ \\
\midrule
Random Sampling & 0.2813 & 0.4085 & 0.4545 \\
Image-Space  & 0.3139 & 0.4284 & 0.4574 \\
Source Fixed Uncertainty & 0.2785 & 0.4106 & 0.4517 \\
Source Iterative Uncertainty & 0.3291 & 0.4302 & 0.4569 \\
Target Iterative Uncertainty & 0.3018 & 0.4146 & 0.4538 \\
\textbf{Brain-Space Coverage (Ours)} &
\textbf{0.3471} & \textbf{0.4368} & \textbf{0.4607} \\
\bottomrule
\end{tabular}
\end{table}

\clearpage

\section{Extended Discussion and Limitations}
\label{app:extended_discussion}

\paragraph{Reusing existing neural data for new participants.}
Large, densely sampled fMRI datasets such as NSD already provide rich
measurements from a small number of extensively scanned participants. Our
framework asks how these existing resources can be reused to reduce the
measurements required for additional individuals. A source-trained encoder
provides the neural-response representation used for stimulus selection,
and our cross-dataset results show that this source resource need not come
from the target dataset: an NSD-trained encoder also guides useful selection
for LAION-fMRI and GOD. We further find that constructing Brain-Space from
the predicted responses of a single source subject performs close to using
four sources (Appendix~\ref{app:ablation_sources}), suggesting that the
selection signal itself does not require pooling predictions from many
source subjects. This analysis keeps encoder pretraining fixed, and therefore
addresses the source information needed for selection rather than the data
required to train the initial encoder.

\paragraph{Retrospective evaluation and target-participant independence.}
Restricting candidate pools to images with existing fMRI measurements
allows different selection methods to be compared using real responses
under matched conditions. Although the measurements were collected
previously, the selection procedure does not access the target
participant's responses. The target is excluded from encoder
pretraining and from the source subjects defining Brain-Space;
only after selection are the chosen target image--fMRI pairs used
for adaptation. The evaluation therefore preserves the central
information constraint of selecting stimuli before scanning a new
participant. Importantly, selection does not require measured
source-subject responses to the candidate images, since these
responses are predicted by the source-trained encoder. The
cross-dataset experiments further test this procedure on new
participants and stimulus collections, including the different
acquisition setting of the 3T GOD dataset. These experiments
provide a controlled evaluation of the selection rule, while
remaining distinct from acquiring new scans after selection
(Appendix~\ref{app:experimental_protocols}).

\paragraph{Visual-feature controls and predicted neural responses.}
The DINOv2 comparisons are particularly relevant because the
Universal Encoder itself uses a DINOv2-based visual backbone.
Our visual-feature controls include both CLIP and DINOv2
representations, with comparisons across selection objectives
(Appendix~\ref{app:ablation_visual_objective}). They therefore
address whether the advantage of Brain-Space reflects only the
choice of a different generic visual representation. The results
support the usefulness of defining selection through predicted
neural responses, beyond simply replacing CLIP features with
DINOv2 features.

\paragraph{Different selection behavior on GOD.}
On GOD, CLIP full-token $k$-means does not consistently improve
over Random sampling, whereas Brain-Space selection improves
average encoding performance at every evaluated budget
(Appendix~\ref{app:additional_god_subjects}). GOD has a smaller,
category-structured candidate collection, and its test categories
are disjoint from those used for training
(Appendix~\ref{app:datasets}). One possible explanation is that
images representing clusters in the training pool's visual-feature
space are not necessarily the most informative examples for
predicting neural responses to unseen categories. The smaller
candidate pool may also influence the benefit of selection.

\clearpage
\section{Additional Technical Details}
\label{app:addinional_detials}

\subsection{Encoder and transfer-learning details}
\label{app:encoder_transfer}

\paragraph{Multi-subject encoder.}
We use the universal image-to-fMRI encoder of \citet{beliy2024wisdom}, which combines a DINOv2-based visual backbone with shared prediction parameters and learned voxel-specific embeddings. This architecture supports joint learning across participants while retaining participant-specific fMRI predictions. For each target participant in NSD, we use an encoder pretrained on the other seven participants. For transfer to LAION-fMRI and GOD, we initialize from an NSD-pretrained encoder.

\paragraph{Adaptation to a new participant.}
After stimulus selection, we initialize voxel embeddings for the new participant and optimize them using only the selected image--fMRI pairs. All pretrained model parameters remain frozen; only the new participant's voxel embeddings are learned. All selected pairs are used for adaptation.

\paragraph{Training configuration.}
We train for 100 epochs using Adam with AMSGrad, a learning rate of \(10^{-3}\), and a batch size of 32. We use 224-pixel image inputs, float32 computation, and the existing small-shift image augmentation. These adaptation settings are held fixed across selection methods in the main comparison.

\subsection{Implementation details for visual and brain representations}
\label{app:representations}

\paragraph{Visual-feature representations.}
We extract features using pretrained CLIP ViT-L/14
\citep{radford2021learning} and DINOv2 ViT-L/14-reg
\citep{oquab2023dinov2}, keeping both models frozen without
fine-tuning on fMRI data. For each model, we consider a global CLS
representation and a full patch-token representation.
For CLIP, we use tokens from the final visual-transformer block after
the model's final layer normalization and learned visual projection.
The resulting 768-dimensional CLS token is L2-normalized. For the
full-token representation, we exclude the CLS token, flatten the 256
projected 768-dimensional patch tokens into a 196,608-dimensional
vector, and L2-normalize the complete flattened vector.
For DINOv2, we use the final normalized CLS and patch-token outputs.
Register tokens are excluded. The 1,024-dimensional CLS token is
L2-normalized, while the 256 normalized 1,024-dimensional patch tokens
are flattened into a 262,144-dimensional vector and L2-normalized.

\paragraph{Predicted-fMRI representations.}
We predict each candidate image's fMRI responses for the source
participants using the multi-subject encoder of
\citet{beliy2024wisdom}. In the NSD experiments, the encoder is
pretrained on the seven non-target participants. The representation
uses predicted responses for source participants 1, 2, 5, and 7,
excluding the target participant when applicable. In the cross-dataset
experiments, NSD-trained encoders predict responses to candidate images
from LAION-fMRI and GOD.
For each source participant, predictions are standardized separately
for every voxel using the mean and standard deviation across the
candidate pool. For voxels with near-zero variance, we set the
standardization denominator to one. Raw NCSNR values are made finite
and nonnegative, normalized to have mean one within the included
source-voxel block, clipped to $[0.1,5]$, and normalized again to mean
one. Each standardized predicted-response coordinate is multiplied by
its resulting normalized NCSNR value.
The weighted response vectors are concatenated across source
participants to form one representation per image. Each participant
therefore contributes a separate feature block, and no correspondence
between participants' voxels is required. Coverage selection uses
cosine similarity clipped below at zero. All standardization statistics
are derived only from candidate-image predictions, and all reliability
weights come from source-participant data; no measured target-participant
fMRI is used during image selection.

\subsection{Stimulus-set selection details}
\label{app:selection_objectives}

We apply the selection objectives to the visual and brain
representations described in Appendix~\ref{app:representations}.
Let \(\mathbf{z}_i\) denote the L2-normalized representation of
candidate image \(x_i\), and let
\(K_{ij}=\mathbf{z}_i^\top\mathbf{z}_j\) be their cosine Gram matrix.
K-means, k-center, and effective-dimensionality selection retain
negative cosine similarities; only coverage clips similarities to
\([0,1]\).

\paragraph{Candidate pools.}
In the nine-pool NSD comparison, each candidate pool contains 80\%
of the available training images for the target subject. Specifically,
for \(T\) available images and pool seed \(p\in\{0,\ldots,8\}\),
we sample \(M=\lfloor0.8T\rfloor\) positions without replacement
using NumPy's \texttt{default\_rng(p).choice(T, M, replace=False)}.
The sampled positions are sorted to define the pool's image ordering.
Pools may overlap and are held fixed across selection methods and
representations. The fixed test images are excluded from pool
construction, and measured target-subject fMRI is unavailable during
stimulus selection.

\paragraph{Random selection.}
For each target subject and candidate pool, the Random baseline is a uniformly sampled ordering without replacement, shared across representation and objective comparisons; its prefixes define the different budgets and also initialize ED and \(k\)-center selection.

\paragraph{Facility-location coverage.}
The reference population and selectable population are both the
candidate pool \(\mathcal{C}\). We define
\(s_{ij}=\operatorname{clip}(K_{ij},0,1)\) and maximize
\[
F(S)=\sum_{x_i\in\mathcal{C}}\max_{x_j\in S}s_{ij},
\qquad |S|=N.
\]
Selection starts from the empty set with zero coverage. At each step,
we compute the marginal gain
\(F(S\cup\{x\})-F(S)\) for every remaining candidate \(x\), evaluating
each gain over all reference images. There is no candidate or
reference subsampling. Before selecting the maximum, we add a fixed
candidate-specific jitter drawn uniformly from \([0,10^{-9})\)
using seed 0, making the selection deterministic in the presence
of tied or nearly tied gains.

\paragraph{Effective-dimensionality selection.}
For a selected set \(S\), we extract its cosine Gram matrix \(K_S\)
and center it within the selected set:
\[
K_c=H K_S H,
\qquad
H=I-\frac{1}{|S|}\mathbf{1}\mathbf{1}^{\top}.
\]
Effective dimensionality is measured by the participation ratio,
\[
D_{\mathrm{eff}}(S)
=
\frac{\operatorname{tr}(K_c)^2}{\lVert K_c\rVert_F^2}
=
\frac{\left(\sum_j\lambda_j\right)^2}
{\sum_j\lambda_j^2},
\]
where \(\lambda_j\) are the eigenvalues of \(K_c\). A covariance
normalization factor is unnecessary because it cancels in the ratio.
Selection begins with the first two distinct images from the matched
Random ordering. At each subsequent step, we add the remaining
candidate that maximizes the effective dimensionality of the enlarged
set. Every remaining candidate is evaluated using algebraically
vectorized updates of the centered-Gram trace and Frobenius norm,
without candidate subsampling or approximate search. Scores are
considered numerically tied using relative tolerance \(10^{-12}\)
and absolute tolerance \(10^{-14}\). Ties are resolved using a deterministic candidate priority, with a seed derived from the target subject, candidate pool, and representation.

\paragraph{K-means selection.}
For a budget of \(N\) images, we partition the candidate pool into
\(N\) clusters using deterministic initialization.
Clustering is performed using squared Euclidean distance between
L2-normalized representations, which is equivalent to cosine geometry.
After convergence, we select the candidate image nearest to each
cluster centroid, yielding one representative image per cluster.
We use a deterministic initialization for reproducibility and run Lloyd
updates for at most 100 iterations. Empty clusters are reassigned
deterministically using points from non-singleton clusters. K-means is
fit independently for each budget \(N\), so the selected sets are not
nested across budgets.

\paragraph{K-center selection.}
We use deterministic farthest-first traversal, initialized with the
first image from the matched Random ordering. At each subsequent
step, we select the candidate whose minimum squared Euclidean
distance to the selected set is largest. For unit-normalized
representations,
\[
d^2(x_i,x_j)=2-2K_{ij}.
\]
Cosine similarities are not clipped at zero. Only the resulting
squared distances are lower-bounded at zero to correct numerical
rounding errors. Distance ties are identified using relative
tolerance \(10^{-7}\) and absolute tolerance \(10^{-8}\), and
resolved using a fixed seeded candidate priority. The seed is
derived from the target subject, candidate pool, representation,
and selection objective.

\paragraph{Selection across budgets.}
Random, coverage, effective-dimensionality, and k-center sets are
nested across budgets: each smaller set is the corresponding prefix
of a single ordering. For the three greedy methods, this ordering
is constructed through the largest evaluated budget. K-means is
instead fitted independently for each \(N\), with budget-specific
initialization, so its selected sets are not nested.

\subsection{Datasets and response preparation}
\label{app:datasets}

Table~\ref{tab:dataset_splits} summarizes the retained training and
evaluation images. Training counts refer to the available images
before constructing the 80\% candidate pools. Throughout the paper,
``full-brain'' evaluation refers to the complete retained
visual-cortex output for each dataset, rather than every anatomical
brain voxel.

\begin{table}[h]
\centering
\small
\setlength{\tabcolsep}{6pt}
\caption{Dataset splits used in our experiments. Training counts
precede candidate-pool construction. Test/ID denotes the fixed
test set for NSD and GOD and the in-distribution test set for
LAION-fMRI. Counts refer to retained images after dataset-specific
validity and repetition requirements.}
\label{tab:dataset_splits}
\begin{tabular}{llrrr}
\toprule
Dataset & Subjects & Training & Test/ID & OOD \\
\midrule
NSD & S1, S2, S5, S7 & 9,000 & 1,000 & -- \\
    & S3, S6         & 8,481 & 930   & -- \\
    & S4, S8         & 8,302 & 907   & -- \\
\addlinespace
LAION-fMRI & sub-01 & 4,662 & 1,166 & 371 \\
           & sub-03 & 4,662 & 1,167 & 370 \\
           & sub-05 & 4,661 & 1,167 & 371 \\
           & sub-06 & 4,663 & 1,166 & 371 \\
           & sub-07 & 4,662 & 1,165 & 371 \\
\addlinespace
GOD & S1--S5 & 1,200 & 50 & -- \\
\bottomrule
\end{tabular}
\end{table}

\paragraph{NSD.}
We use the prepared NSD responses from the Universal Encoder data
pipeline \citep{beliy2024wisdom}. The preparation reads
\texttt{betas\_fithrf\_GLMdenoise\_RR} responses in fsaverage space
and applies the Algonauts all-vertices visual-cortex mask in each
hemisphere. Responses are standardized voxelwise within acquisition
sessions and then averaged across available presentations of each
image. Subjects S1, S2, S5, and S7 have three presentations per
training and valid test image; S3, S4, S6, and S8 have one, two,
or three. The packaged outputs contain 39,548 retained vertices
for S1--S5 and S7, 39,198 for S6, and 39,511 for S8.
We apply no additional target-voxel reliability threshold.

\paragraph{LAION-fMRI.}
We use the GLMsingle-tedana response estimates for subjects
sub-01, sub-03, sub-05, sub-06, and sub-07. Responses are
z-scored voxelwise within acquisition sessions, averaged by image,
and projected to fsaverage7. Our fixed-four condition averages
exactly four presentations per image for training and both
evaluation splits; images with fewer than four presentations
are excluded. Invalid or constant session voxels are set to zero,
and nonfinite projected vertices are excluded. The bilateral
visual-ROI-union masks retain 41,575, 37,744, 36,798, 35,842,
and 41,892 vertices for these subjects, respectively.
Candidate images come from the official training split.
We evaluate the same fitted model on the official
\texttt{random\_0} ID test and the official \texttt{ood} test.
The latter tests a stimulus-category shift: its 371 stimuli
include illusions, Gabor patches, abstract shapes, unusual
arrangements, and isolated cutouts, whereas training uses regular
images. The repetition requirement leaves 370 or 371 OOD images
per subject, as shown in Table~\ref{tab:dataset_splits}.

\paragraph{GOD.}
We use all five subjects and the provided visual-cortex masks.
The training set contains 1,200 images from 150 categories, with
eight images per category and one presentation per image.
The test set contains 50 images from 50 categories disjoint from
the training categories, each presented 35 times
\citep{Horikawa2017GenericDecoding}. We use the existing preprocessed
response arrays without further response normalization, and verify
the stored test averages against the 35 individual presentations.
The visual-cortex masks contain 4,466, 4,404, 4,643, 4,133,
and 4,370 voxels for S1--S5, respectively.

\subsection{Candidate pools and matched comparisons}
\label{app:experimental_protocols}

For the primary experiments, we construct multiple candidate pools to assess
sensitivity to the available image population. NSD and LAION-fMRI candidate
pools contain 80\% of the available training images, sampled without
replacement. GOD uses category-stratified candidate pools of 960 images.
Within each experiment, the same candidate pools are used across selection
methods, so comparisons are matched with respect to the available images.
GOD uses the same candidate pools and selected image sets for all five
subjects because they share the same training stimuli.
The main NSD, LAION-fMRI, and GOD comparisons use nine candidate pools.
Some development and supporting analyses use three matched pools, as specified
in their corresponding appendix sections and table captions. All reported
adaptation runs use the same fixed training seed within each matched
comparison.

\subsection{Evaluation metrics and statistical analysis}
\label{app:evaluation_statistics}

\paragraph{Prediction metrics.}
For each fitted encoder, Pearson correlation is computed between
predicted and measured responses across evaluation images,
separately for each retained target voxel. The reported fit-level
score is the unweighted median of these voxelwise correlations.
Zero-variance cases use a stabilized denominator and contribute
zero correlation. Reported per-voxel arrays are required to be finite.
For the supplementary NSD MSE analysis, we average squared
prediction errors over all fixed-test image--voxel pairs in the
units of the preprocessed, voxelwise-standardized responses.

\paragraph{Aggregation and worst-observed performance.}
For each method and image-set size, we first average the fit-level
scores across candidate pools within each subject, then average
subjects with equal weight.
Subject-specific standard deviations summarize variation across
candidate pools.
For worst-observed performance, we take the minimum pool score
separately within each subject and then average these minima across
subjects. This statistic describes the least favorable outcomes
among the evaluated pools; it is neither a population lower bound
nor a guarantee for an unseen pool.

\paragraph{Paired inference.}
For each NSD comparison, we subtract the baseline score from the
method score after averaging pools within each subject.
The mean of these eight paired differences is the reported effect
size. Positive differences favor the method for Pearson correlation;
negative differences favor it for MSE.
We compute two-sided paired sign-flip tests using the absolute
studentized mean difference as the test statistic, enumerating
all \(2^8\) subject-level sign assignments. Confidence intervals
are 95\% percentile intervals obtained from 100,000 bootstrap
resamples of subjects with replacement. Method pairing is retained
within each resampled subject. Candidate pools and voxels are not
treated as independent replicates.

\paragraph{Multiple-comparison correction.}
We apply exact Westfall--Young step-down max-\(T\) correction
within each declared experiment family. The primary NSD Pearson
family contains the three pairwise comparisons among Random,
Image-Space, and Brain-Space at five image-set sizes, for 15
endpoints, using the nine-pool subject summaries. The supplementary
MSE analysis uses a separate 15-endpoint family based on its
three-pool summaries.
Each alternative-encoder experiment retains its original
30-endpoint family: six pairwise comparisons among Random,
Image-Space, Universal-Encoder Brain-Space selection, and
Transformer Brain-Space selection at five image-set sizes.
The full family is retained even when a displayed table presents
only a subset of these comparisons. Bootstrap intervals summarize
individual effect estimates; multiplicity adjustment is applied
to the reported \(p\)-values.

\paragraph{Figure error bars.}
The main cross-dataset figure uses the same nine-pool subject
means as the corresponding tables. At each image-set size,
we compute Cousineau--Morey within-subject standard errors,
with the Morey correction for three repeated methods.
Error bars show \(\pm2\) such standard errors.
These bars describe within-subject variation across methods;
they are not pairwise confidence intervals or significance tests.

\clearpage
\section{Additional Results}
\label{app:additional_results}

\subsection{Robustness across evaluation metrics}
\label{app:additional_mse}

Our primary evaluation uses median voxelwise Pearson correlation. To test
whether the observed improvement depends on this correlation-based measure,
we additionally evaluate prediction accuracy using mean squared error (MSE).
As shown in Table~\ref{tab:appendix_nsd_mse}, Brain-Space selection also
reduces prediction error relative to Random and Image-Space selection across
the evaluated budgets. At \(N=20\), MSE decreases from \(0.4595\) with
Random sampling to \(0.4434\) with Brain-Space selection.

Participant-level statistical tests are reported in
Table~\ref{tab:appendix_nsd_primary_statistics_mse}. Brain-Space selection
significantly reduces MSE relative to Random across all evaluated budgets,
while its advantage over Image-Space is strongest at the smaller budgets.
Together with the Pearson-correlation results, this shows that the benefit
of Brain-Space selection is not specific to the primary evaluation metric.

\begin{table*}[h]
\centering
\small
\setlength{\tabcolsep}{6pt}
\renewcommand{\arraystretch}{1.08}
\caption{\textbf{NSD performance using mean squared error.}
Mean squared error on the fixed NSD test set for all eight participants
(lower is better). Values are computed in the preprocessed voxelwise
standardized response space, first averaged across three matched candidate
pools within each participant and then across participants equally.
Image-Space uses CLIP full-token \(k\)-means and Brain-Space uses
linear-NCSNR-weighted coverage.}
\label{tab:appendix_nsd_mse}
\vspace{-0.15cm}
\begin{tabular*}{\textwidth}{@{\extracolsep{\fill}}lccccc@{}}
\toprule
\textbf{Method} & \textbf{$N=20$} & \textbf{$N=40$} & \textbf{$N=60$} & \textbf{$N=80$} & \textbf{$N=100$} \\
\midrule
Random & .4595 & .4405 & .4292 & .4279 & .4204 \\
Image-Space & .4518 & .4357 & .4272 & .4266 & .4196 \\
Brain-Space & \textbf{.4434} & \textbf{.4290} & \textbf{.4218} & \textbf{.4231} & \textbf{.4168} \\
\bottomrule
\end{tabular*}
\end{table*}

\begin{table*}[h]
\centering
\small
\setlength{\tabcolsep}{6pt}
\renewcommand{\arraystretch}{1.08}
\caption{\textbf{Participant-level statistical analysis of NSD MSE.}
At each image-set size, the three matched candidate pools are first averaged
within each of the eight participants. \(\Delta\mathrm{MSE}\) denotes the paired
method-minus-baseline difference; negative values favor the method. We report
participant-bootstrap 95\% confidence intervals, the number of participants
with a negative difference (Wins), exact two-sided paired sign-flip
\(p_{\mathrm{raw}}\) values, and Westfall--Young step-down max-\(T\)
family-wise corrected \(p_{\mathrm{maxT}}\) values across the 15 MSE
comparisons.}
\label{tab:appendix_nsd_primary_statistics_mse}
\vspace{-0.15cm}
\begin{tabular*}{\textwidth}{@{\extracolsep{\fill}}clcccc@{}}
\toprule
\textbf{$N$} & \textbf{Paired comparison} & \textbf{$\Delta\mathrm{MSE}$ [95\% CI]} & \textbf{Wins} & \textbf{$p_{\mathrm{raw}}$} & \textbf{$p_{\mathrm{maxT}}$} \\
\midrule
\multirow{3}{*}{20} & Brain-Space $-$ Random & -.0161 [-.0202, -.0116] & 8/8 & 0.008 & 0.008 \\
 & Brain-Space $-$ Image-Space & -.0085 [-.0108, -.0058] & 8/8 & 0.008 & 0.008 \\
 & Image-Space $-$ Random & -.0077 [-.0098, -.0054] & 8/8 & 0.008 & 0.008 \\
\addlinespace[2pt]
\multirow{3}{*}{40} & Brain-Space $-$ Random & -.0115 [-.0147, -.0085] & 8/8 & 0.008 & 0.008 \\
 & Brain-Space $-$ Image-Space & -.0067 [-.0091, -.0045] & 8/8 & 0.008 & 0.008 \\
 & Image-Space $-$ Random & -.0048 [-.0082, -.0012] & 5/8 & 0.062 & 0.172 \\
\addlinespace[2pt]
\multirow{3}{*}{60} & Brain-Space $-$ Random & -.0073 [-.0100, -.0051] & 8/8 & 0.008 & 0.008 \\
 & Brain-Space $-$ Image-Space & -.0054 [-.0068, -.0037] & 8/8 & 0.008 & 0.008 \\
 & Image-Space $-$ Random & -.0019 [-.0045, .0006] & 6/8 & 0.219 & 0.523 \\
\addlinespace[2pt]
\multirow{3}{*}{80} & Brain-Space $-$ Random & -.0048 [-.0069, -.0028] & 8/8 & 0.008 & 0.023 \\
 & Brain-Space $-$ Image-Space & -.0036 [-.0059, -.0015] & 7/8 & 0.016 & 0.086 \\
 & Image-Space $-$ Random & -.0012 [-.0044, .0014] & 5/8 & 0.570 & 0.766 \\
\addlinespace[2pt]
\multirow{3}{*}{100} & Brain-Space $-$ Random & -.0036 [-.0049, -.0024] & 8/8 & 0.008 & 0.008 \\
 & Brain-Space $-$ Image-Space & -.0028 [-.0051, -.0003] & 7/8 & 0.070 & 0.227 \\
 & Image-Space $-$ Random & -.0008 [-.0029, .0018] & 6/8 & 0.562 & 0.766 \\
\bottomrule
\end{tabular*}
\end{table*}

\newpage
\subsection{Participant-level consistency on NSD}
\label{app:additional_nsd_subjects}

The improvements in the aggregate NSD results are also consistent across
individual participants. Tables~\ref{tab:appendix_nsd_subject_average}
and~\ref{tab:appendix_nsd_subject_worst} report average and worst-observed
performance across the nine candidate pools for each participant.
Brain-Space selection improves over Random sampling for every participant
at every evaluated budget, with the largest gains in the smallest-data
regime. Participant-level statistical tests for the primary comparisons
are reported in Table~\ref{tab:appendix_nsd_primary_statistics_pearson}.

\begin{table*}[h]
\centering
\small
\setlength{\tabcolsep}{5pt}
\renewcommand{\arraystretch}{1.04}
\caption{\textbf{Participant-level NSD performance across candidate pools.}
Median voxelwise Pearson correlation on the fixed NSD test set for Random,
Image-Space, and Brain-Space selection (higher is better). Each cell reports
the mean \(\pm\) sample standard deviation across nine matched candidate
pools for that participant. The standard deviation reflects sensitivity to
candidate-pool composition rather than biological variability. Bold indicates
the highest mean for each participant and image-set size.}
\label{tab:appendix_nsd_subject_average}
\vspace{-0.15cm}
\begin{tabular*}{\textwidth}{@{\extracolsep{\fill}}llccccc@{}}
\toprule
\textbf{Participant} & \textbf{Method} & \textbf{$N=20$} & \textbf{$N=40$} & \textbf{$N=60$} & \textbf{$N=80$} & \textbf{$N=100$} \\
\midrule
\multirow{3}{*}{S1} & Random & .280 $\pm$ .017 & .358 $\pm$ .014 & .407 $\pm$ .013 & .437 $\pm$ .008 & .451 $\pm$ .007 \\
 & Image-Space & .303 $\pm$ .013 & .378 $\pm$ .008 & .410 $\pm$ .010 & .436 $\pm$ .009 & .449 $\pm$ .005 \\
 & Brain-Space & \textbf{.335 $\pm$ .013} & \textbf{.399 $\pm$ .008} & \textbf{.430 $\pm$ .005} & \textbf{.444 $\pm$ .007} & \textbf{.456 $\pm$ .005} \\
\addlinespace[2pt]
\multirow{3}{*}{S2} & Random & .301 $\pm$ .024 & .378 $\pm$ .014 & .425 $\pm$ .014 & .447 $\pm$ .007 & .461 $\pm$ .006 \\
 & Image-Space & .320 $\pm$ .010 & .395 $\pm$ .012 & .434 $\pm$ .011 & .447 $\pm$ .010 & .465 $\pm$ .005 \\
 & Brain-Space & \textbf{.358 $\pm$ .012} & \textbf{.417 $\pm$ .007} & \textbf{.444 $\pm$ .009} & \textbf{.457 $\pm$ .004} & \textbf{.469 $\pm$ .002} \\
\addlinespace[2pt]
\multirow{3}{*}{S3} & Random & .209 $\pm$ .033 & .264 $\pm$ .025 & .299 $\pm$ .017 & .312 $\pm$ .011 & .331 $\pm$ .009 \\
 & Image-Space & .247 $\pm$ .009 & .292 $\pm$ .014 & .308 $\pm$ .011 & .323 $\pm$ .009 & .339 $\pm$ .009 \\
 & Brain-Space & \textbf{.280 $\pm$ .010} & \textbf{.321 $\pm$ .006} & \textbf{.335 $\pm$ .004} & \textbf{.341 $\pm$ .004} & \textbf{.350 $\pm$ .003} \\
\addlinespace[2pt]
\multirow{3}{*}{S4} & Random & .208 $\pm$ .012 & .269 $\pm$ .009 & .298 $\pm$ .007 & .311 $\pm$ .007 & .324 $\pm$ .008 \\
 & Image-Space & .238 $\pm$ .016 & .265 $\pm$ .015 & .300 $\pm$ .006 & .310 $\pm$ .007 & .325 $\pm$ .008 \\
 & Brain-Space & \textbf{.266 $\pm$ .010} & \textbf{.309 $\pm$ .009} & \textbf{.326 $\pm$ .008} & \textbf{.330 $\pm$ .006} & \textbf{.342 $\pm$ .005} \\
\addlinespace[2pt]
\multirow{3}{*}{S5} & Random & .338 $\pm$ .021 & .415 $\pm$ .014 & .449 $\pm$ .011 & .463 $\pm$ .008 & .480 $\pm$ .006 \\
 & Image-Space & .375 $\pm$ .014 & .425 $\pm$ .007 & .456 $\pm$ .010 & .466 $\pm$ .011 & .482 $\pm$ .006 \\
 & Brain-Space & \textbf{.401 $\pm$ .007} & \textbf{.453 $\pm$ .005} & \textbf{.472 $\pm$ .005} & \textbf{.480 $\pm$ .003} & \textbf{.493 $\pm$ .003} \\
\addlinespace[2pt]
\multirow{3}{*}{S6} & Random & .195 $\pm$ .024 & .249 $\pm$ .012 & .276 $\pm$ .009 & .292 $\pm$ .009 & .304 $\pm$ .011 \\
 & Image-Space & .209 $\pm$ .014 & .261 $\pm$ .011 & .283 $\pm$ .009 & .303 $\pm$ .008 & .314 $\pm$ .009 \\
 & Brain-Space & \textbf{.246 $\pm$ .009} & \textbf{.281 $\pm$ .009} & \textbf{.300 $\pm$ .007} & \textbf{.307 $\pm$ .004} & \textbf{.317 $\pm$ .006} \\
\addlinespace[2pt]
\multirow{3}{*}{S7} & Random & .182 $\pm$ .021 & .239 $\pm$ .029 & .270 $\pm$ .025 & .288 $\pm$ .017 & .309 $\pm$ .014 \\
 & Image-Space & .216 $\pm$ .020 & .264 $\pm$ .021 & .284 $\pm$ .012 & .306 $\pm$ .015 & .320 $\pm$ .011 \\
 & Brain-Space & \textbf{.257 $\pm$ .008} & \textbf{.295 $\pm$ .011} & \textbf{.317 $\pm$ .014} & \textbf{.325 $\pm$ .009} & \textbf{.337 $\pm$ .008} \\
\addlinespace[2pt]
\multirow{3}{*}{S8} & Random & .130 $\pm$ .020 & .168 $\pm$ .013 & .185 $\pm$ .010 & .194 $\pm$ .009 & .205 $\pm$ .008 \\
 & Image-Space & .143 $\pm$ .014 & .169 $\pm$ .010 & .186 $\pm$ .012 & .196 $\pm$ .010 & .207 $\pm$ .006 \\
 & Brain-Space & \textbf{.160 $\pm$ .012} & \textbf{.190 $\pm$ .007} & \textbf{.202 $\pm$ .009} & \textbf{.204 $\pm$ .008} & \textbf{.215 $\pm$ .008} \\
\bottomrule
\end{tabular*}
\end{table*}

\begin{table*}[h]
\centering
\small
\setlength{\tabcolsep}{6pt}
\renewcommand{\arraystretch}{1.04}
\caption{\textbf{Participant-level NSD worst-observed performance.}
Median voxelwise Pearson correlation on the fixed NSD test set for Random,
Image-Space, and Brain-Space selection (higher is better). Each cell reports
the minimum performance observed across the nine matched candidate pools for
that participant. This is a descriptive robustness measure over the evaluated
pools, not a population lower bound. Bold indicates the highest
worst-observed value for each participant and image-set size.}
\label{tab:appendix_nsd_subject_worst}
\vspace{-0.15cm}
\begin{tabular*}{\textwidth}{@{\extracolsep{\fill}}llccccc@{}}
\toprule
\textbf{Participant} & \textbf{Method} & \textbf{$N=20$} & \textbf{$N=40$} & \textbf{$N=60$} & \textbf{$N=80$} & \textbf{$N=100$} \\
\midrule
\multirow{3}{*}{S1} & Random & .250 & .334 & .388 & .427 & .441 \\
 & Image-Space & .288 & .365 & .396 & .423 & .436 \\
 & Brain-Space & \textbf{.311} & \textbf{.388} & \textbf{.422} & \textbf{.436} & \textbf{.451} \\
\addlinespace[2pt]
\multirow{3}{*}{S2} & Random & .261 & .354 & .400 & .437 & .454 \\
 & Image-Space & .302 & .367 & .418 & .428 & .456 \\
 & Brain-Space & \textbf{.339} & \textbf{.406} & \textbf{.425} & \textbf{.450} & \textbf{.464} \\
\addlinespace[2pt]
\multirow{3}{*}{S3} & Random & .162 & .214 & .277 & .295 & .315 \\
 & Image-Space & .230 & .268 & .293 & .306 & .325 \\
 & Brain-Space & \textbf{.269} & \textbf{.310} & \textbf{.328} & \textbf{.335} & \textbf{.347} \\
\addlinespace[2pt]
\multirow{3}{*}{S4} & Random & .185 & .255 & .289 & .301 & .310 \\
 & Image-Space & .221 & .246 & .289 & .301 & .317 \\
 & Brain-Space & \textbf{.253} & \textbf{.296} & \textbf{.315} & \textbf{.322} & \textbf{.335} \\
\addlinespace[2pt]
\multirow{3}{*}{S5} & Random & .303 & .396 & .432 & .454 & .472 \\
 & Image-Space & .359 & .414 & .434 & .438 & .473 \\
 & Brain-Space & \textbf{.392} & \textbf{.447} & \textbf{.461} & \textbf{.474} & \textbf{.488} \\
\addlinespace[2pt]
\multirow{3}{*}{S6} & Random & .156 & .226 & .266 & .273 & .285 \\
 & Image-Space & .185 & .242 & .271 & .295 & .299 \\
 & Brain-Space & \textbf{.230} & \textbf{.269} & \textbf{.291} & \textbf{.302} & \textbf{.306} \\
\addlinespace[2pt]
\multirow{3}{*}{S7} & Random & .143 & .167 & .217 & .250 & .282 \\
 & Image-Space & .182 & .220 & .256 & .278 & .302 \\
 & Brain-Space & \textbf{.250} & \textbf{.273} & \textbf{.288} & \textbf{.314} & \textbf{.324} \\
\addlinespace[2pt]
\multirow{3}{*}{S8} & Random & .086 & .140 & .166 & .178 & .193 \\
 & Image-Space & .117 & .154 & .168 & .176 & .198 \\
 & Brain-Space & \textbf{.140} & \textbf{.179} & \textbf{.189} & \textbf{.189} & \textbf{.203} \\
\bottomrule
\end{tabular*}
\end{table*}

\begin{table*}[h]
\centering
\small
\setlength{\tabcolsep}{6pt}
\renewcommand{\arraystretch}{1.08}
\caption{\textbf{Participant-level statistical tests for the primary NSD
comparisons.}
At each image-set size, the nine matched candidate pools are first averaged
within each of the eight participants. \(\Delta r\) denotes the paired
method-minus-baseline difference in median voxelwise Pearson correlation;
positive values favor the method. We report participant-bootstrap 95\%
confidence intervals, the number of participants with a positive difference
(Wins), exact two-sided paired sign-flip \(p_{\mathrm{raw}}\) values, and
Westfall--Young step-down max-\(T\) family-wise corrected
\(p_{\mathrm{maxT}}\) values across the 15 Pearson comparisons.}
\label{tab:appendix_nsd_primary_statistics_pearson}
\vspace{-0.15cm}
\begin{tabular*}{\textwidth}{@{\extracolsep{\fill}}clcccc@{}}
\toprule
\textbf{$N$} & \textbf{Paired comparison} & \textbf{$\Delta r$ [95\% CI]} & \textbf{Wins} & \textbf{$p_{\mathrm{raw}}$} & \textbf{$p_{\mathrm{maxT}}$} \\
\midrule
\multirow{3}{*}{20} & Brain Coverage $-$ Random & .0578 [.0480, .0661] & 8/8 & 0.008 & 0.008  \\
 & Brain Coverage $-$ CLIP Full k-means & .0318 [.0263, .0365] & 8/8 & 0.008 & 0.008  \\
 & CLIP Full k-means $-$ Random & .0260 [.0194, .0325] & 8/8 & 0.008 & 0.008  \\
\addlinespace[2pt]
\multirow{3}{*}{40} & Brain Coverage $-$ Random & .0406 [.0331, .0482] & 8/8 & 0.008 & 0.008  \\
 & Brain Coverage $-$ CLIP Full k-means & .0270 [.0223, .0326] & 8/8 & 0.008 & 0.008  \\
 & CLIP Full k-means $-$ Random & .0136 [.0062, .0207] & 7/8 & 0.023 & 0.031  \\
\addlinespace[2pt]
\multirow{3}{*}{60} & Brain Coverage $-$ Random & .0273 [.0215, .0343] & 8/8 & 0.008 & 0.008  \\
 & Brain Coverage $-$ CLIP Full k-means & .0207 [.0160, .0256] & 8/8 & 0.008 & 0.008  \\
 & CLIP Full k-means $-$ Random & .0066 [.0036, .0097] & 8/8 & 0.008 & 0.016  \\
\addlinespace[2pt]
\multirow{3}{*}{80} & Brain Coverage $-$ Random & .0182 [.0119, .0255] & 8/8 & 0.008 & 0.008  \\
 & Brain Coverage $-$ CLIP Full k-means & .0128 [.0089, .0168] & 8/8 & 0.008 & 0.008  \\
 & CLIP Full k-means $-$ Random & .0054 [.0010, .0103] & 5/8 & 0.070 & 0.070  \\
\addlinespace[2pt]
\multirow{3}{*}{100} & Brain Coverage $-$ Random & .0144 [.0100, .0193] & 8/8 & 0.008 & 0.008  \\
 & Brain Coverage $-$ CLIP Full k-means & .0098 [.0064, .0133] & 8/8 & 0.008 & 0.008  \\
 & CLIP Full k-means $-$ Random & .0046 [.0018, .0076] & 7/8 & 0.023 & 0.031  \\
\bottomrule
\end{tabular*}
\end{table*}

\clearpage
\subsection{Performance across visual ROIs at larger image-set sizes}
\label{app:additional_roi_results}

\begin{figure*}[h]
    \centering
    \includegraphics[width=\textwidth]
    {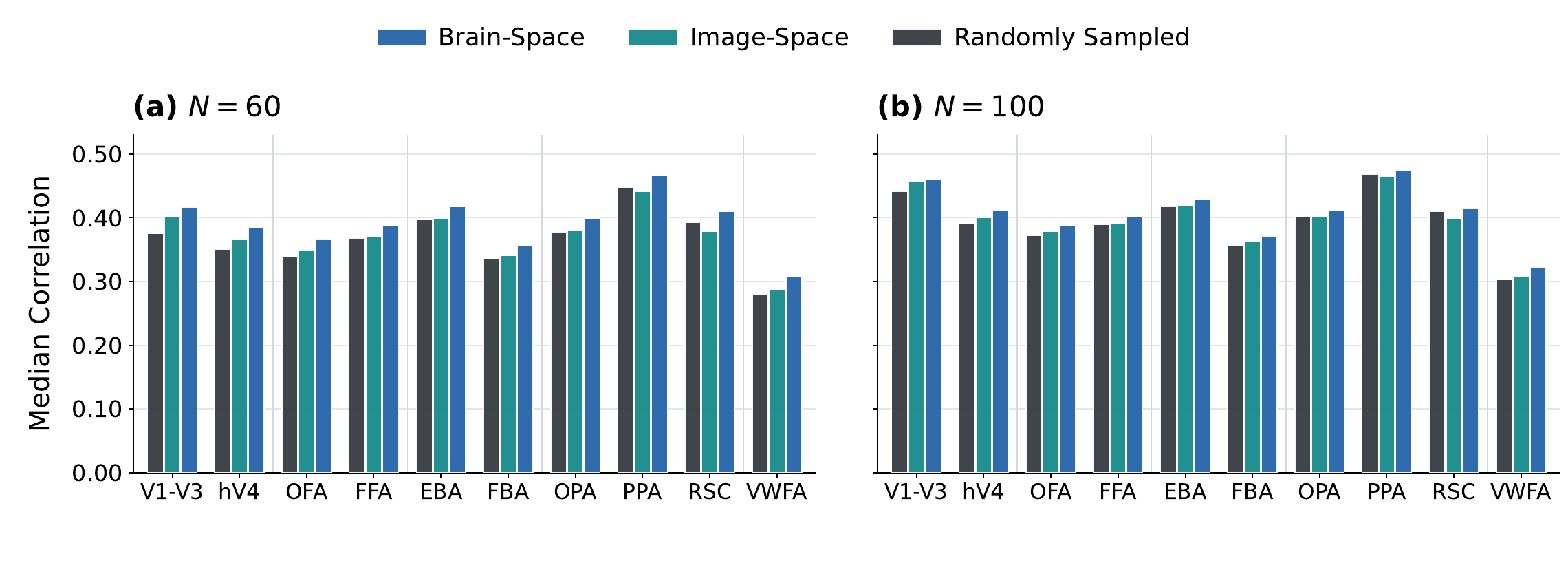}
    \vspace{-0.4cm}
    \caption{
    \textbf{Performance across visual ROIs at larger image-set sizes.}
    Median voxelwise Pearson correlation on the NSD test set for
    Random sampling, Image-Space selection, and Brain-Space selection
    at (a) $N=60$ and (b) $N=100$.
    For each method, the same full-brain-selected image sets are
    evaluated separately within each visual ROI.
    V1--V3 combines the ventral and dorsal subdivisions of V1, V2,
    and V3. Participants are weighted equally.
    }
    \label{fig:appendix_nsd_roi_breakdown_n060_n100}
\end{figure*}

Figure~\ref{fig:appendix_nsd_roi_breakdown_n060_n100} extends the
main-text ROI analysis to image-set sizes of $N=60$ and $N=100$.
We compare Random sampling, Image-Space selection, and Brain-Space
selection within individual visual ROIs. For each method, the same
full-brain-selected image sets are evaluated across all ROIs. This analysis examines how encoding performance
is distributed across visual regions as the image budget increases.

\clearpage
\subsection{ROI-Specific Stimulus Selection}
\label{app:roi_specific_selection}

Our main experiments select images to cover the predicted response space of the entire visual cortex, and subsequently evaluate encoding accuracy within individual ROIs. However, when the goal is to characterize a particular visual region, selecting stimuli specifically for that region may be more effective. We investigate ROI-specific stimulus selection by restricting both the candidate images and the neural representation used for coverage optimization to the target ROI.

\paragraph{Experimental setup.}
We evaluate all eight NSD participants using three matched candidate pools (seeds 0--2), training seed 0, and image budgets $N\in\{20,60,100\}$. We compare four selection strategies:
(i) unrestricted Random sampling;
(ii) unrestricted Brain-Space Coverage, as in the main paper;
(iii) ROI-focused Random sampling; and
(iv) ROI-specific Brain-Space Coverage.
For each ROI, the two ROI-focused methods select from the same restricted candidate pool, allowing us to examine whether optimizing neural-response coverage provides a benefit beyond restricting the images to those that strongly activate the region.

\paragraph{ROI-specific image selection.}
Selection proceeds in two stages.
First, we identify images predicted to strongly activate the target ROI. For each source subject $s$, we standardize each voxel's predicted responses across the full 7,200-image candidate pool. We then calculate the response magnitude of image $i$ within ROI $R$ as
\[
e_{isR}=
\sqrt{
\frac{1}{|V_{sR}|}
\sum_{v\in V_{sR}} z_{isv}^{\,2}
},
\]
where $V_{sR}$ denotes the source subject's voxels belonging to ROI $R$, and $z_{isv}$ is the standardized predicted response. This RMS measure captures the overall response magnitude regardless of sign and does not incorporate voxel-reliability weighting.
We convert these magnitudes to percentile ranks separately for each source subject and average the ranks equally across sources. We retain the 10\% highest-scoring images (720 images), resolving ties by image ID. Source subjects are drawn from NSD Subjects 1, 2, 5, and 7, always excluding the target subject.

Second, we optimize Brain-Space Coverage using only predicted responses from voxels within the target ROI. For each source subject, the selected ROI responses are standardized and weighted by voxel reliability, following the main Brain-Space procedure. The source-subject response blocks are concatenated and L2-normalized, and greedy facility-location coverage is optimized using nonnegative cosine similarity.
Importantly, both the selectable images and the reference population used in the coverage objective are restricted to the same ROI-focused top-10\% pool. ROI-focused Random sampling selects uniformly from this identical pool.

\paragraph{Evaluation.}
For each selected image set, we adapt the complete target-subject encoder using the same procedure as in the main experiments, training the full set of target voxel embeddings rather than only those in the ROI. Performance is evaluated on all images in the fixed held-out test set.
Within each evaluated ROI, we compute voxelwise Pearson correlations and take their median. Results are averaged across candidate pools within each participant and then equally across participants.
We evaluate individual ROIs V1, V2, V3, hV4, OFA, FFA, EBA, FBA, OPA, PPA, and VWFA. V1--V3 combine dorsal and ventral subdivisions, while FFA, FBA, and VWFA combine their numbered subdivisions. For group-level summaries of individual ROIs, we average the four low-level ROIs (V1, V2, V3, hV4) or seven high-level ROIs (OFA, FFA, EBA, FBA, OPA, PPA, VWFA) equally, without pooling voxels across regions.

\paragraph{Results.}
ROI-specific selection provides particularly substantial benefits in early visual cortex. In a complementary broad-region analysis using a merged LowVisual region, at $N=20$, ROI-specific Brain-Space Coverage achieves a median correlation of 0.3846, compared with 0.2875 for unrestricted Brain-Space Coverage and 0.3205 for ROI-focused Random sampling. The advantage over unrestricted Brain-Space Coverage persists at $N=60$ (0.4501 versus 0.4113) and $N=100$ (0.4738 versus 0.4507).
The individual-ROI analysis provides a more detailed comparison of ROI-specific Coverage against Random sampling from the same ROI-focused candidate pool (Table~\ref{tab:roi_individual_gains}). At $N=20$, coverage improves correlation by 0.0456, 0.0494, and 0.0502 in V1, V2, and V3, respectively, and by 0.0370 in hV4. The mean improvement across these four low-level regions is 0.0456.

In higher-level regions, the gains over ROI-focused Random sampling are generally smaller, ranging from 0.0064 to 0.0248 at $N=20$, with an average of 0.0139. Moreover, ROI-specific Coverage does not consistently outperform unrestricted Brain-Space Coverage in these regions. The advantages of ROI-specific Coverage over ROI-focused Random sampling generally decrease as the image budget increases.

These results show that optimizing stimulus selection for a particular ROI can substantially improve encoding performance, especially in early visual cortex and under very small acquisition budgets. The comparison with ROI-focused Random sampling demonstrates that optimizing coverage within the ROI provides benefits beyond selecting strongly activating images alone. However, because ROI-specific Coverage changes both the candidate pool and the representation used for selection, its comparison against unrestricted Brain-Space Coverage does not isolate the contribution of each modification. More generally, the results highlight the potential value of tailoring stimulus selection to the particular brain regions of interest.

\begin{table}[h]
\centering
\small
\caption{ROI-focused selection in broad visual regions. Median voxelwise Pearson correlations on the full held-out test set, averaged across three candidate pools and eight NSD participants. The LowVisual analysis uses a merged low-level region; the high-level summary averages the Faces, Bodies, Places, and Words regional groups equally. These broad-region summaries are distinct from the individual-ROI aggregation in Table~\ref{tab:roi_individual_gains}.}
\label{tab:roi_broad_results}
\begin{tabular}{llccc}
\toprule
Region & Selection method & $N=20$ & $N=60$ & $N=100$ \\
\midrule
LowVisual
 & Random & .2176 & .3730 & .4369 \\
 & Brain-Space Coverage & .2875 & .4113 & .4507 \\
 & ROI-focused Random & .3205 & .4399 & .4678 \\
 & ROI-specific Coverage & .3846 & .4501 & .4738 \\
\midrule
High-level
 & Random & .2837 & .3568 & .3815 \\
 & Brain-Space Coverage & .3298 & .3777 & .3914 \\
 & ROI-focused Random & .3258 & .3666 & .3809 \\
 & ROI-specific Coverage & .3346 & .3730 & .3865 \\
\bottomrule
\end{tabular}
\end{table}

\begin{table}[h]
\centering
\small
\caption{Additional benefit of ROI-specific Brain-Space Coverage over Random sampling from the same ROI-focused top-10\% candidate pool. Each entry reports the difference in median voxelwise Pearson correlation, averaged across three matched pools and eight participants. Positive values favor ROI-specific Coverage. Low-level and high-level means average individual ROI scores equally.}
\label{tab:roi_individual_gains}
\begin{tabular}{lccc}
\toprule
ROI & $N=20$ & $N=60$ & $N=100$ \\
\midrule
V1   & +.0456 & +.0056 & +.0085 \\
V2   & +.0494 & +.0084 & +.0005 \\
V3   & +.0502 & +.0095 & +.0023 \\
hV4  & +.0370 & +.0130 & +.0062 \\
\midrule
Low-level mean & +.0456 & +.0091 & +.0044 \\
\midrule
OFA  & +.0105 & +.0072 & +.0028 \\
FFA  & +.0248 & +.0058 & +.0020 \\
EBA  & +.0142 & +.0068 & +.0059 \\
FBA  & +.0089 & +.0131 & +.0083 \\
OPA  & +.0183 & +.0057 & +.0061 \\
PPA  & +.0139 & +.0051 & +.0035 \\
VWFA & +.0064 & +.0013 & +.0071 \\
\midrule
High-level mean & +.0139 & +.0064 & +.0051 \\
\bottomrule
\end{tabular}
\end{table}

\clearpage
\subsection{Participant-level results on LAION-fMRI}
\label{app:additional_laion_subjects}

Tables~\ref{tab:appendix_laion_id_subject_average}
and~\ref{tab:appendix_laion_id_subject_worst} report participant-level
average and worst-observed performance on the LAION-fMRI
in-distribution (ID) test set, while
Tables~\ref{tab:appendix_laion_ood_subject_average}
and~\ref{tab:appendix_laion_ood_subject_worst} report the corresponding
out-of-distribution (OOD) results. Both evaluations use the same
stimulus-selection and adaptation procedure, differing only in the
test split. Brain-Space selection improves over Random sampling for
every participant at every evaluated budget, in both average and
worst-observed performance on both test sets. The gains are generally
largest at the smallest budgets, showing that the aggregate
cross-dataset improvements are consistent across individual participants.

\begin{table*}[h]
\centering
\small
\setlength{\tabcolsep}{5pt}
\renewcommand{\arraystretch}{1.04}
\caption{
\textbf{Participant-level average performance on LAION-fMRI (ID).}
Median voxelwise Pearson correlation on the in-distribution test set
for Random sampling, Image-Space selection (CLIP ViT-L/14 full-token
$k$-means), and Brain-Space selection (NCSNR-weighted coverage in
NSD-predicted fMRI space).
For each participant, values report the mean $\pm$ sample standard
deviation across nine candidate pools.
The Average block reports the equal-weighted mean of participant means.
Responses are averaged over four repetitions.
}
\label{tab:appendix_laion_id_subject_average}
\vspace{-0.15cm}
\begin{tabular*}{\textwidth}{@{\extracolsep{\fill}}llccccc@{}}
\toprule
\textbf{Participant} & \textbf{Method} & \textbf{$N=20$} & \textbf{$N=40$} & \textbf{$N=60$} & \textbf{$N=80$} & \textbf{$N=100$} \\
\midrule
\multirow{3}{*}{S1} & Random & .213 $\pm$ .028 & .289 $\pm$ .027 & .338 $\pm$ .020 & .365 $\pm$ .013 & .373 $\pm$ .013 \\
 & Image-Space & .224 $\pm$ .029 & .284 $\pm$ .021 & .329 $\pm$ .009 & .351 $\pm$ .009 & .370 $\pm$ .010 \\
 & Brain-Space & \textbf{.286 $\pm$ .014} & \textbf{.343 $\pm$ .013} & \textbf{.378 $\pm$ .007} & \textbf{.395 $\pm$ .007} & \textbf{.402 $\pm$ .005} \\
\addlinespace[2pt]
\multirow{3}{*}{S3} & Random & .254 $\pm$ .043 & .357 $\pm$ .023 & .413 $\pm$ .013 & .450 $\pm$ .012 & .463 $\pm$ .007 \\
 & Image-Space & .260 $\pm$ .035 & .355 $\pm$ .015 & .400 $\pm$ .012 & .433 $\pm$ .015 & .444 $\pm$ .010 \\
 & Brain-Space & \textbf{.343 $\pm$ .017} & \textbf{.409 $\pm$ .009} & \textbf{.449 $\pm$ .007} & \textbf{.476 $\pm$ .007} & \textbf{.488 $\pm$ .007} \\
\addlinespace[2pt]
\multirow{3}{*}{S5} & Random & .255 $\pm$ .046 & .340 $\pm$ .023 & .393 $\pm$ .011 & .424 $\pm$ .008 & .437 $\pm$ .007 \\
 & Image-Space & .294 $\pm$ .027 & .359 $\pm$ .015 & .392 $\pm$ .013 & .427 $\pm$ .008 & .439 $\pm$ .012 \\
 & Brain-Space & \textbf{.341 $\pm$ .019} & \textbf{.395 $\pm$ .015} & \textbf{.431 $\pm$ .012} & \textbf{.447 $\pm$ .009} & \textbf{.456 $\pm$ .009} \\
\addlinespace[2pt]
\multirow{3}{*}{S6} & Random & .224 $\pm$ .033 & .293 $\pm$ .023 & .330 $\pm$ .019 & .353 $\pm$ .013 & .365 $\pm$ .014 \\
 & Image-Space & .242 $\pm$ .021 & .304 $\pm$ .018 & .345 $\pm$ .014 & .363 $\pm$ .014 & .378 $\pm$ .005 \\
 & Brain-Space & \textbf{.310 $\pm$ .021} & \textbf{.358 $\pm$ .007} & \textbf{.385 $\pm$ .006} & \textbf{.396 $\pm$ .004} & \textbf{.404 $\pm$ .002} \\
\addlinespace[2pt]
\multirow{3}{*}{S7} & Random & .245 $\pm$ .029 & .313 $\pm$ .026 & .354 $\pm$ .020 & .379 $\pm$ .015 & .388 $\pm$ .017 \\
 & Image-Space & .257 $\pm$ .022 & .320 $\pm$ .011 & .365 $\pm$ .012 & .384 $\pm$ .017 & .398 $\pm$ .006 \\
 & Brain-Space & \textbf{.330 $\pm$ .007} & \textbf{.376 $\pm$ .006} & \textbf{.400 $\pm$ .004} & \textbf{.412 $\pm$ .002} & \textbf{.417 $\pm$ .004} \\
\addlinespace[2pt]
\multirow{3}{*}{Average} & Random & .238 & .319 & .365 & .394 & .405 \\
 & Image-Space & .255 & .325 & .366 & .392 & .406 \\
 & Brain-Space & \textbf{.322} & \textbf{.376} & \textbf{.409} & \textbf{.425} & \textbf{.433} \\
\bottomrule
\end{tabular*}
\end{table*}

\begin{table*}[h]
\centering
\small
\setlength{\tabcolsep}{5pt}
\renewcommand{\arraystretch}{1.04}
\caption{
\textbf{Participant-level worst-observed performance on LAION-fMRI (ID).}
Median voxelwise Pearson correlation on the in-distribution test set
for Random sampling, Image-Space selection (CLIP ViT-L/14 full-token
$k$-means), and Brain-Space selection (NCSNR-weighted coverage in
NSD-predicted fMRI space).
For each participant, values report the minimum performance observed
across nine candidate pools.
The Average block reports the equal-weighted mean of participant minima.
These minima describe robustness across the evaluated pools and are
not population lower bounds.
Responses are averaged over four repetitions.
}
\label{tab:appendix_laion_id_subject_worst}

\vspace{-0.15cm}
\begin{tabular*}{\textwidth}{@{\extracolsep{\fill}}llccccc@{}}
\toprule
\textbf{Participant} & \textbf{Method} & \textbf{$N=20$} & \textbf{$N=40$} & \textbf{$N=60$} & \textbf{$N=80$} & \textbf{$N=100$} \\
\midrule
\multirow{3}{*}{S1} & Random & .168 & .233 & .298 & .342 & .352 \\
 & Image-Space & .177 & .260 & .317 & .337 & .352 \\
 & Brain-Space & \textbf{.265} & \textbf{.325} & \textbf{.368} & \textbf{.387} & \textbf{.392} \\
\addlinespace[2pt]
\multirow{3}{*}{S3} & Random & .200 & .326 & .390 & .434 & .451 \\
 & Image-Space & .213 & .331 & .389 & .410 & .429 \\
 & Brain-Space & \textbf{.306} & \textbf{.394} & \textbf{.443} & \textbf{.463} & \textbf{.473} \\
\addlinespace[2pt]
\multirow{3}{*}{S5} & Random & .190 & .301 & .376 & .412 & .430 \\
 & Image-Space & .260 & .337 & .372 & .409 & .421 \\
 & Brain-Space & \textbf{.296} & \textbf{.366} & \textbf{.407} & \textbf{.429} & \textbf{.437} \\
\addlinespace[2pt]
\multirow{3}{*}{S6} & Random & .173 & .264 & .298 & .331 & .344 \\
 & Image-Space & .202 & .279 & .321 & .342 & .372 \\
 & Brain-Space & \textbf{.273} & \textbf{.349} & \textbf{.372} & \textbf{.390} & \textbf{.400} \\
\addlinespace[2pt]
\multirow{3}{*}{S7} & Random & .207 & .257 & .315 & .350 & .355 \\
 & Image-Space & .228 & .304 & .352 & .353 & .391 \\
 & Brain-Space & \textbf{.320} & \textbf{.370} & \textbf{.394} & \textbf{.410} & \textbf{.411} \\
\addlinespace[2pt]
\multirow{3}{*}{Average} & Random & .188 & .276 & .335 & .374 & .386 \\
 & Image-Space & .216 & .302 & .350 & .370 & .393 \\
 & Brain-Space & \textbf{.292} & \textbf{.361} & \textbf{.397} & \textbf{.416} & \textbf{.423} \\
\bottomrule
\end{tabular*}
\end{table*}

\begin{table*}[h]
\centering
\small
\setlength{\tabcolsep}{5pt}
\renewcommand{\arraystretch}{1.04}
\caption{
\textbf{Participant-level average performance on LAION-fMRI (OOD).}
Median voxelwise Pearson correlation on the out-of-distribution test
set for Random sampling, Image-Space selection (CLIP ViT-L/14 full-token
$k$-means), and Brain-Space selection (NCSNR-weighted coverage in
NSD-predicted fMRI space).
For each participant, values report the mean $\pm$ sample standard
deviation across nine candidate pools.
The Average block reports the equal-weighted mean of participant means.
Responses are averaged over four repetitions.
Bold indicates the highest mean within each participant or Average
block at each image-set size.
}
\label{tab:appendix_laion_ood_subject_average}
\vspace{-0.15cm}
\begin{tabular*}{\textwidth}{@{\extracolsep{\fill}}llccccc@{}}
\toprule
\textbf{Participant} & \textbf{Method} & \textbf{$N=20$} & \textbf{$N=40$} & \textbf{$N=60$} & \textbf{$N=80$} & \textbf{$N=100$} \\
\midrule
\multirow{3}{*}{S1} & Random & .195 $\pm$ .031 & .261 $\pm$ .020 & .291 $\pm$ .026 & .310 $\pm$ .020 & .317 $\pm$ .022 \\
 & Image-Space & .232 $\pm$ .036 & .267 $\pm$ .020 & .299 $\pm$ .010 & .311 $\pm$ .013 & .328 $\pm$ .009 \\
 & Brain-Space & \textbf{.259 $\pm$ .020} & \textbf{.309 $\pm$ .017} & \textbf{.336 $\pm$ .014} & \textbf{.344 $\pm$ .012} & \textbf{.349 $\pm$ .010} \\
\addlinespace[2pt]
\multirow{3}{*}{S3} & Random & .268 $\pm$ .044 & .372 $\pm$ .024 & .410 $\pm$ .027 & .436 $\pm$ .024 & .454 $\pm$ .020 \\
 & Image-Space & .328 $\pm$ .041 & .389 $\pm$ .021 & .415 $\pm$ .027 & .452 $\pm$ .016 & .455 $\pm$ .013 \\
 & Brain-Space & \textbf{.404 $\pm$ .013} & \textbf{.447 $\pm$ .006} & \textbf{.466 $\pm$ .012} & \textbf{.476 $\pm$ .013} & \textbf{.486 $\pm$ .009} \\
\addlinespace[2pt]
\multirow{3}{*}{S5} & Random & .281 $\pm$ .054 & .374 $\pm$ .023 & .416 $\pm$ .016 & .427 $\pm$ .029 & .445 $\pm$ .010 \\
 & Image-Space & \textbf{.360 $\pm$ .027} & .398 $\pm$ .025 & .420 $\pm$ .013 & .448 $\pm$ .015 & .454 $\pm$ .011 \\
 & Brain-Space & \textbf{.360 $\pm$ .026} & \textbf{.408 $\pm$ .026} & \textbf{.440 $\pm$ .021} & \textbf{.455 $\pm$ .017} & \textbf{.463 $\pm$ .013} \\
\addlinespace[2pt]
\multirow{3}{*}{S6} & Random & .215 $\pm$ .076 & .275 $\pm$ .054 & .302 $\pm$ .046 & .328 $\pm$ .035 & .343 $\pm$ .032 \\
 & Image-Space & .246 $\pm$ .032 & .303 $\pm$ .014 & .329 $\pm$ .025 & .339 $\pm$ .030 & .369 $\pm$ .009 \\
 & Brain-Space & \textbf{.311 $\pm$ .027} & \textbf{.359 $\pm$ .016} & \textbf{.379 $\pm$ .013} & \textbf{.392 $\pm$ .011} & \textbf{.400 $\pm$ .010} \\
\addlinespace[2pt]
\multirow{3}{*}{S7} & Random & .224 $\pm$ .055 & .306 $\pm$ .061 & .345 $\pm$ .044 & .373 $\pm$ .032 & .381 $\pm$ .037 \\
 & Image-Space & .293 $\pm$ .032 & .344 $\pm$ .022 & .384 $\pm$ .013 & .386 $\pm$ .023 & .402 $\pm$ .017 \\
 & Brain-Space & \textbf{.335 $\pm$ .016} & \textbf{.371 $\pm$ .010} & \textbf{.394 $\pm$ .013} & \textbf{.393 $\pm$ .017} & \textbf{.405 $\pm$ .015} \\
\addlinespace[2pt]
\multirow{3}{*}{Average} & Random & .237 & .318 & .353 & .375 & .388 \\
 & Image-Space & .292 & .340 & .369 & .387 & .402 \\
 & Brain-Space & \textbf{.334} & \textbf{.379} & \textbf{.403} & \textbf{.412} & \textbf{.420} \\
\bottomrule
\end{tabular*}
\end{table*}

\begin{table*}[h]
\centering
\small
\setlength{\tabcolsep}{5pt}
\renewcommand{\arraystretch}{1.04}
\caption{
\textbf{Participant-level worst-observed performance on LAION-fMRI (OOD).}
Median voxelwise Pearson correlation on the out-of-distribution test
set for Random sampling, Image-Space selection (CLIP ViT-L/14 full-token
$k$-means), and Brain-Space selection (NCSNR-weighted coverage in
NSD-predicted fMRI space).
For each participant, values report the minimum performance observed
across nine candidate pools.
The Average block reports the equal-weighted mean of participant minima.
These minima describe robustness across the evaluated pools and are
not population lower bounds.
Responses are averaged over four repetitions.
Bold indicates the highest value within each participant or Average
block at each image-set size.
}
\label{tab:appendix_laion_ood_subject_worst}
\vspace{-0.15cm}
\begin{tabular*}{\textwidth}{@{\extracolsep{\fill}}llccccc@{}}
\toprule
\textbf{Participant} & \textbf{Method} & \textbf{$N=20$} & \textbf{$N=40$} & \textbf{$N=60$} & \textbf{$N=80$} & \textbf{$N=100$} \\
\midrule
\multirow{3}{*}{S1} & Random & .150 & .220 & .250 & .284 & .279 \\
 & Image-Space & .166 & .230 & .282 & .286 & .314 \\
 & Brain-Space & \textbf{.220} & \textbf{.277} & \textbf{.314} & \textbf{.329} & \textbf{.336} \\
\addlinespace[2pt]
\multirow{3}{*}{S3} & Random & .216 & .330 & .343 & .379 & .405 \\
 & Image-Space & .265 & .349 & .370 & .431 & .434 \\
 & Brain-Space & \textbf{.387} & \textbf{.437} & \textbf{.451} & \textbf{.461} & \textbf{.472} \\
\addlinespace[2pt]
\multirow{3}{*}{S5} & Random & .206 & .333 & .384 & .360 & .434 \\
 & Image-Space & .318 & \textbf{.353} & .401 & .420 & .434 \\
 & Brain-Space & \textbf{.323} & .351 & \textbf{.402} & \textbf{.426} & \textbf{.441} \\
\addlinespace[2pt]
\multirow{3}{*}{S6} & Random & .087 & .206 & .240 & .274 & .295 \\
 & Image-Space & .204 & .277 & .303 & .280 & .355 \\
 & Brain-Space & \textbf{.263} & \textbf{.338} & \textbf{.366} & \textbf{.375} & \textbf{.380} \\
\addlinespace[2pt]
\multirow{3}{*}{S7} & Random & .141 & .152 & .238 & .298 & .291 \\
 & Image-Space & .256 & .319 & .367 & .346 & \textbf{.383} \\
 & Brain-Space & \textbf{.307} & \textbf{.359} & \textbf{.381} & \textbf{.366} & .378 \\
\addlinespace[2pt]
\multirow{3}{*}{Average} & Random & .160 & .248 & .291 & .319 & .341 \\
 & Image-Space & .242 & .306 & .344 & .353 & .384 \\
 & Brain-Space & \textbf{.300} & \textbf{.353} & \textbf{.383} & \textbf{.391} & \textbf{.401} \\
\bottomrule
\end{tabular*}
\end{table*}

\clearpage
\subsection{Participant-level results on GOD}
\label{app:additional_god_subjects}

Tables~\ref{tab:appendix_god_subject_average}
and~\ref{tab:appendix_god_subject_worst} report participant-level
average and worst-observed performance on the Generic Object Decoding
(GOD) dataset. Because all five participants share the same candidate
images, each selection method uses the same selected image set across
participants for a given candidate pool and budget.
Brain-Space selection improves average performance over Random sampling
for every participant at every evaluated budget.
Worst-observed performance also improves in nearly all
participant--budget comparisons with Random sampling.
The advantage over Image-Space selection is less uniform across
participants, although Brain-Space achieves the highest
participant-averaged performance at every evaluated budget under
both summaries.

\begin{table*}[h]
\centering
\small
\setlength{\tabcolsep}{5pt}
\renewcommand{\arraystretch}{1.04}
\caption{
\textbf{Participant-level average performance on GOD.}
Median voxelwise Pearson correlation on the held-out test set
for Random sampling, Image-Space selection (CLIP ViT-L/14 full-token
$k$-means), and Brain-Space selection (NCSNR-weighted coverage in
NSD-predicted fMRI space).
For each participant, values report the mean $\pm$ sample standard
deviation across nine candidate pools.
The Average block reports the equal-weighted mean of participant means.
}
\label{tab:appendix_god_subject_average}
\vspace{-0.15cm}
\begin{tabular*}{\textwidth}{@{\extracolsep{\fill}}llccccc@{}}
\toprule
\textbf{Participant} & \textbf{Method} & \textbf{$N=20$} & \textbf{$N=40$} & \textbf{$N=60$} & \textbf{$N=80$} & \textbf{$N=100$} \\
\midrule
\multirow{3}{*}{S1} & Random & .032 $\pm$ .020 & .037 $\pm$ .022 & .045 $\pm$ .018 & .056 $\pm$ .016 & .063 $\pm$ .013 \\
 & Image-Space & \textbf{.039 $\pm$ .028} & .040 $\pm$ .024 & .046 $\pm$ .032 & .051 $\pm$ .011 & \textbf{.071 $\pm$ .020} \\
 & Brain-Space & .037 $\pm$ .010 & \textbf{.043 $\pm$ .012} & \textbf{.054 $\pm$ .014} & \textbf{.062 $\pm$ .010} & .065 $\pm$ .016 \\
\addlinespace[2pt]
\multirow{3}{*}{S2} & Random & .068 $\pm$ .018 & .086 $\pm$ .027 & .091 $\pm$ .027 & .105 $\pm$ .025 & .117 $\pm$ .025 \\
 & Image-Space & .041 $\pm$ .031 & .048 $\pm$ .034 & .073 $\pm$ .041 & .073 $\pm$ .027 & .097 $\pm$ .032 \\
 & Brain-Space & \textbf{.088 $\pm$ .025} & \textbf{.112 $\pm$ .024} & \textbf{.119 $\pm$ .021} & \textbf{.127 $\pm$ .024} & \textbf{.127 $\pm$ .017} \\
\addlinespace[2pt]
\multirow{3}{*}{S3} & Random & .099 $\pm$ .020 & .139 $\pm$ .028 & .165 $\pm$ .029 & .177 $\pm$ .026 & .202 $\pm$ .021 \\
 & Image-Space & .098 $\pm$ .027 & .146 $\pm$ .025 & .160 $\pm$ .016 & .181 $\pm$ .012 & .205 $\pm$ .017 \\
 & Brain-Space & \textbf{.133 $\pm$ .014} & \textbf{.168 $\pm$ .014} & \textbf{.185 $\pm$ .018} & \textbf{.190 $\pm$ .012} & \textbf{.212 $\pm$ .012} \\
\addlinespace[2pt]
\multirow{3}{*}{S4} & Random & .087 $\pm$ .022 & .132 $\pm$ .022 & .155 $\pm$ .015 & .169 $\pm$ .015 & .187 $\pm$ .020 \\
 & Image-Space & .081 $\pm$ .023 & .130 $\pm$ .025 & .126 $\pm$ .028 & .158 $\pm$ .020 & .182 $\pm$ .013 \\
 & Brain-Space & \textbf{.128 $\pm$ .017} & \textbf{.162 $\pm$ .020} & \textbf{.173 $\pm$ .018} & \textbf{.183 $\pm$ .015} & \textbf{.197 $\pm$ .013} \\
\addlinespace[2pt]
\multirow{3}{*}{S5} & Random & .051 $\pm$ .028 & .077 $\pm$ .019 & .090 $\pm$ .021 & .097 $\pm$ .026 & .103 $\pm$ .027 \\
 & Image-Space & .057 $\pm$ .021 & .082 $\pm$ .017 & .094 $\pm$ .026 & .112 $\pm$ .018 & .122 $\pm$ .011 \\
 & Brain-Space & \textbf{.071 $\pm$ .029} & \textbf{.103 $\pm$ .016} & \textbf{.106 $\pm$ .015} & \textbf{.113 $\pm$ .015} & \textbf{.125 $\pm$ .013} \\
\addlinespace[2pt]
\multirow{3}{*}{Average} & Random & .067 & .094 & .109 & .121 & .134 \\
 & Image-Space & .063 & .089 & .100 & .115 & .136 \\
 & Brain-Space & \textbf{.092} & \textbf{.117} & \textbf{.127} & \textbf{.135} & \textbf{.145} \\
\bottomrule
\end{tabular*}
\end{table*}

\begin{table*}[h]
\centering
\small
\setlength{\tabcolsep}{5pt}
\renewcommand{\arraystretch}{1.04}
\caption{
\textbf{Participant-level worst-observed performance on GOD.}
Median voxelwise Pearson correlation on the held-out test set
for Random sampling, Image-Space selection (CLIP ViT-L/14 full-token
$k$-means), and Brain-Space selection (NCSNR-weighted coverage in
NSD-predicted fMRI space).
For each participant, values report the minimum performance observed
across nine candidate pools.
The Average block reports the equal-weighted mean of participant minima.
These minima describe robustness across the evaluated pools and are
not population lower bounds.
}
\label{tab:appendix_god_subject_worst}
\vspace{-0.15cm}
\begin{tabular*}{\textwidth}{@{\extracolsep{\fill}}llccccc@{}}
\toprule
\textbf{Participant} & \textbf{Method} & \textbf{$N=20$} & \textbf{$N=40$} & \textbf{$N=60$} & \textbf{$N=80$} & \textbf{$N=100$} \\
\midrule
\multirow{3}{*}{S1} & Random & -.010 & -.009 & .004 & .032 & \textbf{.046} \\
 & Image-Space & -.004 & .000 & .010 & .035 & .039 \\
 & Brain-Space & \textbf{.021} & \textbf{.017} & \textbf{.022} & \textbf{.043} & .043 \\
\addlinespace[2pt]
\multirow{3}{*}{S2} & Random & .041 & .050 & .059 & .070 & .072 \\
 & Image-Space & -.004 & .004 & .032 & .033 & .067 \\
 & Brain-Space & \textbf{.051} & \textbf{.074} & \textbf{.089} & \textbf{.104} & \textbf{.109} \\
\addlinespace[2pt]
\multirow{3}{*}{S3} & Random & .062 & .088 & .126 & .142 & .178 \\
 & Image-Space & .055 & .094 & .127 & .161 & .182 \\
 & Brain-Space & \textbf{.107} & \textbf{.144} & \textbf{.152} & \textbf{.171} & \textbf{.200} \\
\addlinespace[2pt]
\multirow{3}{*}{S4} & Random & .043 & .111 & .136 & .145 & .164 \\
 & Image-Space & .045 & .098 & .082 & .123 & .162 \\
 & Brain-Space & \textbf{.090} & \textbf{.136} & \textbf{.151} & \textbf{.164} & \textbf{.182} \\
\addlinespace[2pt]
\multirow{3}{*}{S5} & Random & -.007 & .056 & .058 & .071 & .073 \\
 & Image-Space & .026 & .049 & .051 & .082 & .097 \\
 & Brain-Space & \textbf{.034} & \textbf{.074} & \textbf{.086} & \textbf{.098} & \textbf{.106} \\
\addlinespace[2pt]
\multirow{3}{*}{Average} & Random & .026 & .059 & .077 & .092 & .106 \\
 & Image-Space & .024 & .049 & .060 & .087 & .109 \\
 & Brain-Space & \textbf{.061} & \textbf{.089} & \textbf{.100} & \textbf{.116} & \textbf{.128} \\
\bottomrule
\end{tabular*}
\end{table*}

\clearpage
\subsection{Participant-level statistical tests for encoder generalization}
\label{app:encoder_statistics}

We additionally perform participant-level paired inference for the two
encoder-generalization experiments. Table~\ref{tab:appendix_encoder_selection_statistics}
reports results when the independently trained encoder of \citet{adeli2025transformer} is used to construct the
Brain-Space representation for stimulus selection, while the Universal
Encoder is retained for downstream evaluation. Brain-Space selection
outperforms Random sampling at every evaluated budget after multiple-comparison
correction. Improvements over Image-Space are also significant at
$N=20$ and $N=60$, while the remaining budgets show positive but
non-significant differences after correction.

Table~\ref{tab:appendix_encoder_downstream_statistics} reports the
complementary experiment, in which image sets are selected using the
Universal Encoder and evaluated using the independently trained encoder
of \citet{adeli2025transformer}. Brain-Space selection
significantly outperforms Random sampling at every evaluated budget
and Image-Space selection at all budgets except $N=40$ after
multiple-comparison correction.

\begin{table*}[h]
\centering
\small
\setlength{\tabcolsep}{5pt}
\renewcommand{\arraystretch}{1.04}
\caption{
\textbf{Participant-level inference for the selection-encoder experiment.}
Brain-Space image sets are selected using responses predicted by the
independently trained fMRI encoder of \citet{adeli2025transformer},
while all selected sets are evaluated using the Universal Encoder.
At each image-set size, repeated fits are first averaged within each of
the eight NSD participants.
$\Delta r$ denotes the paired difference in median voxelwise Pearson
correlation, with a participant-clustered bootstrap 95\% confidence
interval.
Wins reports the number of participants with a positive paired difference.
$p_{\mathrm{raw}}$ is the exact two-sided paired sign-flip $p$-value, and
$p_{\mathrm{maxT}}$ is the Westfall--Young step-down max-$T$ family-wise
corrected $p$-value.
}
\label{tab:appendix_encoder_selection_statistics}
\vspace{-0.15cm}
\begin{tabular*}{\textwidth}{@{\extracolsep{\fill}}clcccc@{}}
\toprule
\textbf{$N$} & \textbf{Paired comparison} & \textbf{$\Delta r$ [95\% CI]} & \textbf{Wins} & \textbf{$p_{\mathrm{raw}}$} & \textbf{$p_{\mathrm{maxT}}$} \\
\midrule
\multirow{2}{*}{20} & Adeli Brain-Space $-$ Random & .0497 [.0362, .0616] & 8/8 & 0.008 & 0.008 \\
 & Adeli Brain-Space $-$ Image-Space & .0227 [.0149, .0307] & 8/8 & 0.008 & 0.008 \\
\addlinespace[2pt]
\multirow{2}{*}{40} & Adeli Brain-Space $-$ Random & .0313 [.0244, .0378] & 8/8 & 0.008 & 0.008 \\
 & Adeli Brain-Space $-$ Image-Space & .0161 [.0051, .0275] & 6/8 & 0.031 & 0.234 \\
\addlinespace[2pt]
\multirow{2}{*}{60} & Adeli Brain-Space $-$ Random & .0224 [.0180, .0268] & 8/8 & 0.008 & 0.008 \\
 & Adeli Brain-Space $-$ Image-Space & .0146 [.0094, .0201] & 8/8 & 0.008 & 0.008 \\
\addlinespace[2pt]
\multirow{2}{*}{80} & Adeli Brain-Space $-$ Random & .0108 [.0084, .0130] & 8/8 & 0.008 & 0.008 \\
 & Adeli Brain-Space $-$ Image-Space & .0060 [.0015, .0103] & 7/8 & 0.039 & 0.258 \\
\addlinespace[2pt]
\multirow{2}{*}{100} & Adeli Brain-Space $-$ Random & .0083 [.0059, .0103] & 8/8 & 0.008 & 0.008 \\
 & Adeli Brain-Space $-$ Image-Space & .0056 [-.0000, .0111] & 5/8 & 0.125 & 0.516 \\
\bottomrule
\end{tabular*}
\end{table*}

\begin{table*}[h]
\centering
\small
\setlength{\tabcolsep}{5pt}
\renewcommand{\arraystretch}{1.04}
\caption{
\textbf{Participant-level inference for the downstream-encoder experiment.}
Image sets are selected using the Universal Encoder and evaluated using
the independently trained fMRI encoder of \citet{adeli2025transformer}.
At each image-set size, repeated fits are first averaged within each of
the eight NSD participants.
$\Delta r$ denotes the paired difference in median voxelwise Pearson
correlation, with a participant-clustered bootstrap 95\% confidence
interval.
Wins reports the number of participants with a positive paired difference.
$p_{\mathrm{raw}}$ is the exact two-sided paired sign-flip $p$-value, and
$p_{\mathrm{maxT}}$ is the Westfall--Young step-down max-$T$ family-wise
corrected $p$-value.
}
\label{tab:appendix_encoder_downstream_statistics}
\vspace{-0.15cm}
\begin{tabular*}{\textwidth}{@{\extracolsep{\fill}}clcccc@{}}
\toprule
\textbf{$N$} & \textbf{Paired comparison} & \textbf{$\Delta r$ [95\% CI]} & \textbf{Wins} & \textbf{$p_{\mathrm{raw}}$} & \textbf{$p_{\mathrm{maxT}}$} \\
\midrule
\multirow{3}{*}{20} & Universal Brain-Space $-$ Random & .0463 [.0289, .0599] & 7/8 & 0.016 & 0.023 \\
 & Universal Brain-Space $-$ Image-Space & .0348 [.0208, .0475] & 7/8 & 0.016 & 0.047 \\
 & Image-Space $-$ Random & .0115 [.0024, .0223] & 5/8 & 0.070 & 0.289 \\
\addlinespace[2pt]
\multirow{3}{*}{40} & Universal Brain-Space $-$ Random & .0373 [.0254, .0461] & 8/8 & 0.008 & 0.016 \\
 & Universal Brain-Space $-$ Image-Space & .0251 [.0137, .0343] & 7/8 & 0.016 & 0.055 \\
 & Image-Space $-$ Random & .0121 [.0071, .0185] & 8/8 & 0.008 & 0.070 \\
\addlinespace[2pt]
\multirow{3}{*}{60} & Universal Brain-Space $-$ Random & .0324 [.0228, .0406] & 8/8 & 0.008 & 0.016 \\
 & Universal Brain-Space $-$ Image-Space & .0239 [.0173, .0300] & 8/8 & 0.008 & 0.016 \\
 & Image-Space $-$ Random & .0085 [.0025, .0137] & 6/8 & 0.039 & 0.203 \\
\addlinespace[2pt]
\multirow{3}{*}{80} & Universal Brain-Space $-$ Random & .0260 [.0183, .0329] & 8/8 & 0.008 & 0.016 \\
 & Universal Brain-Space $-$ Image-Space & .0179 [.0139, .0225] & 8/8 & 0.008 & 0.008 \\
 & Image-Space $-$ Random & .0081 [.0031, .0128] & 7/8 & 0.031 & 0.125 \\
\addlinespace[2pt]
\multirow{3}{*}{100} & Universal Brain-Space $-$ Random & .0221 [.0172, .0263] & 8/8 & 0.008 & 0.008 \\
 & Universal Brain-Space $-$ Image-Space & .0198 [.0139, .0251] & 8/8 & 0.008 & 0.016 \\
 & Image-Space $-$ Random & .0023 [-.0034, .0087] & 4/8 & 0.531 & 0.781 \\
\bottomrule
\end{tabular*}
\end{table*}

\clearpage
\subsection{Image Identification from Measured fMRI Responses}
\label{app:image_identification}

We evaluate whether improvements in encoding accuracy improve image identification from measured fMRI responses. Given a response to an unknown image, the goal is to identify the corresponding stimulus from a gallery of candidate images using the trained image-to-fMRI encoder.

\paragraph{Experimental setup.}
We evaluate all NSD subjects across image budgets, comparing Random, Image-Space, and Brain-Space selection. We use the same selected image sets, encoder adaptation procedure, and fixed test splits as in the main experiments.
For each held-out test image, its measured fMRI response serves as a query. We use the trained encoder to predict the fMRI response to every image in the held-out gallery. The gallery contains 907--1,000 images per participant, including the correct query image.
Candidates are ranked by noise-ceiling-weighted spatial Pearson correlation between their predicted response patterns and the measured query response.
Specifically, voxel weights are computed from the target participant's NCSNR values as
\[
w_v = \frac{\mathrm{NCSNR}_v^2}
{\mathrm{NCSNR}_v^2+1/3}.
\]
Negative or nonfinite weights are set to zero. For two response patterns $a$ and $b$, we compute their weighted spatial means $\bar a_w$ and $\bar b_w$, then calculate
\[
\operatorname{sim}(a,b)
=
\frac{
\sum_v w_v(a_v-\bar a_w)(b_v-\bar b_w)
}{
\sqrt{\sum_v w_v(a_v-\bar a_w)^2}
\sqrt{\sum_v w_v(b_v-\bar b_w)^2}
}.
\]
This is implemented by centering the response patterns using their weighted means, multiplying each centered coordinate by $\sqrt{w_v}$, L2-normalizing the resulting vectors, and computing their dot product.

\vspace{-0.15cm}
\paragraph{Evaluation.}
We report Top-5 identification accuracy, defined as the fraction of measured query responses for which the correct image appears among the five highest-ranked candidate images. Chance accuracy is $5/M$, where $M$ is the number of gallery images, corresponding to approximately 0.50--0.55\%.
Results are averaged over nine matched candidate pools within each participant and then equally across all eight participants.

\vspace{-0.15cm}
\paragraph{Results.}
At the smallest budget ($N=20$), Brain-Space selection achieves 31.55\% Top-5 identification accuracy, compared with 29.83\% for Image-Space and 21.85\% for Random sampling. This corresponds to a 44.38\% relative improvement over Random selection.
At $N=40$, Brain-Space reaches 55.30\%, compared with 52.28\% for Image-Space and 47.20\% for Random. At $N=60$, it achieves 65.50\%, compared with 63.42\% and 61.54\%, respectively.
Brain-Space achieves the highest average identification accuracy at every evaluated budget, with the largest relative improvements in the low-data regime. These results demonstrate that improvements in encoding accuracy from optimized stimulus selection also translate into improved downstream identification of visual stimuli from measured brain responses.

\vspace{-0.15cm}
\paragraph{Potential extensions to image reconstruction.}
Image decoding and reconstruction are extensively studied
applications of fMRI models. While image identification provides a direct
evaluation of the trained encoder, extending our approach to image
reconstruction presents two interesting directions.
First, the trained encoder could generate synthetic image--fMRI pairs
to augment the training data for reconstruction models.
Second, stimulus selection could be optimized directly for downstream
decoding or reconstruction performance, which may favor different
image sets than those optimized for encoding accuracy.
Exploring these directions remains an interesting avenue for future work.

\begin{table}[h]
\centering
\small
\caption{Top-5 image identification accuracy on NSD.}
\label{tab:image_identification}
\begin{tabular}{cccc}
\toprule
Image-set size & Random & Image-Space & Brain-Space \\
\midrule
20  & 21.85\% & 29.83\% & \textbf{31.55\%} \\
40  & 47.20\% & 52.28\% & \textbf{55.30\%} \\
60  & 61.54\% & 63.42\% & \textbf{65.50\%} \\
80  & 68.27\% & 69.66\% & \textbf{70.45\%} \\
100 & 72.13\% & 73.06\% & \textbf{73.13\%} \\
\bottomrule
\end{tabular}
\end{table}

\clearpage

\end{document}